%% file: specorbit.tex
\PassOptionsToPackage{dvipsnames}{xcolor}

\documentclass[]{aa}

\usepackage{hyperref}
\usepackage{stfloats}   
\hypersetup{colorlinks, citecolor=blue, linkcolor=blue, urlcolor=blue, filecolor=blue}
\usepackage{txfonts}
\usepackage{xcolor}
\usepackage{graphicx}

\newcommand{\popmap}[1]{%
  \IfFileExists{figs/sample_pop_#1.png}%
    {\includegraphics[width=0.5\textwidth]{figs/sample_pop_#1.png}}%
    {\fbox{\parbox[c][0.42\textwidth][c]{0.43\textwidth}{\centering\small
      \detokenize{#1}:\\ population fit pending}}}}

\newcommand{\kinmap}[1]{%
  \IfFileExists{figs/sample_maps_#1.png}%
    {\includegraphics[width=0.5\textwidth]{figs/sample_maps_#1.png}}%
    {\fbox{\parbox[c][0.42\textwidth][c]{0.43\textwidth}{\centering\small
      \detokenize{#1}:\\ population fit pending}}}}

\newcommand{\sampfig}[2]{%
  \IfFileExists{figs/#1_#2.pdf}%
    {\includegraphics[width=0.45\textwidth]{figs/#1_#2.pdf}}%
    {\fbox{\parbox[c][0.25\textwidth][c]{0.43\textwidth}{\centering\small
      \detokenize{#2}:\\ population fit pending}}}}

\newcommand{\specorbit}{\textsc{SpecOrbit}}
\newcommand{\fiducial}{MaNGA 8140-12703}   

\title{\specorbit: Schwarzschild modelling of integral-field \\ spectroscopic data}
\subtitle{A pilot study of barred MaNGA galaxies}

\titlerunning{SpecOrbit}

\author{Sergey Khoperskov\inst{1},
    Davor Krajnovi\'{c}\inst{1}, 
    Jakob C. Walcher\inst{1} \and
    Glenn van de Ven\inst{2}}

\authorrunning{Khoperskov et al.}

\institute{$^1$ Leibniz Institute for Astrophysics Potsdam (AIP), An der Sternwarte 16, D-14482 Potsdam, Germany \\ 
$^2$ Department of Astrophysics, University of Vienna, Türkenschanzstrasse 17, 1180 Wien, Austria}

\abstract{
Integral-field spectroscopy (IFS) resolves distant galaxies spatially, but not into individual stars. The ages, chemical abundances and orbits that reveal the Milky Way's formation history therefore cannot be measured directly beyond the Local Group. We develop \specorbit, a forward Schwarzschild orbit-superposition method that fits IFS data cubes directly, without imposing a parametric form on the line-of-sight velocity distribution (LOSVD). For each orbit, we convolve its LOSVD with stellar templates to predict its spectrum, and fit the weights to the data cube and stellar surface density. With the dynamical solution fixed, we decompose each orbit's light into simple stellar populations (SSPs) or mixtures of SSPs, recovering the age and metallicity distributions across the orbit library. We stress-test \specorbit{} on 11 barred MaNGA galaxies. Their modest spatial and spectral resolution makes this a demanding test of the method. The models fit the spectra nearly as well as independent per-bin spectral fitting (with pPXF), recover stellar and dark matter halo masses and the bar pattern speeds consistent with independent estimates, and yield orbit-resolved ages, metallicities and intrinsic age-velocity dispersion relations that can be compared with studies of resolved stars in the Milky Way and Local Group.
}


\begin{document}
\maketitle
\nolinenumbers

\section{Introduction}
\label{sec:intro}

How galaxies assemble is encoded in the present-day motions and stellar populations of their stars. Orbital structure records the dynamical evolution of discs, bulges, and bars, as well as the effects of satellite accretion; stellar ages and metallicities provide temporal and chemical constraints on that history. In the Milky Way, these properties can be measured for individual stars, and their joint distribution underpins Galactic archaeology \citep{2002ARA&A..40..487F,2016ARA&A..54..529B}. Orbit-based models fitted to these data \citep[e.g.][]{2017MNRAS.465.1621P,2017MNRAS.470.1233P, 2025A&A...695A.220K} use the same modelling framework applied to external galaxies, where individual stars cannot be resolved. For these galaxies, integral-field spectroscopy (IFS) measures the kinematics and stellar populations of the integrated light across large samples. The SAURON and ATLAS\(^{\rm 3D}\) surveys~\citep{2002MNRAS.329..513D,2011MNRAS.413..813C}, CALIFA~\citep{2012A&A...538A...8S}, SAMI~\citep{2015MNRAS.447.2857B}, and MaNGA~\citep{2017AJ....154...28B}, which observed about 10\,000 nearby galaxies~\citep{2015ApJ...798....7B}, have mapped the stellar content of galaxies spanning a wide range of morphologies. VLT/MUSE \citep{2010SPIE.7735E..08B} has enabled detailed studies of the internal structure of nearby galaxies. Most analyses first reduce the spectra to maps of the line-of-sight velocity distribution (LOSVD) moments and the mean stellar age and metallicity \citep[e.g.][]{2019AJ....158..231W}. These maps are then interpreted with dynamical and stellar-population models \citep[see the reviews by][]{2016ARA&A..54..597C, 2025ARA&A..63..259V}.

Most dynamical models fitted to IFS data use the axisymmetric Jeans equations with an anisotropic velocity ellipsoid of prescribed alignment (JAM; \citealt{2008MNRAS.390...71C, 2020MNRAS.494.4819C}). JAM is fast and robust, making it suitable for estimating mass-to-light ratios, dark-matter fractions, and density profiles for large samples \citep{2013MNRAS.432.1709C, 2023MNRAS.522.6326Z}. However, because it relies on the second velocity moment only, adopts an ad-hoc velocity anisotropy, and assumes axisymmetry, it does not recover the orbital structure or represent non-axisymmetric features such as bars.

Orbit-superposition models \citep{1979ApJ...232..236S} make no assumption about the distribution function. Orbits are integrated in a trial gravitational potential, their non-negative weights are adjusted to reproduce the surface brightness and the kinematics, and the potential is varied until the best fit is found. The method has been developed for axisymmetric~\citep{1997ApJ...488..702R, 1998ApJ...493..613V, 1999ApJS..124..383C, 2003ApJ...583...92G, 2004MNRAS.353..391T, 2004ApJ...602...66V, 2006MNRAS.366.1126C}
and triaxial \citep{2008MNRAS.385..647V, 2021MNRAS.500.1437N} potentials. Most applications have been to early-type galaxies, to measure the masses of their central black holes \citep[e.g.][see \citealt{2013ARA&A..51..511K} for a review]{1998ApJ...493..613V, 2003ApJ...583...92G, 2004ApJ...602...66V, 2010MNRAS.401.1770V} and their dark-matter content \citep{2007MNRAS.382..657T}. The higher moments of the LOSVD are needed to break the degeneracy between mass and orbital anisotropy~\citep{1993MNRAS.265..213G}, and the result depends on the wings of the LOSVD, which low-order moments describe poorly. This has led to fits of non-parametric LOSVDs~\citep[e.g.][]{2019ApJ...887..195M, 2025A&A...701A..12R}. For the ionised gas, dynamical models are fitted directly to emission-line cubes \citep[e.g. GalPak;][]{2015AJ....150...92B}, but not yet to the stellar continuum and absorption lines.

In all these applications, the orbit models are fitted to kinematic quantities extracted from the spectra beforehand. The LOSVD of each bin is usually parametrised by a Gauss--Hermite~(G-H) expansion truncated at $h_4$ \citep{1993ApJ...407..525V,1993MNRAS.265..213G}, although some recent studies extend it to h8~\citep{2025ApJ...989...98P,2024ApJ...966..205P}, and measured with penalised pixel fitting \citep[pPXF,][]{2004PASP..116..138C,2017MNRAS.466..798C}. A truncated expansion cannot represent strongly non-Gaussian or multi-peaked LOSVDs, such as those of counter-rotating components. The extracted moments also depend on the stellar templates, on the correction for the instrumental broadening, and on the penalty that pulls the higher moments towards zero at low S/N. These choices are made independently of the dynamical model, and the correlated uncertainties of the moments are usually not propagated into the orbit weights. Non-parametric LOSVDs \citep[e.g.][]{2003ApJ...583...92G, 2021A&A...646A..31F} avoid the truncation, but they keep the two-step structure and add a regularisation of their own.

The stellar populations are handled in the same way. In population--orbit superposition models, the orbits of a best-fitting dynamical model are assigned ages and metallicities so that their projection reproduces maps of the mean age and metallicity, which are derived separately from the same spectra by stellar-population fitting~\citep{2019MNRAS.487.3776P, 2020MNRAS.496.1579Z}. This approach has been used to reconstruct the formation histories of lenticular galaxies~\citep{2019MNRAS.487.3776P, 2021A&A...647A.145P}, to relate orbital properties to the initial mass function (IMF) ~\citep{2022MNRAS.514.3660P}, to recover ancient mergers~\citep{2022A&A...664A.115Z}, and to measure the ages and metallicities of dynamically decomposed discs and bulges~\citep{2023A&A...672A..84D, 2024A&A...681A..95J} and the assembly histories of galaxies~\citep{2026MNRAS.552g1634D, 2026A&A...715A.102J}. The populations enter these models through luminosity-weighted means along each line of sight, however, and such means cannot separate populations that overlap in projection but move differently. The spectra contain this information, as spectroscopic decompositions into counter-rotating discs, or into bulges and discs with distinct populations, have shown~\citep{2011MNRAS.412L.113C, 2017MNRAS.466.2024T, 2019MNRAS.485.1546T}, but it is lost once the spectra are reduced to moments and mean population maps. The kinematic and population fits also use separately chosen templates, noise models, and continuum corrections, so they need not describe the same spectra consistently.

To our knowledge, no orbit-superposition or made-to-measure model has yet been fitted directly to IFS data cubes, so that the kinematic and population information is used without first reducing the spectra to moments. The closest approaches fit the kinematics and populations of each bin together by full-spectrum fitting \citep{2004PASP..116..138C, 2017MNRAS.466..798C}, decompose the spectra into kinematic components \citep{2011MNRAS.412L.113C, 2017MNRAS.466.2024T, 2019MNRAS.485.1546T}, attach populations to the orbits or particles of a dynamical model fitted to population maps \citep{2019MNRAS.487.3776P, 2020MNRAS.496.1579Z} or to line strengths and abundances \citep{2016RAA....16..189L, 2017MNRAS.470.1233P, 2021A&A...647A.131G}, or fit non-parametric LOSVDs~\citep{2021A&A...646A..31F}. 

Most recently, \citet{2026arXiv261200661Z} fitted the full MUSE data cubes of eleven early-type galaxies with a population-orbit superposition model~(POS3D). In POS3D the orbit weights are still obtained from the surface density and the pPXF moment maps. They are then held fixed while one simple stellar population is chosen for each bundle of orbits, so that the templates, convolved with the LOSVD of each bundle, reproduce all spectra together. The spectra thus constrain the populations, but the orbits still come from moments that assume a single kinematics for all populations.

In this paper, we present \specorbit, a forward orbit-superposition method that fits the spectra directly. The paper is structured as follows. Section~\ref{sec:methods} describes the method: the data and the stellar templates (Sect.~\ref{sec:data_preparation}), the mass model and the gravitational potential (Sect.~\ref{sec:potential}), the orbit library (Sect.~\ref{sec:orbit_library}), the spectral cubes of the orbits and the forward model (Sect.~\ref{sec:spectral_forward}), the dynamical fit of the orbit weights (Sect.~\ref{sec:joint_fit}), the search over the potential parameters (Sect.~\ref{sec:potential_search}), and the decomposition of the orbit light into stellar populations at fixed kinematics (Sect.~\ref{sec:ssp_fit}). Section~\ref{sec:fiducial_fit} presents the dynamical and population solutions for \fiducial{} in detail, and Sect.~\ref{sec:manga} those for the other MaNGA galaxies, whose figures are collected in Appendix~\ref{app:galaxies}. Section~\ref{sec:summary} summarises the paper.

\section{Method}
\label{sec:methods}

We demonstrate the \specorbit{} workflow on MaNGA~\citep{2017AJ....154...28B, 2022ApJS..259...35A} data deliberately, as their spatial and spectral resolution is modest, with a PSF of about 2.5\arcsec\ and an instrumental dispersion comparable to the velocity dispersions of galactic discs, while the survey, its data products, and many of its galaxies are well studied~\citep{2015ApJ...798....7B, 2019AJ....158..231W}. These data are therefore a demanding test, in which the problems of fitting orbits to spectra (template mismatch, the coupling of kinematics and populations, poorly resolved centres, and the extrapolation beyond the field of view) appear clearly and can be addressed in the method rather than hidden by better data. We naturally expect cleaner results from data of higher spatial and/or spectral resolution and S/N, such as those from VLT/MUSE~\citep{2010SPIE.7735E..08B} and from the WEAVE-Apertif survey~\citep{2024MNRAS.530.2688J}, to which \specorbit\ can be applied without fundamental changes. 

In this section, we present the main stages of \specorbit{} in detail with \fiducial{} (UGC\,4056), a giant barred spiral galaxy at $z=0.032$ ($D\approx133$\,Mpc). It is classified as SAB(s)c \citep{1991rc3..book.....D} or SBb~\citep{2019MNRAS.482.1733G}, with a bar of about one third of the isophotal diameter \citep{2011A&A...532A..74B}, although \citet{2010ApJS..186..427N} record an inner lens rather than a bar. The disc is moderately inclined ($i\approx55^\circ$; \citealt{2019MNRAS.482.1733G}), and the ionised gas shows AGN-like emission in the centre and inflow along the bar \citep{2019A&A...628A..55Z}. The galaxy has independent dynamical measurements from the same MaNGA data: the Tremaine--Weinberg method gives a pattern speed of $\Omega_{\rm p}\approx30$--32\,km\,s$^{-1}$\,kpc$^{-1}$, with uncertainties of about $+9/-12$\,km\,s$^{-1}$\,kpc$^{-1}$ \citep{2019MNRAS.482.1733G, 2023MNRAS.521.1775G}, and a bar rotation parameter (Sect.~\ref{sec:potential}) $\mathcal{R}\approx1.0$--1.2. The Jeans models give a circular speed of 205\,km\,s$^{-1}$ and a dark-matter fraction of 0.46 within $R_{\rm e}$ \citep{2019MNRAS.482.1733G}. The published stellar masses from population synthesis range from $0.9$ to $1.7\times10^{11}$\,M$_\odot$ \citep{2019A&A...628A..55Z}. We use these values as external checks, but none of them is used in the fit. The solutions for several other MaNGA galaxies are presented more briefly in Sect.~\ref{sec:manga}.

\begin{figure*}[tp]
    \centering
    \includegraphics[width=\textwidth]{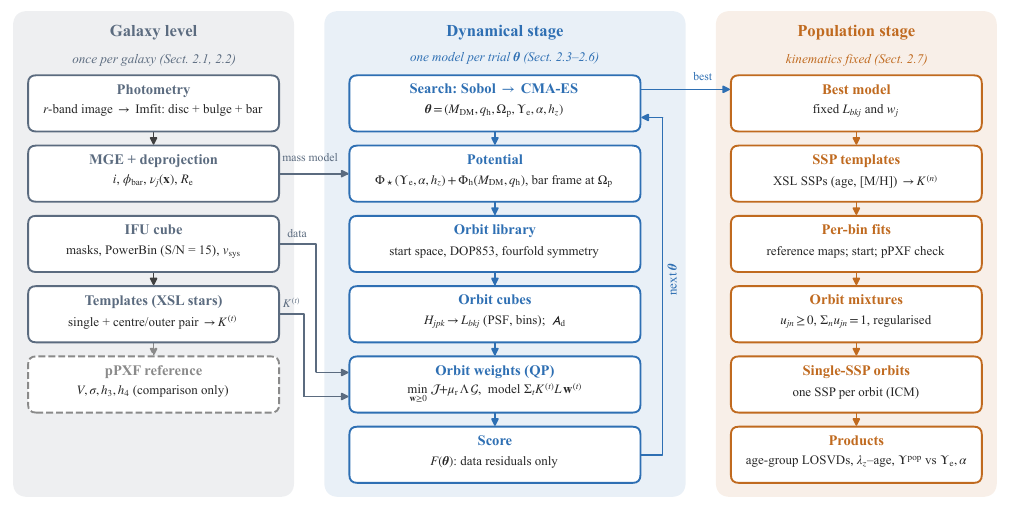}
    \caption{Overview of \specorbit. 
    \textit{Left:} the data preparation and the photometric model are computed once per galaxy and are common to all models (Sects. \ref{sec:data_preparation}-\ref{sec:potential}). The dashed box (pPXF fits of every bin: kinematics and, with SSP templates, ages and metallicities) is used only for comparison with the dynamical and population solutions and does not enter the fit. \textit{Middle:} in the dynamical stage (Sects. \ref{sec:orbit_library}-\ref{sec:potential_search}), each set of potential parameters $\boldsymbol{\theta}$ proposed by the search defines a potential in which an orbit library is integrated, projected into the IFU, and stored as binned LOSVDs. These are convolved with the template kernels and fitted, together with the stellar surface density, for non-negative orbit weights, and the resulting score $F(\boldsymbol{\theta})$ is returned to the search. \textit{Right:} in the population stage~(Sect.~\ref{sec:ssp_fit}), the orbits and weights of the best model are fixed, and the template of each orbit is replaced by a mixture of SSP spectra.
    }
    \label{fig:flowchart}
\end{figure*}

\specorbit{} proceeds in two stages (Fig.~\ref{fig:flowchart}). In the dynamical stage (Sects.~\ref{sec:data_preparation}--\ref{sec:potential_search}), orbit libraries computed in trial gravitational potentials are projected into the observational domain, convolved with one or two fixed stellar templates~(optimal templates), and fitted to the data cube together with the photometry. In the population stage (Sect.~\ref{sec:ssp_fit}), the best-fitting orbits and their weights are kept fixed, and the stellar template of each orbit is replaced by a non-negative mixture of simple stellar population (SSP) spectra. Separating the two stages keeps the dynamical problem linear and convex in the orbit weights, and makes the population stage tractable for many SSP templates once orbits with negligible weight (e.g. the many retrograde orbits of the library that the fit does not use) are dropped. It also prevents age- and metallicity-dependent line strengths from being traded against the line-of-sight velocity distribution, a degeneracy that would otherwise couple the inferred potential to the choice of population models.

\subsection{Observational inputs and data preparation}
\label{sec:data_preparation}

\begin{figure*}[tp]
    \centering
    \includegraphics[width=\textwidth]{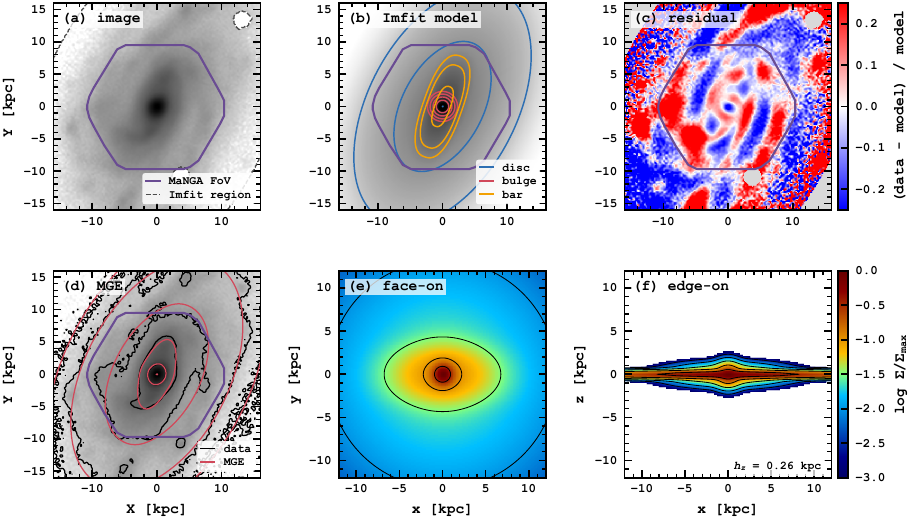}
    \caption{Photometric model of \fiducial{}. (a) $r$-band image on a logarithmic scale; the dashed curve bounds the region fitted with \textsc{Imfit}, white holes are masked sources, and the purple hexagon in (a)--(d) marks the MaNGA field of view. (b) PSF-convolved \textsc{Imfit} model with isophotes of the disc (blue), bulge (red), and bar (orange). (c) Fractional residual, dominated by the spiral arms. (d) Observed stellar surface density (grey scale, black isophotes) and the PSF-convolved MGE~(red). (e, f) Deprojected stellar density seen face-on and edge-on in the bar frame.
    }
    \label{fig:photometry}
\end{figure*}

The inputs are an $r$-band image (Fig.~\ref{fig:photometry}a) and an integral-field spectroscopic cube with its uncertainties, quality masks, and wavelength-dependent line-spread function (LSF), here taken from the MaNGA data reduction pipeline~\citep{2015ApJ...798....7B, 2016AJ....152...83L}. Both datasets are placed in a common frame centred on the photometric centre of the galaxy, keeping their native pixel scales and point-spread functions (PSFs).

\textbf{Stellar templates.} The spectral forward model requires a template that reproduces the absorption-line strengths of the galaxy without introducing kinematic broadening. We build it from the empirical stellar spectra of the X-shooter Spectral Library DR3 (XSL; \citealt{2022A&A...660A..34V}). Empirical stars avoid the isochrone and atmosphere systematics of population models, and their resolution~($R\approx10\,000$, $\sigma\approx12$\,km\,s$^{-1}$) is well above that of MaNGA ($\sigma_{\rm LSF}\approx70$--85\,km\,s$^{-1}$ in the fitted range). The optimal template is, therefore, a non-negative mixture of XSL stars that best fits the spatially integrated spectrum with the penalised pixel-fitting method~(pPXF; \citealt{2004PASP..116..138C,2017MNRAS.466..798C}). The pPXF fit uses the same additive polynomial and noise prescription as the dynamical fit~(Sect.~\ref{sec:joint_fit}), and only the stellar mixture is retained; the LOSVD is later supplied by the orbits.

\begin{figure*}[tp]
    \centering
    \includegraphics[width=\textwidth]{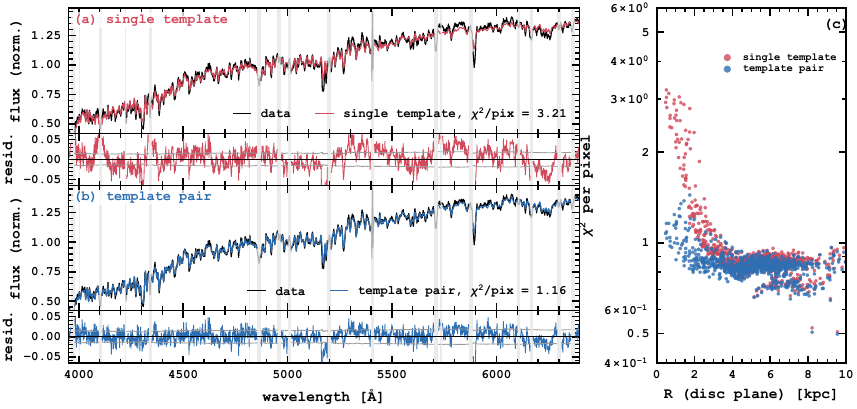}
    \caption{Single template versus template pair for the best model of \fiducial{}, fitted at the same potential and $\mu_{\rm s}$ with the single whole-cube template and with the centre/outer pair. (a, b) Spectrum of the central bin ($R=0.5$\,kpc, S/N\,$=84$; black) over the full fitted range, with the single-template (a, red) and pair (b, blue) models; the lower panels show the residuals, with the effective noise $\pm\sigma_{\rm eff}$ in grey. Masked wavelengths are shaded, and the data there are shown in light grey. (c) $\chi^2$ per pixel of the single-template (red) and pair (blue) models in all bins against disc-plane radius.}
    \label{fig:template_pair}
\end{figure*}

Disc galaxies, and barred ones in particular, typically host older and more metal-rich populations in
their centres than in their outer parts, and a single template leaves systematic line-strength residuals in either region. We therefore also construct a pair of optimal templates from the summed, rest-frame spectra of bins with in-plane radius $R<R_1$ (centre) and $R>R_2$ (outer disc). The radii are automatically chosen from a small grid of $(R_1,R_2)$ candidates by the lowest achievable spectral $\chi^2$ of a fit in which every bin is described by two independent non-negative LOSVDs, one per template. Both templates are subsequently convolved with the same orbital LOSVDs~(Sect.~\ref{sec:spectral_forward}), so they enlarge the spectral basis without adding orbits to the library. For \fiducial{}, refitting the best model with a single template instead of the pair raises the spectral $\chi^2$ per pixel~($\chi^2/N_{\rm pix}$, with $N_{\rm pix}$ the number of fitted pixels) from 0.84 to 0.96 overall and from 0.94 to 2.5 within 1\,kpc, where the single template fails to reproduce the Mg\,$b$ and Fe lines (Fig.~\ref{fig:template_pair}). Beyond $R_2$ the two fits are nearly equivalent. Between the two template regions the fit uses a mixture, with the centre template contributing 20--80\% of the light in 357 of the 815 bins, so a single template per region would not suffice either.

The XSL spectra are converted to vacuum wavelengths and broadened to the median MaNGA LSF. We distinguish the LSF before and after integration over detector pixels, so that the pixel response is counted exactly once in each model \citep{2016AJ....152...83L}. The systemic velocity is set once per galaxy, in the data preparation, by a pPXF fit to the nine central spaxels; this spectral redshift defines the common velocity zero-point of data and models, while distances use the catalogue redshift.

\textbf{Masks and binning.} We fit the rest-frame range 3950--6400\,\AA, which contains the main age- and metallicity-sensitive absorption features (the higher-order Balmer lines, H$\beta$, the Mg\,$b$ triplet, and the Fe lines) at high MaNGA throughput. Nebular emission lines are masked with a half-width set by the projected rotation velocity (400--800\,km\,s$^{-1}$), sky lines with $\pm300$\,km\,s$^{-1}$, and an additional data-driven mask removes wavelengths at which positive residuals exceed five times the noise in more than 5\% of the high-S/N spaxels. The resulting mask is common to all spaxels, which keeps the spectral design matrix identical across the cube. Spaxels are combined with the PowerBin algorithm~\citep{2025MNRAS.544.1432C} to a target S/N of 15 per bin. For a bin $b$ with $N_b$ spaxels:
\begin{equation}
    F_b=\sum_{p\in b}F_p,\qquad
    \epsilon_b=C(N_b)\Big[\sum_{p\in b}\epsilon_p^2\Big]^{1/2},
    \label{eq:binned_spectra}
\end{equation}
where $C(N_b)=1+1.62\log_{10}N_b$ for $N_b\le100$ and $C=4.2$ otherwise accounts for the spatial covariance of MaNGA cubes~\citep{2016AJ....152...83L}. The mask, binning, velocity zero-point, and templates are fixed throughout the search over potentials, so that all models are compared with identical data.

\textbf{Reference kinematics.} To compare the models with the data in terms of velocity moments, every bin is also fitted once, independently of the dynamical model, with pPXF using the same templates, additive polynomial, and effective noise as the dynamical fit, once with a Gaussian LOSVD, $(V,\sigma)$, and once with a G-H expansion, $(V,\sigma,h_3,h_4)$, without a penalty on the higher moments. Because the spectra, templates, and resolution are those of the dynamical fit, differences between the model and these reference moments reflect the dynamics alone. The kinematic maps of the MaNGA Data Analysis Pipeline~\citep{2019AJ....158..231W} rely on different templates and on their own correction for the instrumental resolution, and serve only as an external check. In any case, neither enters our dynamical fit.

\subsection{Mass model and gravitational potential}
\label{sec:potential}

\textbf{Stellar component.} 
The $r$-band images used for the photometric decomposition come from the DESI Legacy Imaging Surveys~\citep{2019AJ....157..168D}. For each MaNGA DR17 galaxy we extracted a cutout centred on its NSA coordinates, at the native pixel scale of 0.262\arcsec, together with the inverse-variance map and the PSF. We masked foreground stars and neighbouring sources by image segmentation with \texttt{photutils}~\citep{2024zndo..13989456B}, and converted the images to physical units with the Planck18 cosmology~\citep{2020A&A...641A...6P} at the NSA redshift.  The image is decomposed with \textsc{Imfit}~\citep{2015ApJ...799..226E} into an exponential or broken-exponential disc, a S\'ersic bulge, and a Ferrers bar, convolved with the PSF~(Fig.~\ref{fig:photometry}). The fit is built up in stages (disc first, then the central components) from multiple initial guesses, and candidate solutions are ranked by residuals in the central, bar, and outer-disc regions; a ring, when present, is assigned to the disc. Each component is then represented by a multi-Gaussian expansion (MGE;~\citealt{1994A&A...285..723E, 2002MNRAS.333..400C}), first separately and then with a joint, regularised refinement of the amplitudes, which preserves the photometric allocation between components. Keeping the components distinct allows each to be deprojected with its own geometry. 

Each Gaussian is deprojected at the inclination $i$ given by the observed axis ratio $q$ of the disc, $cos^2{i} = (q^2-q0^2)/(1-q0^2)$, for an assumed intrinsic disc flattening $q0 = 0.2$: disc Gaussians as oblate spheroids, the bulge as spherical, and the bar as triaxial Gaussians with dispersions $\sigma_{x,j}$, $\sigma_{y,j}$, $\sigma_{z,j}$ at angle $\phi_{\rm bar}$. All components share one inclination, and the bar lies in the disc plane at the position angle $\phi_{\rm bar}$ from the photometric decomposition, so that its figure rotates about the disc normal. Here $\nu_j$ is the luminosity density of Gaussian $j$. The intrinsic axis ratios of the bar Gaussians follow from the Ferrers fit. These geometric parameters are fixed during the search; of the shape parameters, only the disc scale height $h_z$ is free. After deprojection, the Gaussians of all components are summed into a single three-dimensional stellar density, from which the potential is computed. 

Because of stellar-population gradients, a constant mass-to-light ratio $\Upsilon$ can be a poor
approximation in barred galaxies~\citep{2021MNRAS.507.2488G, 2024ApJ...961..127M}, while assigning independent values to the photometric components would make $\Upsilon$ depend on an uncertain decomposition. We therefore let $\Upsilon$ vary smoothly with the size of each Gaussian:
\begin{equation}
    \Upsilon_j=\Upsilon_{\rm e}\exp\!\left[\alpha\left(\frac{s_j}{R_{\rm e}}-1\right)\right],
    \qquad s_j=\sqrt{\sigma_{x,j}\sigma_{y,j}},
    \label{eq:ml_gradient}
\end{equation}
so that the stellar mass density is $\rho_\star=\sum_j\Upsilon_j\nu_j$. Here $R_{\rm e}$ is the face-on circularised half-light radius of the MGE, $\Upsilon_{\rm e}$ the $r$-band mass-to-light ratio at $R_{\rm e}$, and $\alpha<0$ corresponds to a heavier centre. On the sky, $\Upsilon_{\rm eff}$ is the light-weighted mean of $\Upsilon_j$ along each line of sight, computed analytically from the projected Gaussians and, for a spectral bin, light-weighted over its spaxels. A single $\Upsilon_{\rm eff}$ per line of sight is an approximation: orbits at different depths along it share the same conversion between mass and light, which matters mainly in the centre, where bulge, bar, and disc overlap. Because $\Upsilon_j$ depends only on the size of a Gaussian, the photometric components share the mass-to-light ratio of the Gaussians that describe them: the compact bulge Gaussians and the inner bar Gaussians carry the central value, the extended disc Gaussians the outer one.

The photometric constraint is the observed stellar surface density
\begin{equation}
    \Sigma_\star(X,Y)=\Upsilon_{\rm eff}(X,Y)\,I_r(X,Y),
    \label{eq:observed_surface_density}
\end{equation}
where $I_r$ is the $r$-band surface brightness of the image in L$_\odot$\,kpc$^{-2}$. Because $\Upsilon_{\rm eff}$ depends on $\Upsilon_{\rm e}$ and $\alpha$, this target changes from one trial potential to the next. The same factor, averaged over the spaxels of a bin, converts the orbit masses into the light seen by the spectra (Sect.~\ref{sec:ssp_fit}).

\textbf{Dark matter halo.} The halo follows a flattened NFW profile
\citep{1997ApJ...490..493N},
\begin{equation}
    \rho_{\rm h}(m)=\frac{\rho_0}{(m/r_s)^\gamma(1+m/r_s)^{3-\gamma}},
    \qquad m^2=x^2+y^2+z^2/q_{\rm h}^2 ,
    \label{eq:gnfw_density}
\end{equation}
with $\gamma=1$; a generalised NFW profile \citep{1996MNRAS.278..488Z}, with a free inner slope $\gamma$, is also supported. The kinematic data rarely extend beyond a few $R_{\rm e}$, where $\rho_0$ and $r_s$ are strongly degenerate. We therefore parametrise the halo at its virial radius, by the concentration $c=R_{200}/r_s$ and by the ratio of the virial mass to the total stellar mass of the model, $M_{200}/M_\star$, where $M_\star$ follows from the mass-to-light ratio of the model (Eq.~\ref{eq:ml_gradient}) and $R_{200}$ encloses a mean density of 200 times the critical density at the redshift of the galaxy. For $q_{\rm h}<1$, $M_{200}$ is the mass inside the spheroid $m<R_{200}$, and $\rho_0$ follows analytically from $M_{200}$, $c$, and $q_{\rm h}$. Both $c$ and $M_{200}/M_\star$ can be bounded on physical grounds, and $r_s$ is free to lie inside or outside the field of view. The flattening $q_{\rm h}$ is a free parameter, because with a spherical halo the stellar mass-to-light ratio can absorb dark mass concentrated towards the disc plane. We also record the dark mass $M_{\rm DM}(<R_{\rm ref})$ inside a sphere of radius $R_{\rm ref}$, the projected radius of the outermost IFU bin with stellar kinematics, which is better constrained by the data than $M_{200}$ and serves as the free halo parameter in the applications below.

\textbf{Total potential and bar rotation.} The potential $\Phi=\Phi_\star+\Phi_{\rm h}$ is obtained from the one-dimensional integral for Gaussian densities and from spheroidal quadrature for the halo; gas and a central black hole are neglected: for $M_{\rm BH}\sim10^8$\,M$_\odot$ and $\sigma\sim150$\,km\,s$^{-1}$ the sphere of influence ($\approx20$\,pc) is two orders of magnitude smaller than the MaNGA PSF (1.4--4\,kpc at the redshifts of our sample). The bar figure rotates with a constant pattern speed $\Omega_{\rm p}$ about the disc normal, and orbits are integrated in the corotating frame, where the Jacobi integral
\begin{equation}
    E_{\rm J}=\tfrac{1}{2}|\boldsymbol{v}_{\rm rot}|^2+\Phi
    -\tfrac{1}{2}\Omega_{\rm p}^2(x^2+y^2)
    \label{eq:effective_potential_jacobi}
\end{equation}
is conserved. The sign of $\Omega_{\rm p}$ is free and $\Omega_{\rm p}=0$ for galaxies without a bar in the photometric decomposition.  The free parameters of the model are thus $\boldsymbol{\theta}=(c,M_{200}/M_\star,q_{\rm h},\Omega_{\rm p},\Upsilon_{\rm e},\alpha,h_z)$. In this paper we tie $c$ to $M_{200}$ through the concentration--mass relation of \citet{2014MNRAS.441.3359D} and use the dark mass $M_{\rm DM}(<R_{\rm ref})$ in place of $M_{200}/M_\star$, so that $\boldsymbol{\theta}=(M_{\rm DM}(<R_{\rm ref}),q_{\rm h},\Omega_{\rm p},\Upsilon_{\rm e},\alpha,h_z)$ (Sect.~\ref{sec:fiducial_search}). The resulting mass model of \fiducial{} is shown in Sect.~\ref{sec:fiducial_mass}.

Trial potentials are required to have a stellar-to-dark mass ratio between 0.03 and 30 within 30\,kpc and a ratio $M_\star/M_{200}$ below the cosmic baryon fraction, 0.16 \citep{2020A&A...641A...6P}. We also record the bar rotation parameter $\mathcal{R}=R_{\rm CR}/a_{\rm bar}$, where $R_{\rm CR}$ is defined by $v_{\rm c}(R_{\rm CR})=|\Omega_{\rm p}|R_{\rm CR}$ with the azimuthally averaged circular speed, and $a_{\rm bar}$ is the extent along the bar of the isodensity contour of maximum ellipticity of the face-on, deprojected MGE of all components. 
Only the initial Sobol design of the search (Sect.~\ref{sec:potential_search}) skips trials with $\mathcal{R}$ outside 0.8--2.5, to avoid spending the first models on implausibly fast or slow bars; CMA-ES may leave this range, so that the pattern speed is determined by the data rather than by the assumption of a fast bar.

\subsection{Orbit library}
\label{sec:orbit_library}

For each trial potential we integrate a library of orbits following the orbit-superposition approach of \citet{1979ApJ...232..236S}, generalised to a potential that is stationary in a rotating frame
\citep{2020ApJ...889...39V}. The main set of initial conditions is drawn in the $(x,z)$ plane of the bar frame with velocity perpendicular to it, as in triaxial Schwarzschild models \citep{2008MNRAS.385..647V}. For 33 reference radii $r_\ell$, spaced logarithmically between 0.5 and 40\,kpc, we define the energy labels $\mathcal{E}_\ell=\Phi(r_\ell,0,0)$ and start orbits at
\begin{equation}
    \boldsymbol{x}_0=(r\cos\psi,\,0,\,r\sin\psi),\qquad
    \boldsymbol{v}_0=\left(0,\ \pm\sqrt{2\big[\mathcal{E}_\ell-\Phi(\boldsymbol{x}_0)\big]},\ 0\right),
    \label{eq:xz_start_space}
\end{equation}
where $\boldsymbol{v}_0$ is the inertial velocity expressed in the bar frame. We use 14 angles $\psi$, concentrated towards the disc plane and stopping $5^\circ$ short of the rotation axis, both senses of rotation, and sixteen radii $r$ per angle. The radial range of each energy shell is adapted to the potential: it extends from the radius of the thinnest tube orbit, located by short pilot integrations, to the zero-velocity surface $\Phi=\mathcal{E}_\ell$, which avoids spending orbits on regions of phase space that the shell does not reach. Since $\mathcal{E}_\ell$ is an inertial energy, the starts of one shell have
different Jacobi integrals in a rotating potential, which spreads the library in $E_{\rm J}$. In some cases disc stars can be poorly represented by this start space at low inclination, hence, we add planar orbits launched tangentially, in both senses of rotation,  at five speeds between 0.85--1.15 times the azimuthally averaged circular speed, at 42 radii spaced logarithmically between 0.5 and 25\,kpc, five further radii between $0.9R_{\rm CR}$ and $1.1R_{\rm CR}$, and three azimuths. 
In total, 
16\,194 initial conditions are integrated for each trial potential. Each orbit is integrated for 100 azimuthal periods of the circular orbit with its starting energy, so that inner and outer orbits are phase-mixed to the same degree. Orbits that spend less than 1 per cent of their time in the pixels of the surface-density fit, or cover fewer than ten of them, and orbits that escape beyond 80\,kpc are discarded, which leaves 13\,900--15\,900 orbits per library (Table~\ref{tab:orbit_numbers}).

The equations of motion in the rotating frame, including the Coriolis and centrifugal terms, are integrated with an adaptive eighth-order Runge--Kutta scheme (DOP853; \citealt{Hairer1993}), and stored at $10^4$ equally spaced times so that the residence time in any cell is proportional to the number of samples. Orbits whose relative Jacobi-integral error exceeds $10^{-5}$ are re-integrated with tighter tolerances. Each orbit is combined with its three images under reflection about the disc plane and rotation by $\pi$ about the $z$ axis, the symmetries of the barred potential; the four copies share a single weight. This halves the statistical noise of the orbit cubes and enforces the symmetry of the model.

\subsection{Orbit spectral cubes and forward model}
\label{sec:spectral_forward}

\begin{figure*}[tp]
    \centering
    \includegraphics[width=\textwidth]{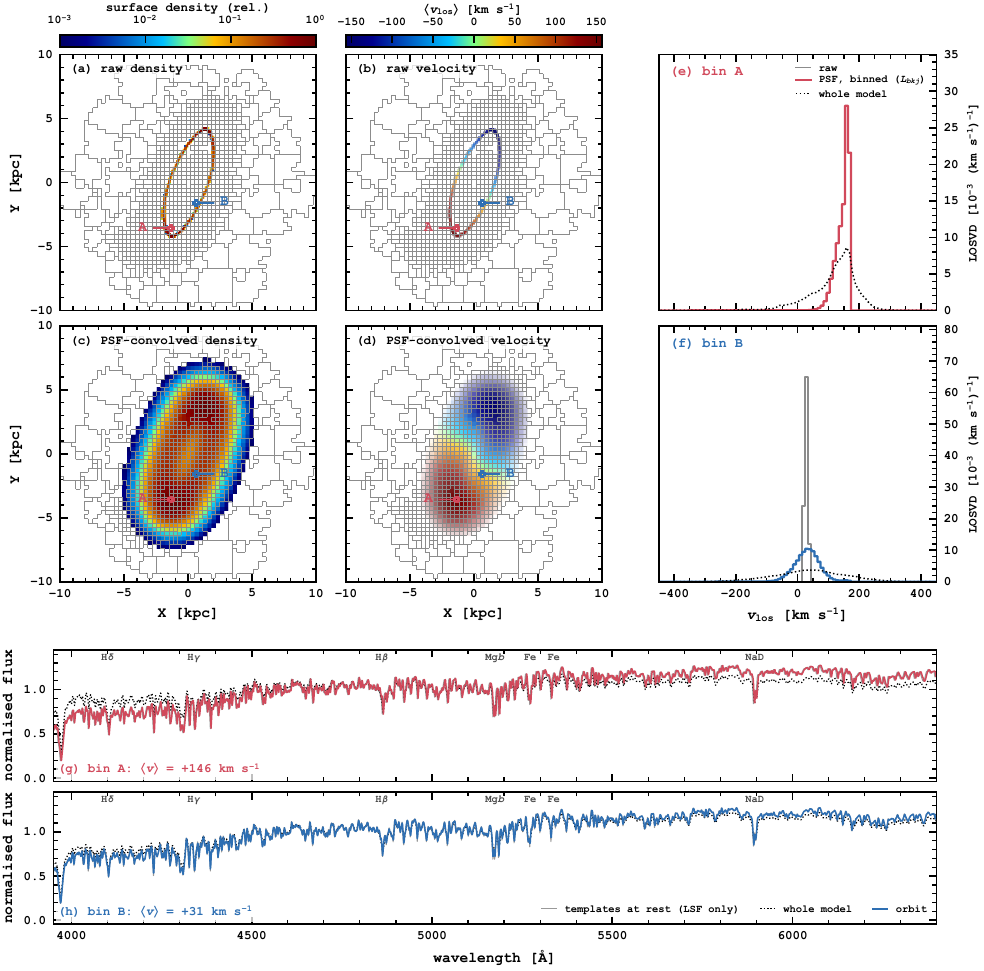}
    \caption{From an orbit to its contribution to the model, for a bar-supporting orbit in the best model of \fiducial{}. (a, b) Projected surface density and mean line-of-sight velocity of the orbit, including its three symmetric images, on the sky before PSF convolution. (c, d) The same on the spaxel grid after convolution with the wavelength-averaged spectroscopic PSF. 
    (e, f) LOSVDs of the orbit in two bins, A at the line-of-sight extreme of the orbit and B near its minor axis: from the orbit samples falling in the bin without PSF (grey), and the PSF-convolved, binned $L_{bkj}$ used in the fit (colour), on the 10\,km\,s$^{-1}$ velocity grid, compared with the LOSVD of the whole model in the same bin (dotted). 
    (g, h) Model spectrum of the orbit in bins A and B over the whole fitted range, without masks, $\sum_t w^{(t)}_j K^{(t)}L_{b\cdot j}$ with the template shares of the orbit (colour), compared with the same optimal templates at rest, broadened by the LSF only (grey), and with the spectrum of the whole model in the bin (dotted); each spectrum is normalised to its mean flux.}
    \label{fig:forward_model}
\end{figure*}

The key element of \specorbit{} is that every orbit is turned into an IFS cube, so the model is compared with the spectra themselves rather than with LOSVD moments extracted from them. This uses the full information content of the line profiles, avoids the truncation of G-H expansions, and propagates the spectral noise directly into the orbit weights. The projected samples of orbit $j$ are binned on a fine spatial grid (cells $p$ of area $\Delta A$, finer than the spaxels; the grid extends beyond the edge of the IFU by the size of the PSF, so that light scattered into the field of view by the PSF is included) and on a velocity grid from $-500$ to $+500$\,km\,s$^{-1}$ with 101 bins of 10\,km\,s$^{-1}$, well below the instrumental dispersion:
\begin{equation}
 H_{jpk}=\frac{1}{N_j\Delta A}\sum_{s=1}^{N_j}
    \mathbf{1}_p(X_{js},Y_{js})\,\mathbf{1}_k(v_{{\rm los},js}).    \label{eq:orbit_losvd_histogram}
\end{equation}
Here $s=1,\dots,N_j$ runs over the samples of orbit $j$, its $10^4$ time samples and their three symmetric images ($N_j=4\times10^4$; Sect.~\ref{sec:orbit_library}), $(X_{js},Y_{js})$ and $v_{{\rm los},js}$ are the projected position and line-of-sight velocity of sample $s$, and $\mathbf{1}_p$ and $\mathbf{1}_k$ are the indicator functions of spatial cell $p$ and velocity bin $k$. The normalisation includes samples outside the grid, so the LOSVD of each cell retains the fraction of the orbit's time spent there, which links the spectra of different apertures. In logarithmic wavelength $u=\ln\lambda$ a Doppler shift is a translation, and the spectrum of a cell is the convolution of the template spectrum $T$ with the orbital LOSVD $\mathcal{L}_{jp}(v)$, of which $H_{jpk}$ is the histogram on the velocity grid,
\begin{equation}
    S_{jp}(u)=\int\mathcal{L}_{jp}(v)\,T(u-v/c)\,\mathrm{d}v ,
    \label{eq:orbit_template_convolution}
\end{equation}
evaluated as a discrete convolution with the template kernel $K_{\ell k}$, the template $T$ shifted to velocity bin $k$ and sampled at the observed wavelength $\lambda_\ell$. The template already includes the instrumental broadening (Sect.~\ref{sec:data_preparation}), and no parametric form is imposed on the LOSVD (Fig.~\ref{fig:forward_model}).

The cell spectra are convolved with the spectroscopic PSF, averaged over native spaxels, and summed over the spaxels of each bin. Because spatial and spectral operations act on different indices, they commute, and the model is factorised as
\begin{equation}
    L_{bkj}=\sum_p R_{bp}H_{jpk},\qquad
    F^{\rm dyn}_{\ell b}=\sum_{t}\sum_{j,k}K^{(t)}_{\ell k}\,L_{bkj}\,w^{(t)}_j,
    \qquad w^{(t)}_j\ge0,
    \label{eq:spectral_forward_model}
\end{equation}
where $R_{bp}$ is the PSF and aperture response of bin $b$, $L_{bkj}$ the binned orbital LOSVD, and $t$ runs over the one or two templates. Storing $L$ and $K$ instead of a full spectrum for every orbit--bin pair reduces the memory by the ratio of fitted wavelengths to velocity bins, about 20. We use the PSF averaged over the fitted range, since the MaNGA PSF changes only modestly between 3950 and 6400\,\AA{}; a wavelength-dependent PSF is, nevertheless, supported in \specorbit{}.

\subsection{Dynamical fit}
\label{sec:joint_fit}

For a given potential, the orbit mass weights $\boldsymbol{w}$ are found by fitting the stellar surface density and the binned spectra simultaneously, with a penalty that keeps the orbital distribution smooth. They minimise
\begin{equation}
    \mathcal{Q}(\boldsymbol{w})=
    \frac{\mu_{\rm d}}{N_{\rm d}}\,\mathcal{D}(\boldsymbol{w})
    +\frac{\mu_{\rm s}}{N_{\rm s}}\,\mathcal{S}(\boldsymbol{w})
    +\mu_{\rm r}\Lambda\,\mathcal{G}(\boldsymbol{w}),
    \qquad \boldsymbol{w}\ge0,
    \label{eq:regularised_objective}
\end{equation}
where $\mathcal{D}$ is the misfit of the surface density, $\mathcal{S}$ that of the spectra, and $\mathcal{G}$ a measure of the roughness of the orbital distribution; $N_{\rm d}$ and $N_{\rm s}$ are the numbers of photometric and spectral data points, $\mu_{\rm d}$ and $\mu_{\rm s}$ set the relative weight of the two data terms.  The factor $\Lambda=\boldsymbol{w}_0^{\rm T}\mathsf{H}\,\boldsymbol{w}_0/\mathcal{G}(\boldsymbol{w}_0)$, with $\mathsf{H}$ the Hessian of the two data terms and $\boldsymbol{w}_0$ the unregularised solution, normalises the penalty to the data terms, so that $\mu_{\rm r}$ is dimensionless and can be compared between trial potentials. All three terms are quadratic in $\boldsymbol{w}$, so the fit is a convex quadratic programme. We solve it with the interior-point method of \textsc{CVXOPT}\footnote{\url{https://cvxopt.org}} from normal equations accumulated over blocks of bins, so that the full spectral design matrix is never stored. The three terms and their weights are described below.

\textbf{Density term.} With $\mathsf{A}_{\rm d}$ the PSF-convolved surface density of each orbit in the photometric pixels and $\boldsymbol{d}$ the observed stellar surface density $\Sigma_\star$ in these pixels (Eq.~\ref{eq:observed_surface_density}), the model surface density is $\mathsf{A}_{\rm d}\boldsymbol{w}$, with $w_j=\sum_tw^{(t)}_j$, and $\mathcal{D}(\boldsymbol{w})=\|\widehat{\mathsf{A}}_{\rm d}\boldsymbol{w}-\widehat{\boldsymbol{d}}\|^2$, where the hats denote division by the rms of $\boldsymbol{d}$. The photometry thus fixes the mass of each orbit, while the spectra fix how it is shared between the templates. The residuals are not divided by the measurement errors, because they are dominated by systematics of the mass model rather than by noise; their scale is absorbed into $\mu_{\rm d}$.

\textbf{Spectral term.} Each bin spectrum $\boldsymbol{f}_b$ and its model columns are divided by the summed observed flux, $S_b=\sum_\ell f_{\ell b}$, which keeps the problem linear while removing the dynamic range of the surface brightness. Pixels are weighted by
\begin{equation}
    \sigma_{{\rm eff},\ell b}^2=\sigma_{\ell b}^2+\eta^2f_{\ell b}^2,
    \qquad \eta=0.01,
    \label{eq:fit_effective_noise}
\end{equation}
where $f_{\ell b}$ and $\sigma_{\ell b}$ are the flux and error of bin $b$ at pixel $\ell$, i.e. $F_b$ and $\epsilon_b$ of Eq.~(\ref{eq:binned_spectra}) at that wavelength, with the spaxel errors $\epsilon_p$ taken from the inverse variance of the MaNGA cube. The 1\% floor represents the residual template mismatch, measured to be about 1\% of the flux in bins with S/N\,$>45$, which in high-S/N central bins exceeds the formal noise and would otherwise let a few bins dominate the fit. Low-frequency differences between the template and the data (flux calibration, sky
subtraction, dust) are absorbed by an additive Legendre polynomial of degree two in each bin. An additive term, unlike a multiplicative one, keeps the model linear in $\boldsymbol{w}$, and its coefficients can be eliminated analytically. With $\mathsf{W}_b=\mathrm{diag}(S_b/\sigma_{\rm eff})$, $\mathsf{A}_b$ the spectral design matrix of bin $b$, with columns $K^{(t)}_{\ell k}L_{bkj}$ summed over $k$, and $\mathsf{\Pi}_b$ the projector onto the orthogonal complement of the weighted polynomial basis, the spectral residual is:
\begin{equation}
    \boldsymbol{r}_b(\boldsymbol{w})=\mathsf{\Pi}_b\mathsf{W}_b\left(\mathsf{X}_b\boldsymbol{w}-\boldsymbol{y}_b\right),
    \qquad \boldsymbol{y}_b=\boldsymbol{f}_b/S_b,\ \mathsf{X}_b=\mathsf{A}_b/S_b,
    \label{eq:weighted_continuum_projection}
\end{equation}
which equals the residual minimised over the polynomial coefficients. The spectral term is $\mathcal{S}(\boldsymbol{w})=\sum_b\|\widehat{\boldsymbol{r}}_b(\boldsymbol{w})\|^2$, with the residuals divided by the rms of the weighted data, and $\chi^2_{\rm s}=\sum_b\|\boldsymbol{r}_b\|^2$ is the spectral $\chi^2$ of the dynamical model. More generally, for any model $F_{\ell b}$ of the binned spectra we write $\chi^2=\sum_{\ell,b}(f_{\ell b}-F_{\ell b})^2/\sigma_{{\rm eff},\ell b}^2$, summed over the $N_{\rm pix}$ unmasked pixels of all fitted bins ($N_{\rm pix}=N_{\rm s}$, the number of spectral data points of Eq.~\ref{eq:regularised_objective}), and quote $\chi^2/N_{\rm pix}$ as the $\chi^2$ per pixel.

Because the spectral residuals are normalised by the data, the spectral block constrains the fractional contribution of each orbit to the light of each bin, but not the total mass of the orbits, which is set by the density block; the mass-to-light ratio is therefore determined by the outer parameters ($\Upsilon_{\rm e}$, $\alpha$).

For large datasets the spectral block can be restricted to subsets of bins distributed uniformly over the field: targets drawn from a scrambled two-dimensional Sobol sequence are matched one-to-one to bin centres \citep{2008SJSC...30.2635J}, with the same subsets used for all potentials. For the MaNGA galaxies, the number of bins at the target S/N is small enough ($\lesssim1000$) that every model is fitted to all bins.

\begin{figure}[tp]
    \centering
    \includegraphics[width=\columnwidth]{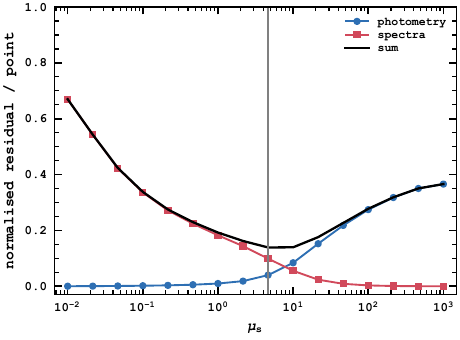}
    \caption{Relative weight of the photometry and the spectra in the fit of the orbit weights for \fiducial{}. Photometric (blue) and spectral (red) residuals per data point as functions of $\mu_{\rm s}$ at $\mu_{\rm d}=1$, for one model at fixed $\boldsymbol{\theta}$, each rescaled to $[0,1]$ between its values in the photometry-only and spectra-only limits, and their sum (black). The vertical line marks the minimum of the sum, which gives the adopted $\mu_s$; it is kept fixed for all models of the search.    
    }
    \label{fig:fit_weighting}
\end{figure}

\textbf{Weights of the data terms.} Since $\mathcal{D}$ is not a $\chi^2$, the relative weight $\mu_{\rm s}/\mu_{\rm d}$ cannot be fixed a priori. We scan $\mu_{\rm s}$ over $10^{-2}$--$10^3$ at $\mu_{\rm d}=1$ and rescale the residual of each term to the interval between its values in the photometry-only and spectra-only limits (Fig.~\ref{fig:fit_weighting}). The sum of the two rescaled residuals has a shallow minimum between $\mu_{\rm s}\approx1$ and 10; at $\mu_{\rm s}=1$ the spectral residual is within 5\% of its minimum over the scan, while the photometric residual is still close to its photometry-only limit. In practice, $\mu_{\rm s}$ is scanned for each of the first eight models of the search, and the mean of the selected values is then fixed for all further models. The scores of these first eight models are rescaled to the adopted $\mu_{\rm s}$, so that they can be compared with those of the rest of the search.

\begin{figure*}[tp]
    \centering
    \includegraphics[width=\textwidth]{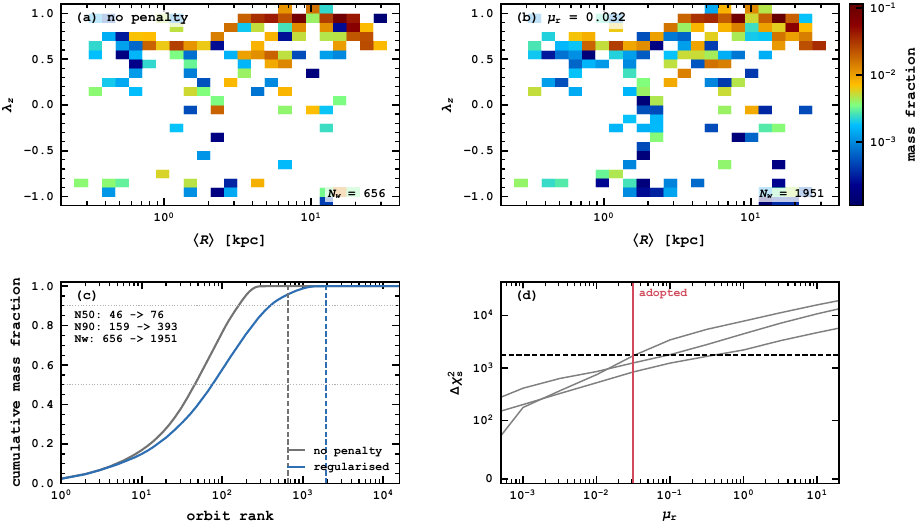}
    \caption{Effect of the orbit regularisation for the best model of \fiducial{}. (a, b) Fraction of the stellar mass in the plane of mean radius and circularity $\lambda_z$ (Eq.~\ref{eq:orbit_circularity}) without (a) and with (b) the penalty of Eq.~(\ref{eq:graph_penalty}) at the adopted $\mu_{\rm r}=3.2\times10^{-2}$.
    The number of orbits with weights above $10^{-5}$ of the maximum, $N_w$ (as in Table~\ref{tab:orbit_numbers}), is given in the bottom right corner. (c) Cumulative mass fraction against the rank of the orbit weight, without the penalty (grey) and with it (blue), with the numbers of orbits holding 50 and 90\% of the mass and $N_w$ (dashed vertical lines). 
    (d) Choice of $\mu_{\rm r}$: change of the spectral $\chi^2_{\rm s}$ (Sect.~\ref{sec:joint_fit}) with respect to the unregularised solution, $\Delta\chi^2_{\rm s}(\mu_{\rm r})$, in the three models scanned at the start of the search (grey), the tolerance $\Delta\chi^2_{\rm tol}=\sqrt{2N_{\rm pix}}$~(dashed) and the median of the selected values, which is adopted for all models (red). The penalty connects neighbouring orbits in the five-dimensional proxy space of Eq.~(\ref{eq:graph_penalty}), of which this plane is a projection, so it does not smooth the map cell by cell; $\mu_{\rm r}$ is the largest value that keeps $\Delta\chi^2_{\rm s}$ within the tolerance (d).}
    \label{fig:regularisation}
\end{figure*}

\textbf{Regularisation term.} Neighbouring orbits in phase space can have nearly identical observables, so the weights that minimise the data terms of Eq.~(\ref{eq:regularised_objective}) alone are not unique and tend to concentrate on a small subset of the library, particularly with the interior-point solver. The penalty $\mathcal{G}$ therefore smooths the weights in a space of approximate integrals of motion, as is common in Schwarzschild modelling (e.g. \citealt{2008MNRAS.385..647V}). Since the orbits are integrated numerically in a rotating, triaxial potential, the actions are not available, and we use time averages over each orbit in the bar frame as proxies: the mean cylindrical radius $\langle R\rangle$; the circularity
\begin{equation}
    \lambda_z=\frac{\langle L_z\rangle}{\langle R\rangle\,v_{\rm c}(\langle R\rangle)},
    \label{eq:orbit_circularity}
\end{equation}
which varies continuously through $L_z=0$, from $+1$ for cold prograde to $-1$ for cold retrograde orbits; the radial excursion $\Delta R=(R_{95}-R_{5})/2$ and the vertical excursion $\Delta z=|z|_{95}$, where the subscripts denote percentiles over the orbit, as proxies of the radial and vertical actions; and $\langle\cos2\phi\rangle$, which measures the alignment with the bar. Each orbit $j$ is placed at
$\boldsymbol{\xi}_j=(\log\langle R\rangle,\lambda_z,\Delta R/\langle R\rangle, \Delta z/\langle R\rangle,\langle\cos2\phi\rangle)$, each coordinate being scaled by half its 16--84\% range over the library, and connected to its $N_{\rm nb}=10$ nearest neighbours, which defines a set of edges $\mathcal{K}$. Then the penalty is
\begin{equation}
    \mathcal{G}(\boldsymbol{w})=\sum_t\sum_{(i,j)\in\mathcal{K}}
    \left(\varrho_iw^{(t)}_i-\varrho_jw^{(t)}_j\right)^2,
    \label{eq:graph_penalty}
\end{equation}
where $\varrho_j\propto d_j^{-5}$ is the local density of the library in the five-dimensional proxy space, with $d_j$ the distance to the $N_{\rm nb}$th neighbour, normalised to its median and restricted to 0.05--20. The product $\varrho_jw_j$ is the mass per unit volume of the proxy space, so the penalty smooths the orbital distribution rather than the weights, whose distribution reflects the uneven sampling of the start space. Figure \ref{fig:regularisation} illustrates the effect of the penalty for the best model of MaNGA 8140-12703. 
The strength $\mu_{\rm r}$ is chosen as the largest value for which $\chi^2_{\rm s}$ rises by less than $\sqrt{2N_{\rm s}}$ above the unregularised solution. It is determined in three models at the start of the search and then fixed (Fig. \ref{fig:regularisation}d). The library itself is unchanged, with 15 904 orbits, but the penalty spreads the mass over more of them. The number of orbits with weights above $10^{-5}$ of the maximum grows from $N_w = 656$ to 1951, while about 400 orbits still carry 90\% of the mass (Fig. \ref{fig:regularisation}c).

\subsection{Search over the potential parameters}
\label{sec:potential_search}

Each trial potential requires a new orbit library and a new solution of Eq.~(\ref{eq:regularised_objective}), and the dependence of the fit on $\boldsymbol{\theta}$ is not smooth because the set of active orbits changes discretely. We therefore use a derivative-free search in the unit hypercube spanned by the bounds of the parameters: $M_{\rm DM}(<R_{\rm ref})=10^{10}$--$10^{12}$\,M$_\odot$, $q_{\rm h}=0.3$--1, $\Omega_{\rm p}=-80$ to 80\,km\,s$^{-1}$\,kpc$^{-1}$, $\Upsilon_{\rm e}=0.5$--6, $\alpha=-2$ to 0.5, and $h_z=0.05$--2\,kpc, with $M_{\rm DM}$, $\Upsilon_{\rm e}$ and $h_z$ sampled logarithmically. Trials that violate the mass conditions of Sect.~\ref{sec:potential} are rejected before their orbits are integrated, which saves computing time.

Models that pass these conditions are ranked by
\begin{equation}
    F(\boldsymbol{\theta})=\frac{\mu_{\rm d}}{N_{\rm d}}\,\mathcal{D}(\boldsymbol{w^*})
    +\frac{\mu_{\rm s}}{N_{\rm s}}\,\mathcal{S}(\boldsymbol{w^*})
    \label{eq:outer_default_score}
\end{equation}
evaluated at the optimal, regularised weights $\boldsymbol{w}^*(\boldsymbol{\theta})$ of Eq.~(\ref{eq:regularised_objective}). The penalty itself is not part of $F$, so that potentials are ranked by their fit to the data alone. The search starts with 64 points of a scrambled Sobol sequence~\citep{2008SJSC...30.2635J}, which covers the parameter space more uniformly than random sampling, replacing points that violate the mass conditions (Sect.~\ref{sec:potential}). It continues with the covariance matrix adaptation evolution strategy (CMA-ES;~\citealt{2016arXiv160400772H}), initialised at the rank-weighted mean of the five best Sobol models with a step size of 0.25 of the parameter range, and with populations of 16 models evaluated in parallel; candidates that violate the mass conditions are redrawn. CMA-ES is robust to noisy, non-smooth objectives and requires only the ranking of the models. The adopted solution is the best model found; the CMA-ES distribution describes the search and is not a posterior (Sect.~\ref{sec:fiducial_search}). 

\subsection{Stellar populations at fixed kinematics}
\label{sec:ssp_fit}

In the dynamical fit, every orbit is assigned the light of a fixed stellar template, a mixture of individual stellar spectra chosen to match the absorption lines of the galaxy, which carries no information on its stellar populations.  We now replace this template by a mixture of SSP spectra, keeping the orbits, their LOSVDs $L_{bkj}$, and their weights $w_j$ fixed. The data therefore constrain how the light of each orbit is distributed in age and metallicity, while the dynamics remains that of the best model. This sequential approach exploits the fact that the kinematic information is carried mainly by line shapes and positions and the population information mainly by line strengths and ratios, and it keeps the population fit free of trade-offs with the potential.

\textbf{SSP templates.} We use the XSL SSP models of \citet{2022A&A...661A..50V}, based on the same empirical library as the kinematic templates, with PARSEC/COLIBRI isochrones and a Salpeter initial
mass function. We retain ages up to 14\,Gyr and $-2.5\le[\mathrm{M/H}]\le0.5$, which gives 200 templates. \specorbit{} also accepts libraries with an [$\alpha$/Fe] axis, such as sMILES \citep{2023MNRAS.523.3450K}, in which case the regularisation below acts on the three-dimensional grid of age, metallicity, and [$\alpha$/Fe]; this is relevant for the centres of massive discs, where the XSL models, computed for scaled-solar abundances, fit worse than the empirical kinematic emplates~\citep{2005ApJ...621..673T, 2015MNRAS.449.1177V}. The SSPs are converted to vacuum wavelengths, broadened to the MaNGA LSF, resampled onto the logarithmic grid of the kinematic templates, and normalised to the same mean flux in the fitted range, so that light fractions summing to unity conserve the orbit light of the dynamical solution.

\textbf{Forward stellar population model.} Let $u_{jn}\ge0$, with $\sum_nu_{jn}=1$, be the
light fraction of SSP $n$ in orbit $j$, and $K^{(n)}$ the kernel of Eq.~(\ref{eq:spectral_forward_model}) built from SSP $n$. The model of bin $b$ is
\begin{equation}
    \boldsymbol{F}_b=P_b(\lambda)\sum_n\mathsf{K}^{(n)}\sum_j L_{b\cdot j}\,w_j\,u_{jn},
    \label{eq:ssp_forward_model}
\end{equation}
where $P_b$ is a multiplicative Legendre polynomial of degree six, including a free flux scale. In contrast to the dynamical fit, we use a multiplicative polynomial here: the SSPs differ from the empirical
kinematic templates by a smooth continuum shape of a few per cent, and an additive polynomial would dilute the line strengths, biasing ages and metallicities. Before any population fit we verify that
Eq.~(\ref{eq:ssp_forward_model}) with the kinematic templates and weights reproduces the saved dynamical model to numerical precision, which tests the LOSVDs, kernels, and bin bookkeeping. The weights $w_j$ are stellar masses (Sect.~\ref{sec:joint_fit}), and the light of orbit $j$ in bin $b$ is $w_j/\Upsilon_{\rm eff}(b)$. Since all orbits in a bin share the same $\Upsilon_{\rm eff}(b)$, this conversion is a constant per bin and is absorbed by $P_b$, so Eq.~(\ref{eq:ssp_forward_model}) can be written with the dynamical masses, and $u_{jn}$ remains the light fraction of SSP $n$ in orbit $j$. Only orbits carrying more than $10^{-5}$ of the maximum weight are included; together they carry all but a negligible fraction of the light.

\textbf{Orbit-based mixtures.} The orbit fractions $\mathsf{U}=(u_{jn})$
minimise
\begin{equation}
    f(\mathsf{U})=\chi^2(\mathsf{U})+\lambda N_{\rm pix}\sum_j\frac{w_j}{\sum_iw_i}\,
    \|\mathsf{D}\boldsymbol{u}_j\|^2,
    \label{eq:ssp_orbit_objective}
\end{equation}
where $\chi^2$ is the spectral $\chi^2$ defined in Sect.~\ref{sec:joint_fit}, here with the multiplicative polynomials $P_b$ in the model, and $\mathsf{D}$ is the second-order finite-difference operator on the age--metallicity grid of the SSPs; a regularisation over the spectral similarity of the SSPs is compared in Appendix~\ref{app:ssp_regularisation}. The regularisation favours smooth star formation and enrichment histories within each orbit, as in pPXF \citep{2017MNRAS.466..798C}, and is weighted by the orbit light so that faint orbits are not over-regularised. The strength $\lambda$ is set by the standard criterion that $\chi^2$ rises by
$\sqrt{2N_{\rm pix}}$ above its unregularised minimum \citep{1992nrca.book.....P}, determined by a scan of $\lambda$ from $1$ to $10^{-4}$ with warm starts. The problem has of order $10^5$ unknowns and is solved
without forming the orbit--pixel--template design matrix, by an accelerated projected-gradient method (FISTA; \citealt{BeckTeboulle2009}) on the per-orbit simplices, with per-orbit step sizes, since the orbit weights span many decades. The polynomials $P_b$ are refitted every ten iterations, which handles the strong coupling between the flux scale of a bin and the light of the orbits within it. 

\textbf{Single-population orbits.} Mixtures within an orbit can combine young and old SSPs to mimic intermediate populations or to adjust line profiles. As a complementary solution, we therefore assign a single SSP to each orbit, while every bin still sees the mixture of all orbits
that cross it. This mixed-integer problem is solved iteratively: starting from the SSP closest to the mean age and metallicity of each orbit in the continuous solution, the orbits are visited in order of decreasing light, and each is switched to the SSP that lowers $\chi^2$ the most given all other orbits, with the polynomials refitted after each sweep. The exact $\chi^2$ change of every candidate requires only the spectra of the orbit itself, which makes a sweep inexpensive. The continuous and single-population solutions bracket the range of population structures allowed by the data, and their
differences indicate which features are robust.

\textbf{Final solution products.} Each stellar population solution assigns to every orbit an age and metallicity~(and optionally [$\alpha$/Fe]) distribution and a population mass-to-light ratio
$\Upsilon^{\rm pop}_j=\sum_nu_{jn}\Upsilon_n$, where $\Upsilon_n$ is the mass-to-light ratio of SSP $n$. Grouping the orbits by age,
$q_{jg}=w_j\sum_{n\in g}u_{jn}$, gives the LOSVD of each age group in
every bin, up to the factor $\Upsilon_{\rm eff}(b)$, which does not affect
the velocity moments,
\begin{equation}
    \mathcal{L}_{g}(b,v_k)=\sum_jL_{bkj}\,q_{jg},
    \label{eq:age_group_losvd}
\end{equation}
from which we derive the maps of mean velocity, dispersion, and higher-order shape of each population. The intrinsic orbit properties (time-averaged radius, height, angular momentum, and the circularity
$\lambda_z$ of Eq.~(\ref{eq:orbit_circularity})) yield age--velocity-dispersion relations and age--metallicity distributions in orbit space.

\section{\fiducial{}: fiducial fit analysis}
\label{sec:fiducial_fit}

We now follow the solution for \fiducial{} through the stages of Sect.~\ref{sec:methods}: the search over the potential and the resulting mass model (Sect.~\ref{sec:fiducial_search}), the fit to the photometry and the spectra (Sect.~\ref{sec:manga_dynamics}), and the stellar populations of the orbits (Sect.~\ref{sec:manga_populations}). The figures illustrate what the method delivers with basic discussion of the obtained results.

\subsection{Dynamical fit}
\subsubsection{Search over the potential} \label{sec:fiducial_search}

The potential of \fiducial{} has six free parameters (Sect.~\ref{sec:potential}): the stellar mass-to-light ratio $\Upsilon_{\rm e}$~(at $R_{\rm e}$) and its radial slope $\alpha$~(Eq.~\ref{eq:ml_gradient}); the vertical scale height of the disc, $h_z$; the dark mass inside the radius of the outermost kinematic bin, $M_{\rm DM}(<R_{\rm ref})$, with $R_{\rm ref}=10.7$\,kpc ($1.2\,R_{\rm e}$); the halo flattening $q_{\rm h}$; and the bar pattern speed $\Omega_{\rm p}$. The halo is an NFW profile ($\gamma=1$) whose concentration follows the concentration--mass relation of \citet{2014MNRAS.441.3359D}, so that $M_{\rm DM}(<R_{\rm ref})$ fixes $\rho_0$, $r_s$ and $M_{200}$ for a given $q_{\rm h}$. The orbit weights and the template mixture are solved for at each trial potential (Eq.~\ref{eq:regularised_objective}), with $\mu_d=\mu_s=1$ and 
the regularisation strength frozen at $\mu_{\rm r}=0.032$ after the initial scans (Sect.~\ref{sec:joint_fit}, Fig.~\ref{fig:regularisation}d).

\begin{figure*}[tp]
\centering
\includegraphics[width=\textwidth]{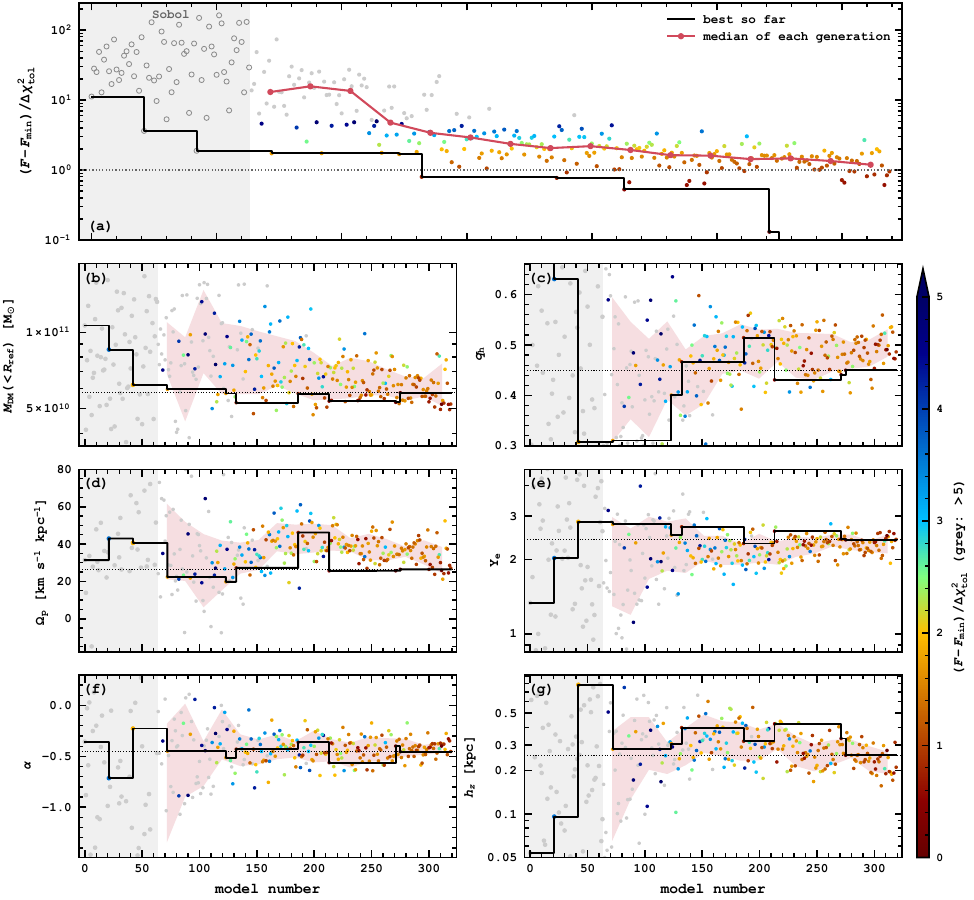}
\caption{Convergence of the parameter search for \fiducial{}.
(a) Merit function of each model relative to the final best, in units of the tolerance $\Delta\chi^2_{\rm tol}=\sqrt{2N_{\rm pix}}$, against model number. The shaded region is the initial Sobol design. The black step line is the best value and the red line is the median of each CMA-ES generation. (b--g) Sampled parameters of each model, coloured by $(F-F_{\rm min})/\Delta\chi^2_{\rm tol}$ (grey: more than 5). The red band is the 16--84 per cent range of each generation, the black step line is the parameter of the best model, and the dotted line is the final best value.}
\label{fig:convergence}
\end{figure*}

The progress of the search is shown in Fig.~\ref{fig:convergence}. The 64 Sobol models span the prior and locate the region of low $F$: the best of them lies $1.9\,\Delta\chi^2_{\rm tol}$ above the final optimum, where $\Delta\chi^2_{\rm tol}=\sqrt{2N_{\rm pix}}=1751$ for the $N_{\rm pix}=1.53\times10^6$ fitted spectral pixels. This tolerance, the standard deviation of $\chi^2$ for $N_{\rm pix}$ degrees of freedom, is the usual threshold for acceptable models in orbit-superposition modelling \citep[e.g.][]{2009MNRAS.398.1117V, 2018NatAs...2..233Z}. CMA-ES then contracts the population around this region: the median $F-F_{\rm min}$ of a generation drops from 13--16 to $1.2\,\Delta\chi^2_{\rm tol}$ in 16 generations. The best model came within $\Delta\chi^2_{\rm tol}$ of the final optimum in the fifth generation. The four later improvements are of 0.03--0.4\,$\Delta\chi^2_{\rm tol}$ each, the last one at model 275. The search can therefore still lower $F$, but only by amounts below the tolerance. These later improvements no longer move the parameters by more than their range among the acceptable models: in the last generation the 16--84 per cent ranges are 0.48--0.53 in $q_{\rm h}$, 2.1--2.5 in $\Upsilon_{\rm e}$, and $-0.46$ to $-0.36$ in $\alpha$. We therefore stop the search once $F$ improves by less than $\Delta\chi^2_{\rm tol}$ over several generations and the parameters of the best model are stable, rather than at a fixed number of models. $\Omega_{\rm p}$ and $h_z$ remain the most loosely sampled parameters (24--38\,km\,s$^{-1}$\,kpc$^{-1}$ and 0.19--0.27\,kpc in the last generation). The latter likely reflects not a poor precision but rather the shape of the objective function, which depends on both the data input and the mass/potential models parameterisation.

\begin{figure*}[tp]
    \centering
    \includegraphics[width=0.75\textwidth]{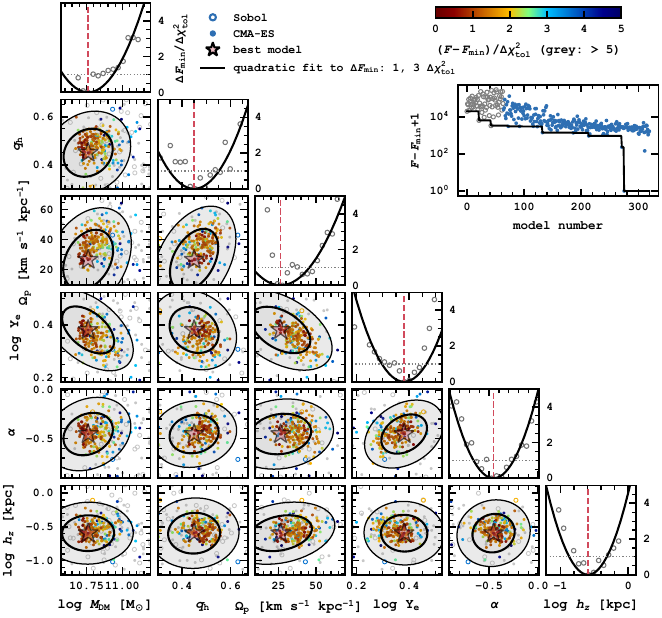}
    \caption{Search over the potential parameters for \fiducial{}.
    Off-diagonal panels: projections of the evaluated models, coloured by $(F-F_{\rm min})/\Delta\chi^2_{\rm tol}$ (Eq.~\ref{eq:outer_default_score}), with $\Delta\chi^2_{\rm tol}=\sqrt{2N_{\rm pix}}$; models beyond $5\Delta\chi^2_{\rm tol}$ are grey. Open circles are the initial Sobol points, filled circles the CMA-ES models, and the star the adopted model. In each panel, the lowest $F$ found among the models in cells of a regular grid is approximated by a quadratic form with its minimum at the adopted model, and the ellipses mark $F-F_{\rm min}=1$ and $3\Delta\chi^2_{\rm tol}$. Diagonal panels: the lowest $F-F_{\rm min}$ in bins of each parameter (circles), the corresponding one-dimensional quadratic (solid), and $\Delta\chi^2_{\rm tol}$ (dotted); the dashed lines mark the adopted model. The axes cover the models with $F-F_{\rm min}\le3\Delta\chi^2_{\rm tol}$. Inset: $F-F_{\rm min}$ against model number, with the best value found so far (black).
    }
    \label{fig:search}
\end{figure*}

Confidence intervals are not straightforward to derive. First, $F$ is not a log-likelihood of the potential parameters: the orbit weights are optimised (and regularised) at every trial potential, and the set of orbits that carry weight changes discretely betwee neighbouring potentials. This introduces a scatter of $F$ that is not described by $\chi^2$ statistics. Second, with $N_{\rm pix}\sim10^6$ the formal $\Delta\chi^2=1$ criterion would yield unrealistically small uncertainties, because template mismatch and the discreteness of the library can dominate over the signal. Third, the CMA-ES models are a search path, not a sample from a posterior. We therefore follow the common practice and quote the range of parameters spanned by the evaluated models within a threshold of $F-F_{\rm min}$. Figure~\ref{fig:search} shows these models for \fiducial{}. The lowest $F$ in bins of each parameter traces the profile of the objective. A quadratic fit to it gives a smooth description of how fast the fit degrades around the minimum, including the correlations between parameters. 

The ranges quoted in Table~\ref{tab:sample_params} are read from these profiles: on each side of the best model, a quadratic fit to the lowest $F$ in bins of the parameter gives the value at which $F$ rises by $\Delta\chi^2_{\rm tol}$. We prefer this to the extremes of the individual models within a threshold, because $F$ scatters by $\approx0.6\,\Delta\chi^2_{\rm tol}$ between neighbouring models (see above), so an envelope of individual models is set by this scatter and overstates the uncertainty. The ranges are asymmetric for most parameters; the more conservative envelope of the models with $F-F_{\rm min}\le3\,\Delta\chi^2_{\rm tol}$ is shown in Fig.~\ref{fig:search}.

\subsubsection{Mass model solution}
\label{sec:fiducial_mass}

\begin{figure}[tp]
    \centering
    \includegraphics[width=\columnwidth]{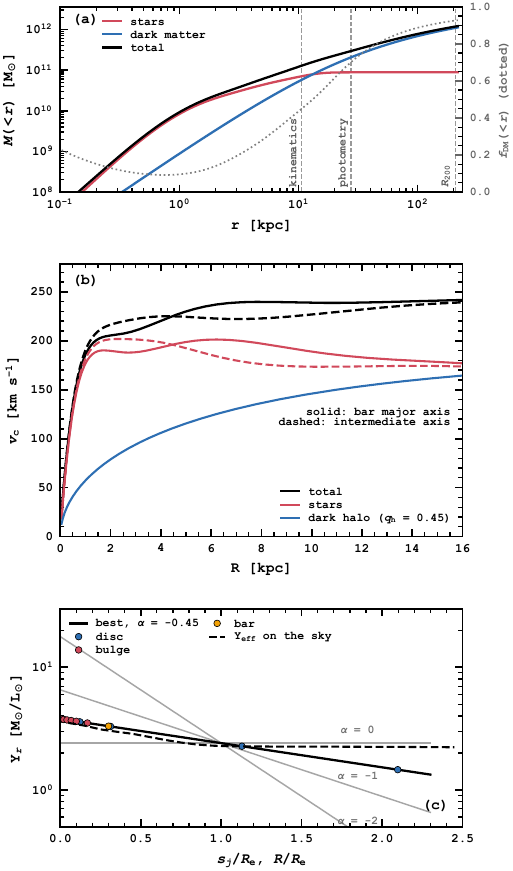}    
    \caption{ 
    Mass model of the best model of \fiducial{}, with an NFW halo following the concentration--mass relation, a free halo flattening, and a free disc thickness. 
    (a) Stellar (red), dark (blue), and total (black) mass inside spheres of radius $r$, out to $R_{200}=207$\,kpc of the halo, and the dark-matter fraction (dotted, right axis); the dashed lines mark the outer edges of the kinematic data ($R_{\rm ref}$) and of the fitted photometry, beyond which the profiles are the model prediction. 
    (b) Circular speed of the stars (red), the dark halo in the disc plane (blue), and the total (black) along the major (solid) and intermediate (dashed) axes of the bar. 
    (c) $r$-band mass-to-light ratio of the MGE Gaussians (symbols) as a function of their size (Eq.~\ref{eq:ml_gradient}) for the best model (black) and for $\alpha=0$, $-1$, and $-2$ at the same $\Upsilon_{\rm e}$ (grey). The dashed curve is the light-weighted $\Upsilon_{\rm eff}$ on the sky, as a function of radius in the disc plane.
    }
    \label{fig:mass_model}
\end{figure}

The best model has $\Upsilon_{\rm e}=2.4^{+0.5}_{-0.7}$, $\alpha=-0.45\pm0.3$, $h_z=0.26^{+0.53}_{-0.15}$\,kpc, $q_{\rm h}=0.45\pm0.15$ and $\Omega_{\rm p}=26^{+33}_{-7}$\,km\,s$^{-1}$\,kpc$^{-1}$ (Table~\ref{tab:sample_params}). Its stellar mass is
$\log M_\star/{\rm M}_\odot=11.05^{+0.09}_{-0.15}$, and dark matter makes up $f_{\rm DM}=0.45^{+0.26}_{-0.05}$ of the mass inside a sphere of radius $R_{\rm ref}$ ($M_{\rm DM}(<R_{\rm ref})=5.8\times10^{10}$\,M$_\odot$). The halo extrapolates to $M_{200}=9.7\times10^{11}$\,M$_\odot$ with $c=8.3$ and $r_s=25$\,kpc; these values follow from the assumed concentration--mass relation and are not constrained by data beyond $R_{\rm ref}$. The search bounds $M_{\rm DM}(<R_{\rm ref})$ mainly from above (Fig.~\ref{fig:search}): lower values are only weakly disfavoured, as expected for data that do not reach beyond $\approx2R_{\rm e}$. The corresponding mass model is shown in Fig.~\ref{fig:mass_model}. The stars dominate inside $R_{\rm e}$, and the total circular speed is nearly flat at $\approx230$\,km\,s$^{-1}$ across the field of view. The stellar mass agrees with the NSA S\'ersic estimate \citep[$\log M_\star=11.05$;][]{2011AJ....142...31B}.

The stellar mass-to-light ratio decreases outwards, from $\Upsilon_j=3.8$ for the compact bulge and bar Gaussians to 1.5 for the most extended disc Gaussians (Fig.~\ref{fig:mass_model}c). A constant mass-to-light ratio is disfavoured: all models within $3\,\Delta\chi^2_{\rm tol}$ have $\alpha\le-0.14$. The gradient matters for the division of mass between stars and dark matter. $\Upsilon_{\rm e}$, $\alpha$ and
$M_{\rm DM}(<R_{\rm ref})$ are correlated (Fig.~\ref{fig:search}), because a heavier centre and a lighter outer disc can be traded against a more massive halo. With a constant $\Upsilon$, any radial change of the stellar populations would be absorbed by the halo. Orbit-superposition models usually adopt a constant mass-to-light ratio~\citep[e.g.][but see \cite{2024ApJ...961..127M}]{2008MNRAS.385..647V, 2018NatAs...2..233Z, 2022ApJ...941..109T}, or a map fixed
in advance from stellar-population fits \citep{2019MNRAS.487.3776P}, including IMF-sensitive population fits that map the variation of $\Upsilon$ across the field \citep{2023A&A...675A..18T, 2026arXiv261125035C}. Fitting the gradient together with the halo lets the dynamics determine it. The populations derived from the
same orbits (Sect.~\ref{sec:manga_populations}) can then be used to check it independently. Note, that the IMF's variation can be potentially extracted from the \specorbit{}  fits.

The pattern speed places corotation at $R_{\rm CR}=8.7$\,kpc. With the bar length $a_{\rm bar}=5.1$\,kpc, taken as the extent along the bar of the most elliptical isodensity contour of the face-on MGE of all components ($\epsilon_{\rm max}=0.38$), this gives $\mathcal{R}=1.7^{+0.7}_{-1.0}$. The best model is formally a slow bar \citep[$\mathcal{R}>1.4$;][]{2000ApJ...543..704D, 2015A&A...576A.102A}, but the models within $\Delta\chi^2_{\rm tol}$ span $\mathcal{R}=0.9$--1.9, so the data do not discriminate between a fast and a slow bar. $\mathcal{R}$ also inherits the uncertainty of $a_{\rm bar}$, which does not enter the fit. Common definitions of the bar length (ellipticity peak, Fourier phase or amplitude, or the length of a photometric bar component) differ by 20--30 per cent \citep{2002MNRAS.330...35A, 2006A&A...452...97M}, which alone moves $\mathcal{R}$ by $\pm0.4$. Our pattern speed is close to the Tremaine--Weinberg measurements of \citet[][$32^{+9}_{-12}$\,km\,s$^{-1}$\,kpc$^{-1}$]{2019MNRAS.482.1733G} and \citet[][$30^{+8}_{-12}$\,km\,s$^{-1}$\,kpc$^{-1}$]{2023MNRAS.521.1775G}, which in turn depend on the adopted distance and inclination and suffer from their own systematics~\citep{2003MNRAS.342.1194D, 2019ApJ...884...23Z}.

Our mass model contains no gas. A gas disc is thin and extends beyond the stars, and in massive discs it typically amounts to $\sim10$ per cent of the stellar mass \citep[e.g.][]{2018MNRAS.476..875C, 2017ApJS..233...22S}. Its gravity must therefore be supplied by the model components that can mimic a flattened, extended mass: the outer disc Gaussians, through a less negative $\alpha$, and the halo, through a lower $q_{\rm h}$~(i.e. a flatter halo). We therefore expect the stellar mass of the outer disc and the flattening of the halo to be overestimated, while the total mass inside the field of view should be unaffected. The low $q_{\rm h}=0.45$ of the best model may partly reflect this. 

\subsubsection{Fit to the photometry and the spectra}
\label{sec:manga_dynamics}

\begin{figure*}[tp]
    \centering
    \includegraphics[width=\textwidth]{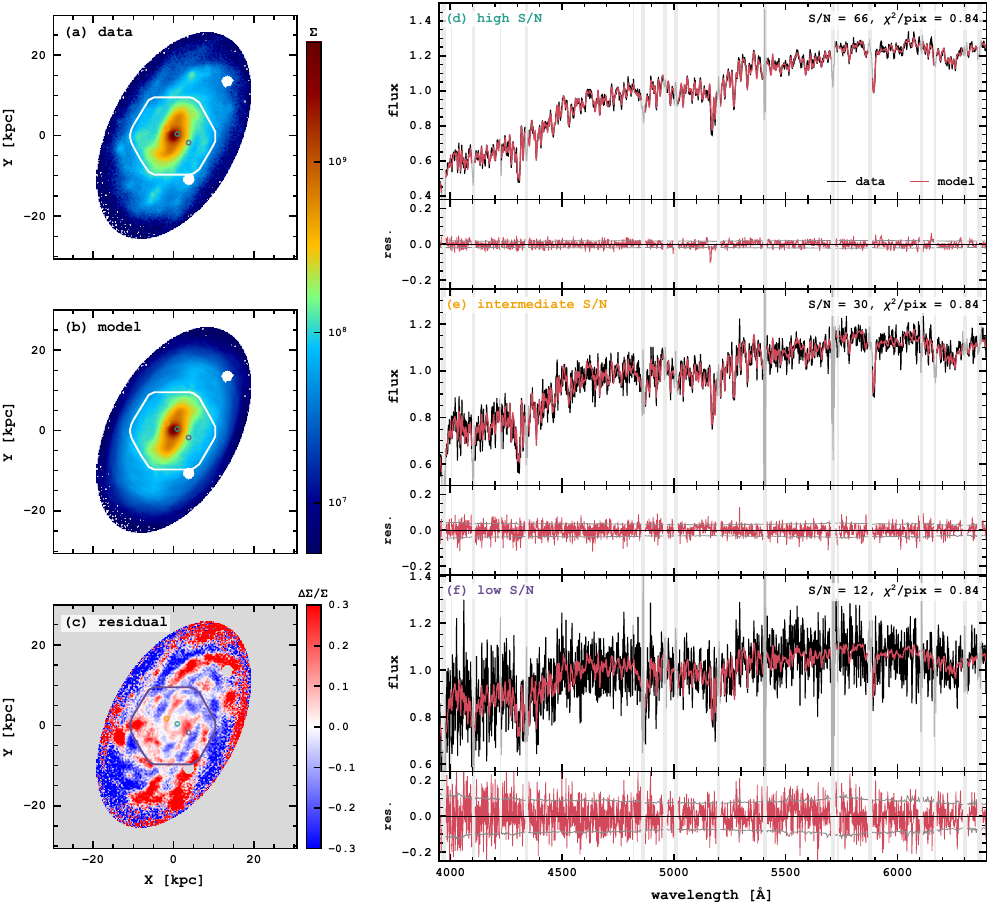}
   \caption{Fit of the best dynamical model of \fiducial{} to the photometry and the spectra. Left, over the full fitted photometric region: (a) observed stellar surface density $\Upsilon_{\rm eff}I_r$ (M$_\odot$\,kpc$^{-2}$), (b) surface density of the model, $\mathsf{A}_{\rm d}\boldsymbol{w}$, and (c) fractional residual. The hexagon marks the MaNGA field of view, and the dots the bins whose spectra are shown on the right. (d--f) Spectra of bins with high (S/N\,$=66$), intermediate (30), and low (12) S/N (black) and the model (red) over the full fitted range, with the residuals and $\pm\sigma_{\rm eff}$ (grey) underneath, all on the same
    scale. 
    }
    \label{fig:kinematic_fit}
\end{figure*}

Figure~\ref{fig:kinematic_fit} shows the fit of the best model to the stellar surface density and the spectra. The surface density is reproduced very well across the fitted region. This includes some of its non-axisymmetric structure: the model reproduces the elongated inner isophotes and the ends of the bar with orbits integrated in the rotating bar potential. This should not be over-interpreted: any feature of the image can be matched by orbits that happen to be in phase with it in the rotating frame, whether or not the feature rotates with the bar. 

\begin{figure*}[tp]
    \centering
    \includegraphics[width=\textwidth]{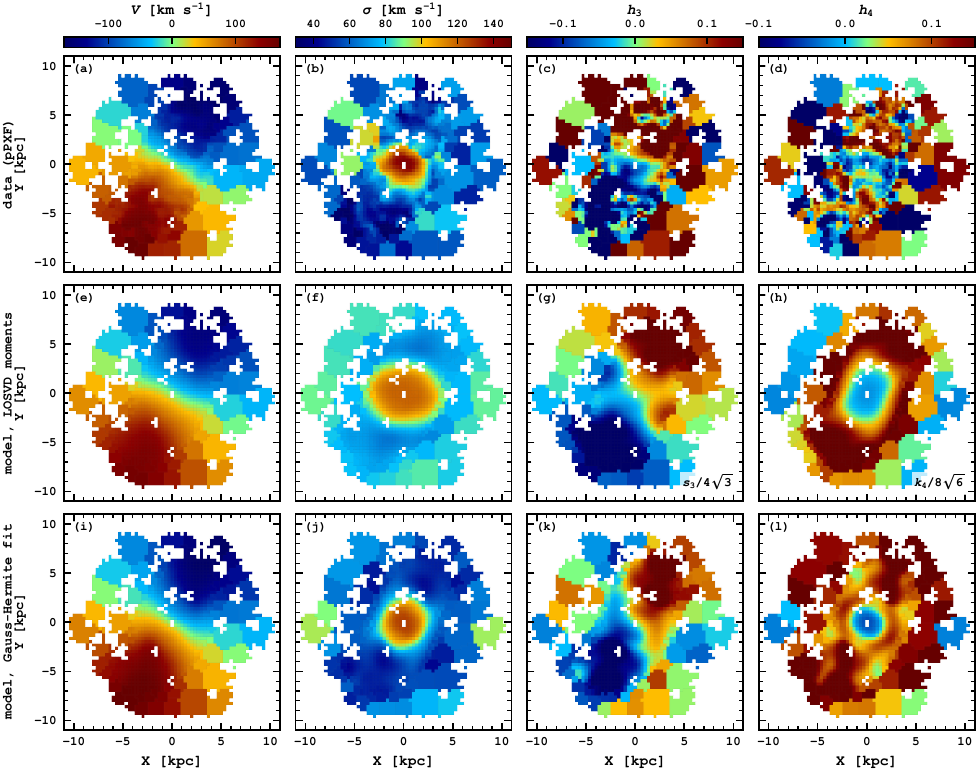}
    \caption{Stellar kinematics of \fiducial{} and of its best model. Top row: G-H moments $V$, $\sigma$, $h_3$, and $h_4$ of the data, from pPXF fits with the templates, additive polynomial, and noise of the dynamical fit (Sect.~\ref{sec:data_preparation}). Middle row: moments computed directly from the binned model LOSVD in each bin, $V$ and $\sigma$, and the skewness $s_3$ and excess kurtosis $k_4$ scaled to the $h_3$ and $h_4$ scale to first order, $s_3/4\sqrt3$ and $k_4/8\sqrt6$ \citep{1993ApJ...407..525V}. Bottom row: G-H fit of the model LOSVD in each bin. The model is fitted to the
    spectra, not to these moments, and the three rows are different measures of the LOSVD; no residual maps are therefore shown.}
    \label{fig:kin_maps}
\end{figure*}

Because the LOSVDs of the model are not parametrised, the model has no G-H moments that could be compared directly with those extracted from the spectra~(here with pPXF). For each bin, the model gives a binned (histogram) LOSVD. Figure~\ref{fig:kin_maps} shows two measures of it: (i) its velocity moments $V$ and $\sigma$ and its skewnewss $s_3$ and excess kurtosis $k_4$, computed directly from the histogram, with $s_3$ and $k_4$ scaled to the $h_3$, $h_4$ scale, and (ii) a G-H fit $(V,\sigma,h_3,h_4)$ to the histogram. The G-H fits of the model reproduce the pPXF measurements with median offsets of $+4$ and $-2$\,km\,s$^{-1}$ in $V$ and $\sigma$~(rms 12\,km\,s$^{-1}$ in both), although the model was fitted to the spectra, not to these moments. The velocity moments differ much more. Outside the central 1.5\,kpc, the second
moment of the model LOSVD exceeds the G-H $\sigma$ of the same LOSVD by
20\,km\,s$^{-1}$ (median), i.e. by $\approx30$ per cent at the typical
$\sigma\approx65$\,km\,s$^{-1}$. The first moments differ by 15\,km\,s$^{-1}$ (rms), and the G-H fits require $h_4\approx0.09$ (median). Both differences reflect extended, asymmetric wings of the model LOSVDs. These wings arise naturally from the superposition of
bar and disc orbits along a line of sight, and a G-H series truncated at $h_4$ does not describe them. The G-H $\sigma$ traces the core of the LOSVD, not its dispersion. This is the regime \specorbit{} was designed for: the LOSVD is constrained by the spectra directly, without assuming its shape. 

\begin{figure*}[tp]
    \centering
    \includegraphics[width=\textwidth]{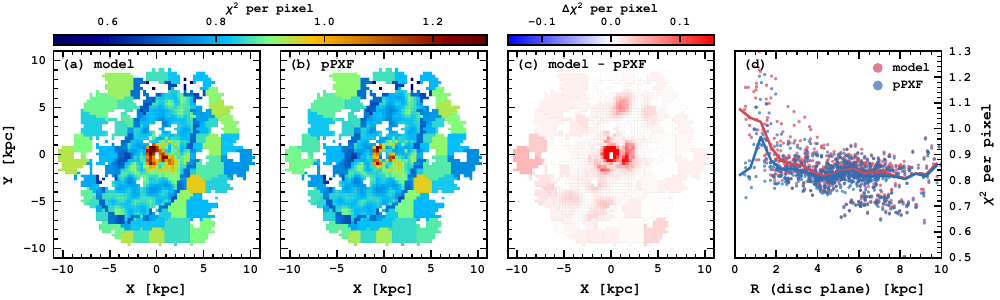}
    \caption{Spectral $\chi^2$ per pixel of the best dynamical model of \fiducial{}
 (a) and of independent per-bin fits (b), in which the LOSVD is the
    G-H profile measured by pPXF in each bin and the two templates have
    free non-negative weights; both are evaluated with the same template kernels,
    additive polynomial, and effective noise. (c) Difference between the two.
    (d) $\chi^2$ per pixel of both against disc-plane radius, with running
    medians. The dynamical model, with one orbit distribution for all bins, is
    almost as good as the independent per-bin fits (median $\chi^2$ per pixel 0.837
    and 0.826), except within $\sim$1.5\,kpc of the centre, although these have a free LOSVD and free template weights in every bin. 
    }
    \label{fig:chi2_maps}
\end{figure*}

Finally, Fig.~\ref{fig:chi2_maps} compares the spectral $\chi^2$ per pixel of the best model with that of independent fits of each bin, in which the LOSVD is fixed to the G-H profile measured by pPXF and the weights of the two templates are free; both use the same template kernels, additive polynomial and effective noise. The median $\chi^2$ per pixel is 0.84 for \specorbit{} and 0.83 for the per-bin fits, and the difference is concentrated in the centre. We stress that the two fits solve very different problems. The per-bin fits have a free LOSVD and template mixture in every bin, with no requirement that the bins be consistent with each other or with the light distribution. \specorbit{} describes
all bins and the photometry at once, with one regularised orbit distribution in one potential. That this costs almost nothing in the quality of the spectral fit is one of the main results of the kinematic part of the method. 

\subsection{Stellar populations}\label{sec:manga_populations}

\subsubsection{Spectral fit} 
\begin{figure*}[tp]
    \centering
    \includegraphics[width=\textwidth]{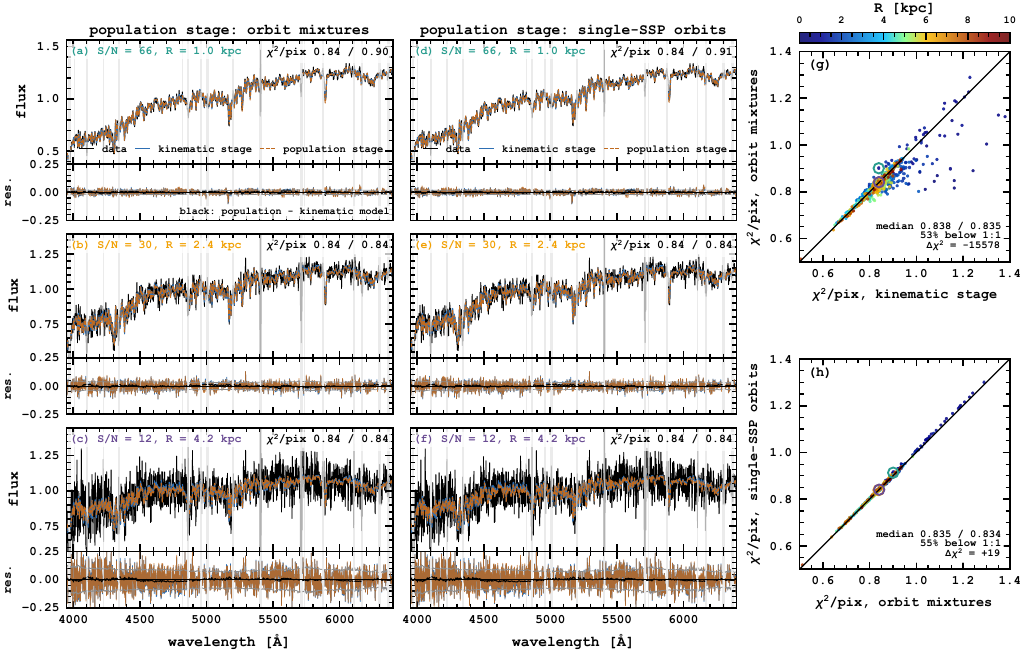}
    \caption{Spectral fits of the kinematic and population stages of \fiducial{}.
    Left and middle: spectra of three bins at high, intermediate, and low S/N (the bins of
    Fig.~\ref{fig:kinematic_fit}), with the best dynamical model built from the template pair
    (blue) and the population model with the orbit-based SSP mixtures (left, orange) or with
    single-SSP orbits (middle, orange). The lower panels show the residuals of both models, their
    difference (black), and $\pm\sigma_{\rm eff}$ (grey); masked wavelengths are shaded, and the
    numbers give $\chi^2$ per pixel of the kinematic and population models. Right: $\chi^2$ per
    pixel of all bins, (g) for the orbit mixtures against the kinematic stage and (h) for the
    single-SSP orbits against the mixtures, coloured by projected radius; the circles mark the
    bins on the left. The SSP solutions fit the spectra as well as the empirical templates
    overall, but worse in the centre; the two population solutions are indistinguishable.}
    \label{fig:spectra_kin_ssp}
\end{figure*}

With the orbits and their weights fixed, replacing the empirical
kinematic templates by XSL SSPs leaves the quality of the spectral fit unchanged: the median
$\chi^2$ per pixel is 0.838 for the kinematic model, 0.835 for the orbit-based mixtures, and 0.834
for the single-SSP orbits (Fig.~\ref{fig:spectra_kin_ssp}). Both population solutions lower the
total $\chi^2$ by $\approx1.56\times10^4$, i.e. by $9\,\Delta\chi^2_{\rm tol}$, where $\Delta\chi^2_{\rm tol}=\sqrt{2N_{\rm pix}}\approx1.75\times10^3$, and improve about half of the bins. The exception is the centre, where in the brightest bins the SSP models fit worse than the empirical templates (e.g. $\chi^2$ per pixel 0.84 against 0.90 at $R=1$\,kpc). This is expected for scaled-solar models in the centre of a massive disc~\citep{2015MNRAS.449.1177V}. The two SSP-population solutions are statistically indistinguishable. The mixtures have 199 free light fractions per orbit, about $3.7\times10^5$ continuous parameters in total, while the single-SSP solution has one discrete choice per orbit; yet the mixtures lower $\chi^2$ by only 20, i.e. $0.01\,\Delta\chi^2_{\rm tol}$. Formally, the additional freedom therefore carries no information: the spectra constrain how the populations are distributed among the orbits, but not how they are mixed within an orbit. The two solutions bracket this: the mixtures are the smoothest population histories allowed per orbit, and the single-SSP orbits the most concentrated ones.

\subsubsection{Age and metallicity maps} 
\begin{figure*}[tp]
    \centering
    \includegraphics[width=\textwidth]{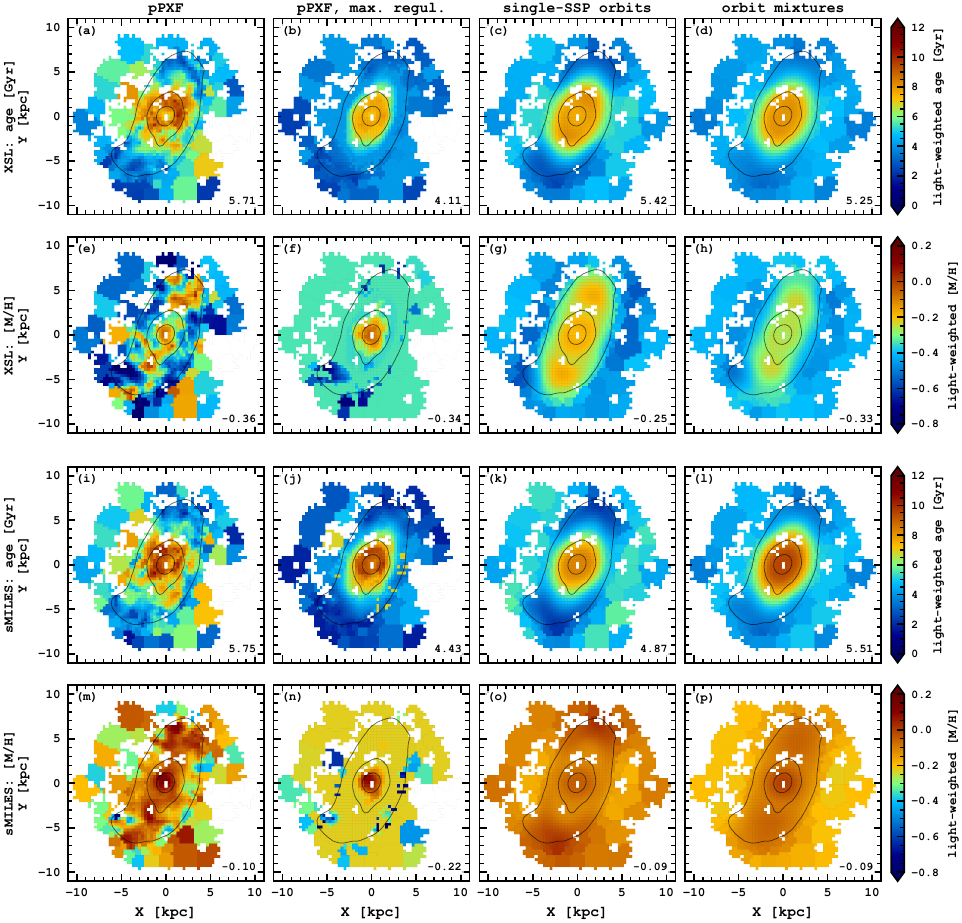}
    \caption{Stellar populations of \fiducial{} from pPXF and from the orbits, for the XSL~(top two rows) and sMILES (bottom two rows) SSPs. Columns: pPXF fits of each bin with free kinematics and the same SSPs, mask, noise, and multiplicative polynomial as the orbit fits, without regularisation and with the maximum regularisation allowed by the data (Fig.~\ref{fig:amr}); single-SSP orbits; and orbit-based mixtures
    (Eq.~\ref{eq:ssp_orbit_objective}). Rows: light-weighted age on a linear scale and light-weighted [M/H]; medians are given in the panels.
    }
    \label{fig:populations_ppxf}
\end{figure*}

Figure~\ref{fig:populations_ppxf} compares the light-weighted
ages and metallicities of the bins with pPXF fits of every bin that use the same SSPs, mask, noise and multiplicative polynomial, but free kinematics. The orbit solutions reproduce the structure seen by pPXF: an old centre, a younger and more metal-rich bar along its major axis, and a younger, more metal-poor outer disc. The medians are similar (age 5.3 and 5.4\,Gyr for the mixtures and the single-SSP orbits, against 5.7 and 4.1\,Gyr for pPXF without and with the maximum regularisation), and so is the fit quality ($\chi^2$ per pixel 0.835 and 0.833 against 0.826 and 0.845). With the sMILES SSPs the maps show the same structure; the ages are similar (5.5 and 4.9\,Gyr for the orbits, 5.8 and 4.4\,Gyr for pPXF), but the metallicities are higher everywhere (median [M/H] $\approx-0.1$ against $-0.3$ for XSL) at the same $\chi^2$ (0.834 and 0.833). Instead of an explicit regularisation, pPXF solutions can also be stabilised by averaging bootstrap realisations of unregularised fits \citep{2022A&A...659A.191E,2025A&A...702A.146M}. A metal-rich bar that
differs from the surrounding disc is a common feature of barred galaxies in IFU data
\citep[e.g.][]{2016MNRAS.460.3784S, 2020A&A...637A..56N, 2020MNRAS.499.1116F, 2020MNRAS.495.4158F} 
and of the Milky Way bar \citep[e.g.][]{2025A&A...700A..89K}, and is expected from kinematic fractionation, in which the bar traps the initially colder, younger and metal-richer stars more efficiently \citep[e.g.][]{2017MNRAS.469.1587D}. The orbit-based maps are smoother than the pPXF maps. Although the bins were built for a roughly constant S/N, the S/N of the fitted spectra still varies from 12 to 66, and independent per-bin fits may respond to the noise of each bin, especially without regularisation. In \specorbit{} each orbit contributes to many bins, so the population of an orbit is constrained by all the spectra it crosses, and neighbouring bins share most of their orbits. The smoothness is a consequence of the dynamics, not of an explicit spatial prior.

\subsubsection{Age--metallicity relation} 
\begin{figure*}[tp]
    \centering
    \includegraphics[width=\textwidth]{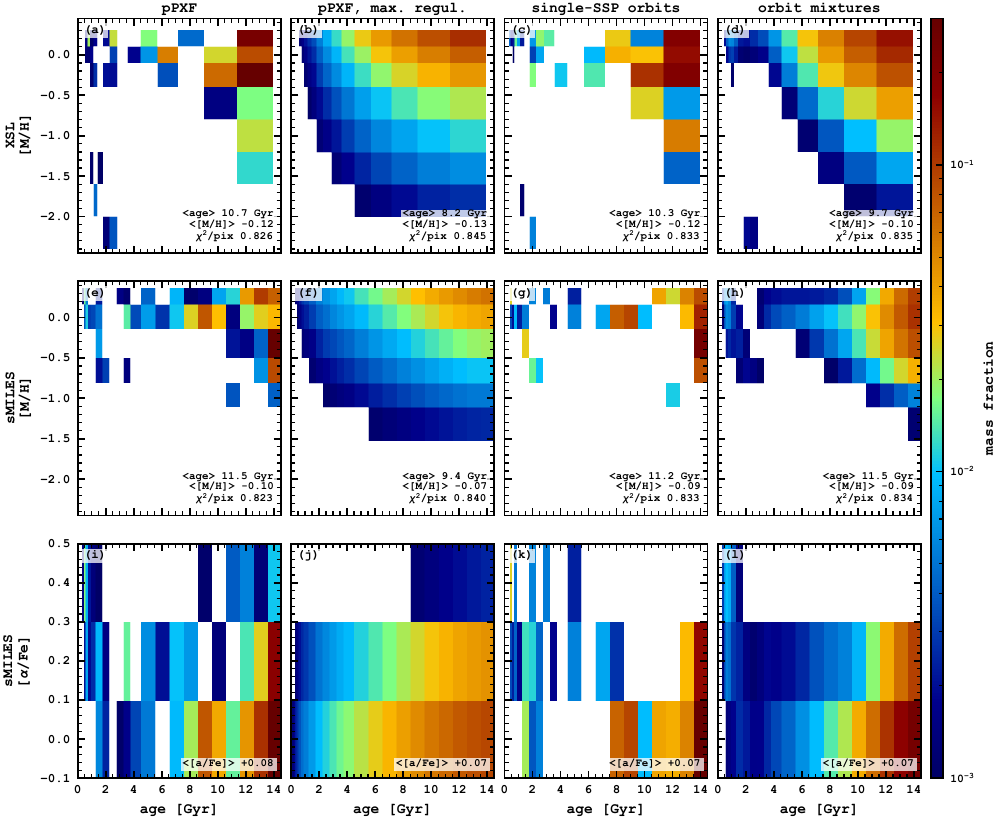}
    \caption{ Age--metallicity relation of the stars within the MaNGA field of view of \fiducial{}, for the XSL (top) and sMILES (middle) SSPs, and the age--[$\alpha$/Fe]
    relation for sMILES (bottom). Colours show the fraction of the stellar mass in each cell of the
    SSP grid, summed over [$\alpha$/Fe] (middle) or [M/H] (bottom). Columns: pPXF fits of each bin
    without regularisation; the same with the maximum regularisation allowed by the data
    \citep{2017MNRAS.466..798C}, i.e. $\chi^2$ larger by $\sqrt{2N_{\rm pix}}$ than without
    regularisation after rescaling the noise to $\chi^2/N_{\rm pix}=1$, with the kinematics fixed;
    single-SSP orbits; and orbit-based mixtures. In all cases the light of SSP $n$ in bin $b$ is
    $f_{bn}F_b$, with $f_{bn}$ the light fraction and $F_b$ the flux of the bin, and the mass is
    $f_{bn}F_b\Upsilon_n$, so that all panels refer to the same stars.}
    \label{fig:amr}
\end{figure*}

The distributions of the stellar mass in age and metallicity within the field of view (Fig.~\ref{fig:amr}) show the same correspondence. The two pPXF solutions differ mainly in how they spread the mass in age: without regularisation, 82 per cent of the mass is older than 8\,Gyr (mass-weighted age 10.7\,Gyr), and with the maximum regularisation 48 per cent (8.3\,Gyr). 
The orbit solutions lie in between (78 and 67 per cent for the single-SSP orbits and the mixtures, mass-weighted ages 10.3 and 9.7\,Gyr). With sMILES, all solutions are older (87--88 per cent of the mass older than 8\,Gyr, except 71 per cent for the regularised pPXF fit), and the mean [$\alpha$/Fe] is $\approx+0.07$ in all of them. In \specorbit{} the two limits have a different meaning from those of pPXF. The single-SSP orbits are the unregularised limit at the level of an orbit: each orbit has one age and metallicity, and a broad distribution in a bin arises only from the many orbits that cross it. The mixtures are the regularised limit: every orbit carries a smooth distribution in age and metallicity. That both reproduce the spectra equally well means that orbits with similar shapes, and hence similar integrals of motion, may host stars of very different ages and metallicities. In the Milky Way, the broad age and metallicity distributions of stars with similar integrals of motion are commonly interpreted as a signature of radial migration
\citep[e.g.][]{2009MNRAS.396..203S, 2020ApJ...896...15F, 2025A&A...695A.220K}.  The mixture solution is compatible with such a picture in \fiducial{}, but since the data do not distinguish it from the single-SSP solution, we do not consider this evidence for migration. Discriminating between the two would require additional information, such as abundance ratios, higher S/N, or a wider wavelength coverage.

\subsubsection{Populations in orbit space} 

\begin{figure*}[tp]
    \centering
    \includegraphics[width=\textwidth]{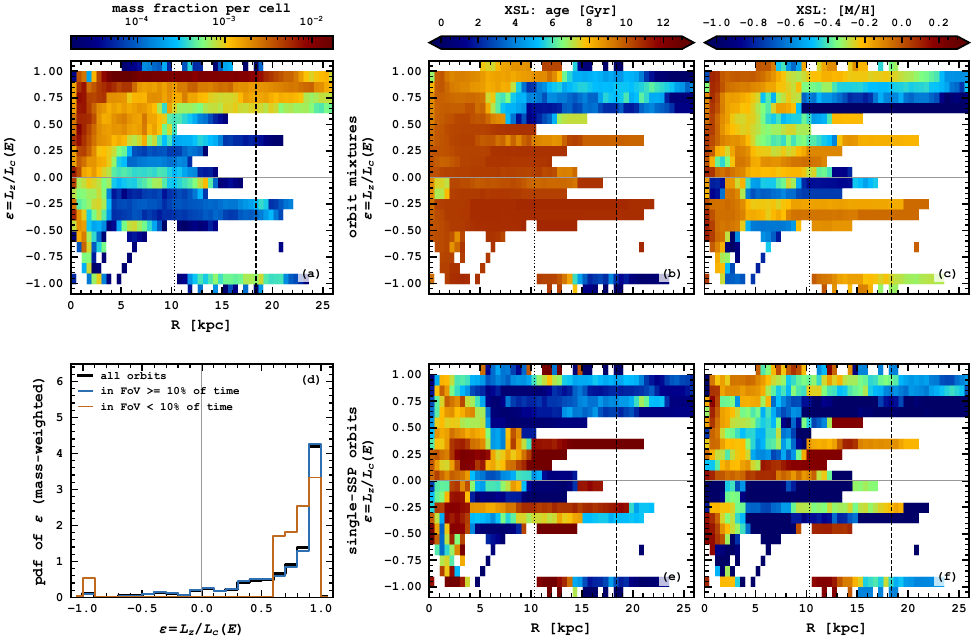}
    \caption{Stellar populations of \fiducial{} in the plane of radius and circularity. Each orbit is
    represented by its time samples in the bar frame, every sample at its cylindrical radius $R$ and its circularity $\epsilon=L_z/L_{\rm c}(E)$, where $E$ is the energy of the sample in the azimuthally averaged potential and $L_{\rm c}(E)$ the angular momentum of the circular orbit of that energy; all
    quantities are weighted by orbit mass. (a)~Mass fraction per cell. (b, c)~Mean age and [M/H] of the orbit-based mixtures; (e, f)~the same for the single-SSP orbits (XSL SSPs). (d)~Distribution of $\epsilon$ of all orbits, and separately of the orbits that spend at least 10 per cent (90 per cent of the mass) and less than 10 per cent (10 per cent of the mass) of their time inside the MaNGA field of view. The dotted and dashed vertical lines mark the radii in the disc plane out to which the field of view covers all azimuths and beyond which it covers none.}
    \label{fig:orbit_populations}
\end{figure*}

Figure~\ref{fig:orbit_populations}  shows the populations in the plane of radius and circularity $\varepsilon = L_z/L_c(E)$, with every orbit spread over the radii it visits. Unlike $\lambda_z$~(Eq.~\ref{eq:orbit_circularity}), which is a time average used to order the library, $\varepsilon$ is evaluated for each time sample. Both solutions show the classical picture of a disc galaxy: stars on hot orbits ($\epsilon<0.3$, 14 per cent of the mass) are older than those on near-circular ones ($\epsilon>0.7$, 62 per cent), 9.6 against 7.0\,Gyr for the mixtures and 7.6 against 4.5\,Gyr for the single-SSP orbits. They are also more metal-poor in the single-SSP solution ($-0.48$ against $-0.34$), while in the mixtures the two have similar metallicities ($-0.20$ against $-0.23$). Along the cold sequence the metallicity decreases outwards.

This separation is not imposed: the SSP fit knows nothing about the orbital properties, and the age and metallicity of an orbit are set only by the spectra of the bins it crosses. The solution is well constrained out to $R_{\rm in}=10.3$\,kpc, where the MaNGA FOV covers all azimuths, and degrades between $R_{\rm in}$ and $R_{\rm out}=18.4$\,kpc, beyond which no orbit is seen. Orbits that reach the data only at their pericentres, or not at all, inherit their populations mainly from the regularisation and the starting solution. The same applies to their kinematics: the counter-rotating orbits at large radii are not required by the data, but neither are they excluded, because the FOV does not cover them and the smoothness penalty on the orbit weights~(Sect.~\ref{sec:joint_fit}, Eq~\ref{eq:graph_penalty}) does not suppress them. Additional constraints outside the field of view, for instance a prior on the orbit weights from the photometry beyond the IFU or a penalty on retrograde orbits, would remove such components. We deliberately do not add them here, so that the solution reflects what the data and the default regularisation determine.

\subsubsection{Age--velocity dispersion relation} 
\begin{figure*}[tp]
    \centering
    \includegraphics[width=\textwidth]{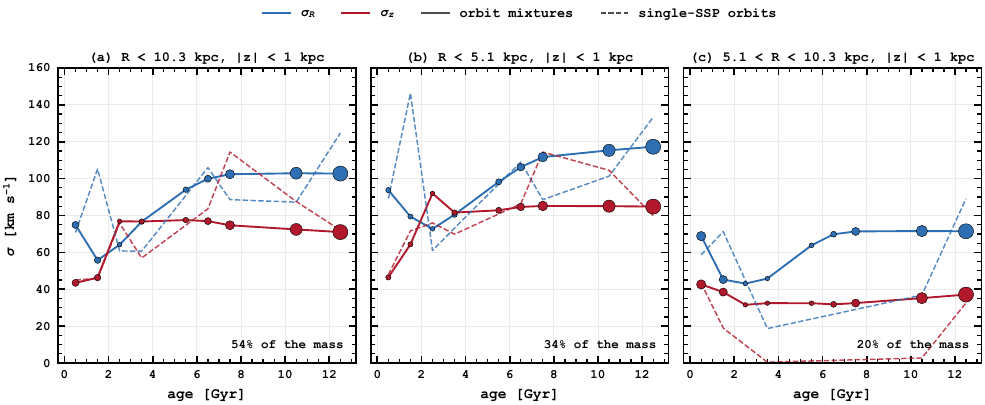}
    \caption{Age--velocity dispersion relation of \fiducial{}. Radial (blue) and vertical (red) velocity dispersion in the frame of the galaxy, as a function of SSP age, for the orbit-based mixtures (solid; symbol area proportional to the stellar mass of each age) and the single-SSP orbits (dashed; only ages with at least 1\% of the mass). Only time samples of the orbits that project inside the MaNGA field of view, where the spectra constrain the populations, are used; they are grouped by their cylindrical radius $R$ in the disc plane, out to $R_{\rm in}$, the radius out to which the field of view covers all azimuths: (a) $R<R_{\rm in}$, (b) $R<R_{\rm in}/2$, and (c) $R_{\rm in}/2\le R<R_{\rm in}$. The same relations for other galaxies are presented in  Figs.~\ref{fig:sample_avr}-\ref{fig:sample_avr2}.}\label{fig:avr}
\end{figure*}

Because each orbit carries both its populations and its full phase-space trajectory, \specorbit{} gives direct access to the age--velocity dispersion relation (AVR) of an external galaxy. The radial and vertical dispersions are measured in the frame of the galaxy, from the time samples of the orbits weighted by the mass of each SSP (Fig.~\ref{fig:avr}). In external galaxies, age-dependent kinematics have so far been obtained from line-of-sight moments of populations separated in the spectra or from orbit models of the integrated light \citep[e.g.][]{2019A&A...625A..95P,
2020MNRAS.496.1579Z, 2022A&A...664A.115Z}; the intrinsic $\sigma_R$ and $\sigma_z$ as a function of age have been the domain of the Milky Way \citep[e.g.][]{2009A&A...501..941H, 2019MNRAS.489..176M}.   We use only the parts of the orbits that project inside the field of view, where the populations are constrained; this holds 58 per cent of the stellar mass of the model. Both dispersions rise with age and flatten for ages above $\approx 8$~Gyr, as expected from the secular heating of discs. The single-SSP relations are much noisier than those of the mixtures. With one SSP per orbit, each age bin is populated by a small number of discrete orbits, so the dispersion at a given age is set by a few orbits rather than by a smooth distribution. 
The galaxy is dynamically hotter than the solar neighbourhood, as expected given its stellar mass of $1.1\times10^{11}$\,M$_\odot$, about twice that of the Milky Way \citep{2016ARA&A..54..529B}, and the fact that the region covered by the data lies mostly inside the bar ($a_{\rm bar}=5.1$\,kpc). There the dispersions include the streaming of bar orbits and are not a measure of disc heating alone. In the Milky Way bulge and bar, populations of different age and metallicity also have different line-of-sight dispersions~\citep{2017A&A...599A..12Z, 2010A&A...519A..77B,2017A&A...607L...4F}, as expected from kinematic fractionation~\citep{2017MNRAS.469.1587D}. Whether a similar signature is present in MaNGA 8140-12703 requires a dedicated analysis, which we defer to future work.

\section{Application of \specorbit{} to other MaNGA galaxies}
\label{sec:manga}

To show how \specorbit{} performs beyond a single case, we applied it to ten more barred galaxies from MaNGA DR17. The sample was selected by visual inspection of the images, to include bars of different strength and length, from prominent bars dominating the field of view to weaker ones, and inclinations at which the bar can be deprojected (26--56$^\circ$). It spans $\log M_\star/{\rm M}_\odot\approx10.8$--11.3 and redshifts 0.027--0.083. The sample is neither complete nor representative, and it was not chosen to favour the method: it serves to show the range of solutions on data of typical MaNGA quality.

Every galaxy was modelled exactly as \fiducial{} (Sects.~\ref{sec:methods} and
\ref{sec:fiducial_fit}): the same photometric pipeline, priors, orbit library, fit weighting and regularisation, and population fit, with no galaxy-specific tuning. Each search evaluated 300--430 models. For two galaxies the photometric decomposition did not single out an inclination, likely because the disc axis ratio depends on the adopted disc profile, dominating the outer isophotes and giving $31^\circ$ or $45^\circ$ for MaNGA 10001-6103 and
$26^\circ$ or $35^\circ$ for MaNGA 9026-12705. Rather than drop them, we modelled both galaxies at both inclinations, with a common $\mu_r$ for each pair so that the two models differ only in the geometry. They show how much the solution depends on the photometric deprojection, an input that every dynamical model of a barred galaxy has to adopt. The best-fitting parameters are listed
in Table~\ref{tab:sample_params} and the orbit numbers in  Table~\ref{tab:orbit_numbers}. The fits to the kinematic maps, the stellar-population maps, the age--metallicity distributions and the age-velocity dispersion relations of all galaxies are shown in Appendix~\ref{app:galaxies} (Figs.~\ref{fig:sample_kin}--\ref{fig:sample_avr}). They are of similar quality to those of \fiducial{}.

\begin{table}[tp]
\centering
\caption{Orbit numbers of the best-fitting model of each run.
$N_{\rm lib}$ is the number of orbits in the library: the integrated orbits that pass the low-occupancy filter (16194 initial conditions requested per run).
$N_{w}$ is the number of orbits with a non-negligible weight after the regularised
dynamical fit, $w_k > 10^{-5}\,w_{\max}$. $N_{\rm SSP}$ is the number of these orbits that contribute light to the fitted spectral bins. Each of them is assigned stellar populations, both as a mixture of SSP templates and as a single SSP. The remaining $N_{w}-N_{\rm SSP}$ orbits lie mostly outside the field of view, so their populations are not constrained; they carry at most 1.5\,per cent of the total orbit weight (usually $\leq 0.2$\,per cent). The $10^{-5}$ threshold is deliberately loose so that no light is lost from the population fit.}
\label{tab:orbit_numbers}
\begin{tabular}{lrrr}
\hline
\hline
Galaxy & $N_{\rm lib}$ & $N_{w}$ & $N_{\rm SSP}$ \\
\hline
\hline
8140-12703                 & 15904 & 1951 & 1848 \\
8257-6103                  & 15092 & 2893 & 2652 \\
8309-9102                  & 13929 & 2361 & 2361 \\
8313-9101                  & 15728 & 3021 & 2890 \\
8323-6101                  & 15305 & 2447 & 2315 \\
8324-12702                 & 15631 & 5216 & 4757 \\
8439-12702                 & 15510 & 2809 & 2662 \\
8563-12705                 & 15711 & 1808 & 1758 \\
8596-12704                 & 15624 & 2990 & 2776 \\
10001-6103 ($i=45^\circ$)  & 15818 & 2985 & 2653 \\
10001-6103 ($i=31^\circ$)  & 15704 & 3055 & 2624 \\
9026-12705 ($i=26^\circ$)  & 15367 & 5111 & 4629 \\
9026-12705 ($i=35^\circ$)  & 15499 & 4212 & 3800 \\
\hline
\hline
\end{tabular}
\end{table}

\subsection{Comparison with independent measurements}
\label{sec:manga_comparison}

\begin{figure*}[tp]
    \centering
    \includegraphics[width=\textwidth]{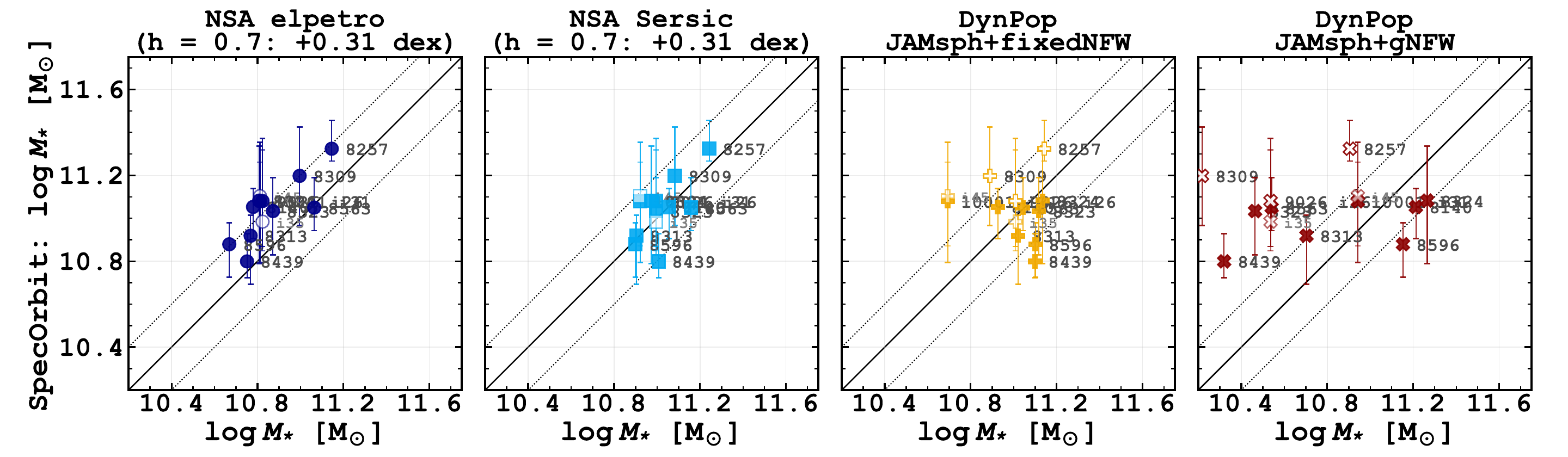}
    \includegraphics[width=\textwidth]{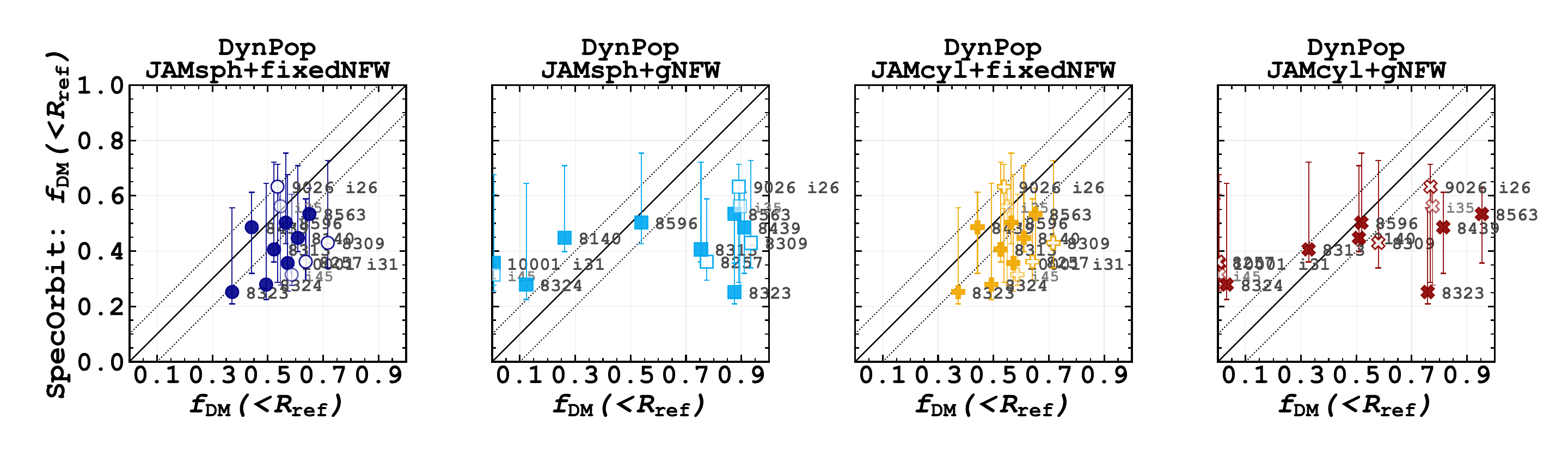}
    \includegraphics[width=\textwidth]{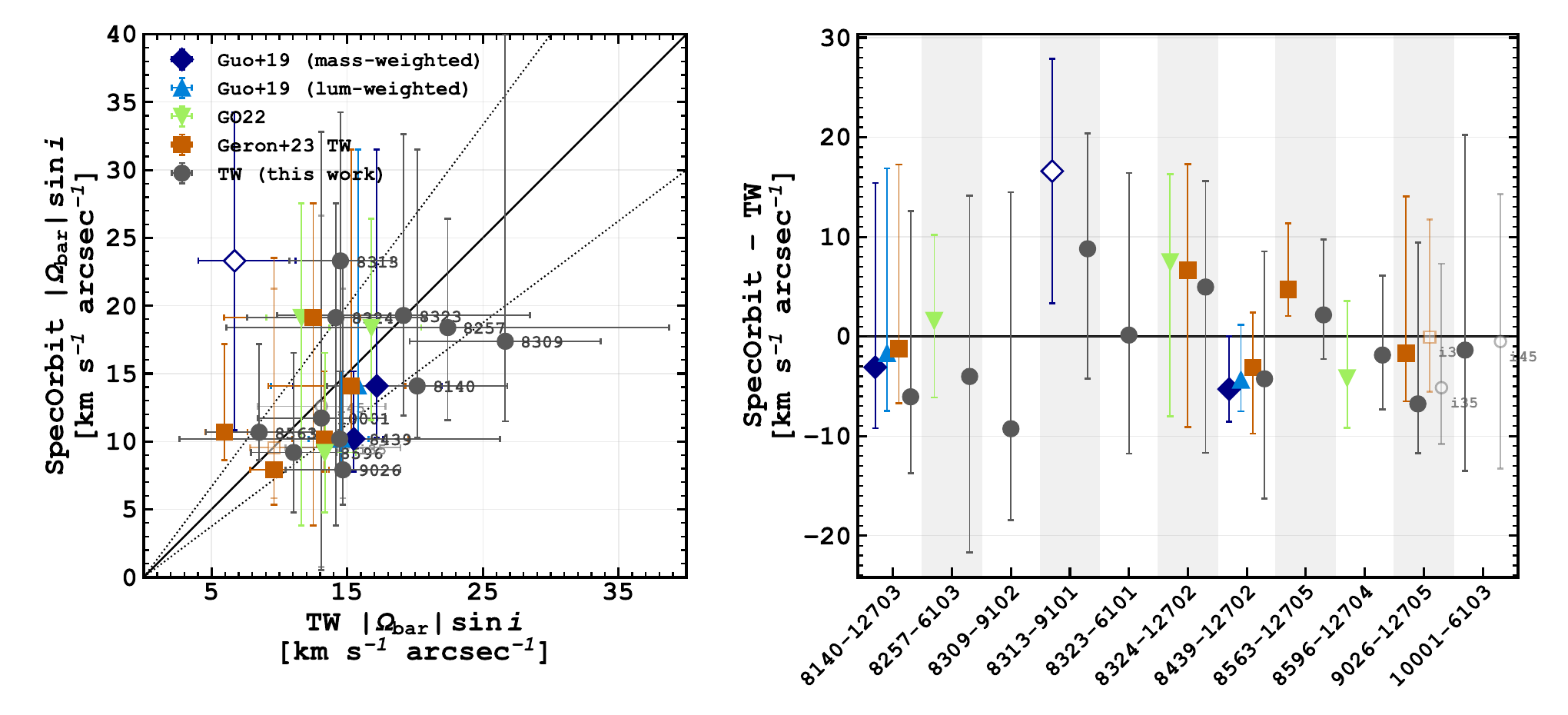}    
    \caption{\specorbit{} solutions for the barred galaxies of the sample against independent
  measurements (Sect.~\ref{sec:manga_comparison}). Top: total stellar mass against NSA (elliptical Petrosian and S\'ersic) and MaNGA DynPop JAM (fixed and generalised NFW halo). Middle: dark-matter fraction inside $R_{\rm ref}$ against the four DynPop JAM models with an NFW-type halo. Bottom: $|\Omega_{\rm p}|\sin i$ against TW measurements from the literature and our own TW on the MaNGA stellar maps (left; several values of one galaxy joined), and the difference \specorbit{} $-$ TW per galaxy (right). Filled symbols: adopted geometry; open: alternative inclinations of 10001-6103 and 9026-12705, DynPop quality flag $<1$, and the TW value flagged as unreliable by \citet{2019MNRAS.482.1733G}. \specorbit{} error bars span the models within $3\Delta\chi^2_{\rm tol}$ of the best. Solid lines: one-to-one; dotted: $\pm0.2$\,dex (top), $\pm0.1$ (middle), ratios 0.75 and 4/3 (bottom). The range is the envelope of all models within the tolerance, not a statistical error; the merit function is shallow in $\Omega_{\rm p}$, and the converged search only locates its minimum but not the true uncertainty.}
\label{fig:sample_comparison}
\end{figure*}

Figure~\ref{fig:sample_comparison} compares the stellar masses, DM fractions and bar pattern speeds of the best models with published estimates. For each quantity we show the value of the best model and the range spanned by the models with $F-F_{\rm min}\le3\,\Delta\chi^2_{\rm tol}$
(Sect.~\ref{sec:fiducial_search}). These ranges are deliberately conservative and are largest for $\Omega_{\rm p}$, whose profile of $F$ is shallow towards high pattern speeds. Most literature estimates use the same MaNGA data or the SDSS photometry with simpler models, so the comparison tests the modelling rather than the data.

\textbf{Stellar masses.} Our stellar masses agree with the NSA S\'ersic masses
\citep{2011AJ....142...31B}, converted to $h=0.7$: the median offset is $+0.04$\,dex and the scatter 0.11\,dex. They lie 0.20\,dex above the elliptical-Petrosian masses, which miss part of the extended light~\citep[see, e.g.][]{2013MNRAS.436..697B}. Against the JAM models of MaNGA DynPop~\citep{2023MNRAS.522.6326Z}, the outcome depends on the halo assumed there. With a fixed NFW halo the median offset is $+0.01$\,dex (scatter 0.21\,dex). With a generalised NFW halo our masses are 0.42\,dex higher, because the steeper inner halo of those models takes over central mass that both our models and the fixed-NFW JAM models assign to stars.

\textbf{Dark-matter fractions.} Inside $R_{\rm ref}$, the radius of the outermost kinematic bin (7.5--17\,kpc), our solutions have $f_{\rm DM}=0.25$--0.63. Because the MaNGA field of view reaches only 1.5--2.5\,$R_{\rm e}$, these fractions are the least constrained quantities of the models. Moreover, the outermost bins are large and their signal is dominated by their inner parts, so the radius effectively probed by the data is smaller than $R_{\rm ref}$; this mainly affects the DM fractions and the total masses, and less the pattern speed, which is set inside the bar region. For the comparison we integrated the DynPop haloes to the same radius. Our fractions are lower than those of the fixed-NFW JAM models by
0.12 (scatter 0.12), for both spherical and cylindrical alignment of the velocity ellipsoid. The gNFW models differ by $-0.34$ and $-0.06$ for the two alignments, with a scatter of 0.3, i.e. the two JAM variants disagree with each other by more than either disagrees with us.

\textbf{Bar pattern speeds.} Because distances and inclinations differ between studies, we compare $|\Omega_{\rm p}|\sin i$ in km\,s$^{-1}$\,arcsec$^{-1}$, the quantity that the TW method \citep{1984ApJ...282L...5T} measures directly. Published stellar TW
values exist for seven of our galaxies \citep{2019MNRAS.482.1733G, 2022MNRAS.517.5660G, 2023MNRAS.521.1775G}. Leaving aside the value that \citet{2019MNRAS.482.1733G} flag as unreliable (8313-9101), the 12 published values give a median \specorbit/TW ratio of 0.86 with a scatter of 0.15\,dex, and a median difference of $-1.7$\,km\,s$^{-1}$\,arcsec$^{-1}$ (rms 4.2). To cover the whole sample, we also measured TW pattern speeds on the MaNGA stellar velocity maps (1\arcsec{} pseudo-slits parallel to the kinematic position angle; the errors include changes of $\pm2^\circ$ in position angle and slit lengths of 3--7\arcsec). Our TW values are 20 per cent higher than the published ones for the same galaxies, with a scatter of only 0.07\,dex, an offset we attribute to the binning of the maps and the choice of position angle. With all 23 values for the 11 galaxies, the median ratio is 0.83 (scatter 0.14\,dex), and the median difference is $-1.7$\,km\,s$^{-1}$\,arcsec$^{-1}$ with an rms of 4.8 (Fig.~\ref{fig:sample_comparison}, bottom). For most galaxies the difference is smaller than the combined uncertainty. Here, again we do not compare the bar rotation rate $\mathcal{R}$, because the definitions of the bar length differ between studies (Sect.~\ref{sec:fiducial_mass}) and dealing with this goes beyond the design of \specorbit{}.

The largest differences point to known difficulties of both approaches. In 8439-12702 our pattern speed is 3--5\,km\,s$^{-1}$\,arcsec$^{-1}$ below all four TW values. Here the photometric decomposition probably assigned the bar to an inner structure almost perpendicular to the isophotal bar, which itself lies only $\approx17^\circ$ from the line of nodes; at that angle the TW integrals are very sensitive to the position angle, and our TW value changes by a factor of four for $\pm2^\circ$ 
In 8313-9101 and 8309-9102, \specorbit{} and our TW differ by $\approx9$\,km\,s$^{-1}$\,arcsec$^{-1}$ in opposite directions, and no reliable published value is available. Changing the inclination of
10001-6103 and 9026-12705 changes the stellar mass by $\le0.10$\,dex, $f_{\rm DM}$ by $\le0.07$, and $|\Omega_{\rm p}|\sin i$ by $\le1.6$\,km\,s$^{-1}$\,arcsec$^{-1}$, within the uncertainties; the
photometric deprojection affects the parameters less than the differences between independent methods.

Taken together, \specorbit{} agrees with the independent estimates to within the spread of those estimates themselves. Published TW values for the same galaxy differ by up to 20 per cent, and the two DynPop halo models by 0.4\,dex in stellar mass, so the comparison cannot establish which method is right in an individual galaxy. The methods differ in their assumptions: the TW method
assumes a single pattern speed and a continuity equation obeyed by the tracer, and requires an accurate position angle. For the masses, the JAM models are axisymmetric and treat the bar as part of an axisymmetric mass distribution \citep[see][]{2012MNRAS.424.1495L}. If the bars experience slowdown, none of the methods discussed here includes this, so the resulting biases and their directions are unknown.

\input{tab_sample_params}

\section{Summary}
\label{sec:summary}

We have presented \specorbit, a new Schwarzschild orbit-superposition approach that is fitted directly to integral-field spectra, and applied it to barred galaxies from MaNGA. Our method solves several nested, ill-posed inverse problems whose solutions are not unique. \specorbit{}, however, delivers the one which is self-consistent by fitting the photometry and the spectra with orbits integrated in a rotating, non-axisymmetric potential, in which the mass-to-light ratio, the halo and the pattern speed are determined together, and the pattern speed and the masses are therefore mutually consistent by construction.

Its main elements are:
\begin{enumerate}
    \item Each orbit is represented by its own spectral cube, built from its LOSVDs, the PSF, and LSF-convoluted stellar templates, so that the orbit weights are fitted to the spectra and the stellar surface density at once. Kinematic information enters through the full line profiles, without LOSVD parametrisation constrains.
    
    \item The potential combines a deprojected multi-Gaussian model of the stars, with a radial gradient of the stellar mass-to-light ratio and a free disc thickness, a flattened NFW halo parametrised by its dark mass inside the kinematic field and its flattening, with the concentration taken from a concentration--mass relation, and a rotating bar. The orbit library is integrated in the rotating frame, so the bar pattern speed is a parameter of the model.
    
    \item The weights are found by quadratic programming with a noise floor and a regularisation in a space of orbital invariants, whose strength is set by a $\chi^2$ criterion. The potential parameters are explored with a quasi-random design~(Sobol phase) followed by an evolution strategy~(CMA-ES).
    
    \item With the dynamical solution fixed, the light of each orbit is decomposed into SSPs, either as smooth mixtures or as one SSP per orbit, which yields the stellar populations as functions of the orbital properties.
\end{enumerate}

In this work, we illustrated the \specorbit{} workflow and its deliverables on a small, visually selected sample of barred MaNGA galaxies, so the method was tested on some of the most complex dynamical systems in the nearby Universe: non-axisymmetric, rotating potentials in which a large fraction of the stars move on resonant or chaotic orbits. MaNGA also sets demanding observational conditions. The spectral resolution is moderate ($R\approx2000$), the PSF (FWHM $\approx2.5''$, 1.4--4\,kpc at the redshifts of the sample) is a significant fraction of the bar length in many galaxies, and the field of view reaches only 1.5 or 2.5 effective radii, so the outer disc and the dark halo are constrained only indirectly.

Under these conditions, the method behaved well and ran with the same setup for every galaxy. The spatial binning, the template pair, the regularisation strength and the search over the gravitational potential are all set by rules that depend on the data. No step of the dynamical and population modelling was tuned for a particular galaxy, which matters for applications to large samples; only the photometric decompositions were inspected visually. A single \specorbit{} fit is much more expensive than a JAM model: the fiducial galaxy needed several hundred orbit models in the search. Once it is running, it needs little to no attention.

The agreement or disagreement of the measured parameters for galaxies in our sample presented in this work with literature values should not be taken as a final solution. A future analysis would cover the choice of halo and stellar mass-to-light parametrisation, the spectral library, the size of the orbit library and the regularisation. Therefore, while the solutions are fully self-consistent, they still need to be tested against existing measurements of the same galaxies, against results from more traditional, widely used techniques, and against mock IFS observations of simulated galaxies (as done for other orbit models of barred galaxies by \cite{2025A&A...700A.249J} and \cite{2026MNRAS.552g1689T}), and on data of higher quality, such as those of the MUSE TIMER~\citep{2019MNRAS.482..506G} and PHANGS-MUSE~\citep{2022A&A...659A.191E} surveys. This is the subject of forthcoming papers.

\specorbit{} depends on the quality of the photometric data and the model. The stellar potential follows from the deprojected light distribution. As for any dynamical model, uncertainties in the inclination, the intrinsic shape of the bar, dust attenuation and the treatment of the PSF therefore propagate directly into the mass model and the orbit library. Interacting or dynamically evolving systems, such as galaxies with tidal features, lopsided discs, will require further development of the method; such systems are too far away from equilibrium, so a steady-state orbit superposition does not apply to them directly. The method assumes a quasi-equilibrium state with a bar rotating at a fixed pattern speed. This assumption is part of any galaxy model that aims to measure masses, the dynamical state or bar pattern speeds, whether it is based on Jeans equations, orbit superposition or particle methods.

For the stellar populations, \specorbit{} relies on current spectral libraries. The results inherit the coverage and systematics of the SSP models, including the underlying isochrones and the available range in metallicity and $[\alpha/{\rm Fe}]$. The implementation is flexible enough to use libraries of individual stellar spectra as well~\citep[e.g.,][]{2006MNRAS.371..703S, 2019ApJ...883..175Y, 2022A&A...660A..34V}. In that case, each orbit is assigned a mixture of stars with known $T_{\rm eff}$, $\log g$ and metallicity, which provides no age information directly. Turning such a solution into ages requires additional modelling, for instance by comparing the inferred distribution of stellar parameters with isochrones and the IMF treatment. This remains an open part of the present approach and will be a focus of future development.

\begin{acknowledgements}
S.K. acknowledges support from the Deutsche Forschungsgemeinschaft under the grant KH~500/2-1. \\

Funding for the Sloan Digital Sky 
Survey IV has been provided by the 
Alfred P. Sloan Foundation, the U.S. 
Department of Energy Office of 
Science, and the Participating 
Institutions. 

SDSS-IV acknowledges support and 
resources from the Center for High 
Performance Computing  at the 
University of Utah. The SDSS 
website is www.sdss4.org.

SDSS-IV is managed by the 
Astrophysical Research Consortium 
for the Participating Institutions 
of the SDSS Collaboration including 
the Brazilian Participation Group, 
the Carnegie Institution for Science, 
Carnegie Mellon University, Center for 
Astrophysics | Harvard \& 
Smithsonian, the Chilean Participation 
Group, the French Participation Group, 
Instituto de Astrof\'isica de 
Canarias, The Johns Hopkins 
University, Kavli Institute for the 
Physics and Mathematics of the 
Universe (IPMU) / University of 
Tokyo, the Korean Participation Group, 
Lawrence Berkeley National Laboratory, 
Leibniz Institut f\"ur Astrophysik 
Potsdam (AIP),  Max-Planck-Institut 
f\"ur Astronomie (MPIA Heidelberg), 
Max-Planck-Institut f\"ur 
Astrophysik (MPA Garching), 
Max-Planck-Institut f\"ur 
Extraterrestrische Physik (MPE), 
National Astronomical Observatories of 
China, New Mexico State University, 
New York University, University of 
Notre Dame, Observat\'ario 
Nacional / MCTI, The Ohio State 
University, Pennsylvania State 
University, Shanghai 
Astronomical Observatory, United 
Kingdom Participation Group, 
Universidad Nacional Aut\'onoma 
de M\'exico, University of Arizona, 
University of Colorado Boulder, 
University of Oxford, University of 
Portsmouth, University of Utah, 
University of Virginia, University 
of Washington, University of 
Wisconsin, Vanderbilt University, 
and Yale University. \\
The Legacy Surveys consist of three individual and complementary projects: the Dark Energy Camera Legacy Survey (DECaLS; Proposal ID \#2014B-0404; PIs: David Schlegel and Arjun Dey), the Beijing-Arizona Sky Survey (BASS; NOAO Prop. ID \#2015A-0801; PIs: Zhou Xu and Xiaohui Fan), and the Mayall z-band Legacy Survey (MzLS; Prop. ID \#2016A-0453; PI: Arjun Dey). DECaLS, BASS and MzLS together include data obtained, respectively, at the Blanco telescope, Cerro Tololo Inter-American Observatory, NSF’s NOIRLab; the Bok telescope, Steward Observatory, University of Arizona; and the Mayall telescope, Kitt Peak National Observatory, NOIRLab. Pipeline processing and analyses of the data were supported by NOIRLab and the Lawrence Berkeley National Laboratory (LBNL). The Legacy Surveys project is honored to be permitted to conduct astronomical research on I’oligam Du’ag (Kitt Peak), a mountain with particular significance to the Tohono O’odham Nation.

NOIRLab is operated by the Association of Universities for Research in Astronomy (AURA) under a cooperative agreement with the National Science Foundation. LBNL is managed by the Regents of the University of California under contract to the U.S. Department of Energy.

This project used data obtained with the Dark Energy Camera (DECam), which was constructed by the Dark Energy Survey (DES) collaboration. Funding for the DES Projects has been provided by the U.S. Department of Energy, the U.S. National Science Foundation, the Ministry of Science and Education of Spain, the Science and Technology Facilities Council of the United Kingdom, the Higher Education Funding Council for England, the National Center for Supercomputing Applications at the University of Illinois at Urbana-Champaign, the Kavli Institute of Cosmological Physics at the University of Chicago, Center for Cosmology and Astro-Particle Physics at the Ohio State University, the Mitchell Institute for Fundamental Physics and Astronomy at Texas A\&M University, Financiadora de Estudos e Projetos, Fundacao Carlos Chagas Filho de Amparo, Financiadora de Estudos e Projetos, Fundacao Carlos Chagas Filho de Amparo a Pesquisa do Estado do Rio de Janeiro, Conselho Nacional de Desenvolvimento Cientifico e Tecnologico and the Ministerio da Ciencia, Tecnologia e Inovacao, the Deutsche Forschungsgemeinschaft and the Collaborating Institutions in the Dark Energy Survey. The Collaborating Institutions are Argonne National Laboratory, the University of California at Santa Cruz, the University of Cambridge, Centro de Investigaciones Energeticas, Medioambientales y Tecnologicas-Madrid, the University of Chicago, University College London, the DES-Brazil Consortium, the University of Edinburgh, the Eidgenossische Technische Hochschule (ETH) Zurich, Fermi National Accelerator Laboratory, the University of Illinois at Urbana-Champaign, the Institut de Ciencies de l’Espai (IEEC/CSIC), the Institut de Fisica d’Altes Energies, Lawrence Berkeley National Laboratory, the Ludwig Maximilians Universitat Munchen and the associated Excellence Cluster Universe, the University of Michigan, NSF’s NOIRLab, the University of Nottingham, the Ohio State University, the University of Pennsylvania, the University of Portsmouth, SLAC National Accelerator Laboratory, Stanford University, the University of Sussex, and Texas A\&M University.

BASS is a key project of the Telescope Access Program (TAP), which has been funded by the National Astronomical Observatories of China, the Chinese Academy of Sciences (the Strategic Priority Research Program “The Emergence of Cosmological Structures” Grant \# XDB09000000), and the Special Fund for Astronomy from the Ministry of Finance. The BASS is also supported by the External Cooperation Program of Chinese Academy of Sciences (Grant \# 114A11KYSB20160057), and Chinese National Natural Science Foundation (Grant \# 12120101003, \# 11433005).

The Legacy Survey team makes use of data products from the Near-Earth Object Wide-field Infrared Survey Explorer (NEOWISE), which is a project of the Jet Propulsion Laboratory/California Institute of Technology. NEOWISE is funded by the National Aeronautics and Space Administration.

The Legacy Surveys imaging of the DESI footprint is supported by the Director, Office of Science, Office of High Energy Physics of the U.S. Department of Energy under Contract No. DE-AC02-05CH11231, by the National Energy Research Scientific Computing Center, a DOE Office of Science User Facility under the same contract; and by the U.S. National Science Foundation, Division of Astronomical Sciences under Contract No. AST-0950945 to NOAO. \\


\end{acknowledgements}

\bibliographystyle{aa_url} 
\bibliography{bibliography}

\begin{appendix}

\section{Other galaxies}
\label{app:galaxies}

\begin{figure*}
    \centering
    \kinmap{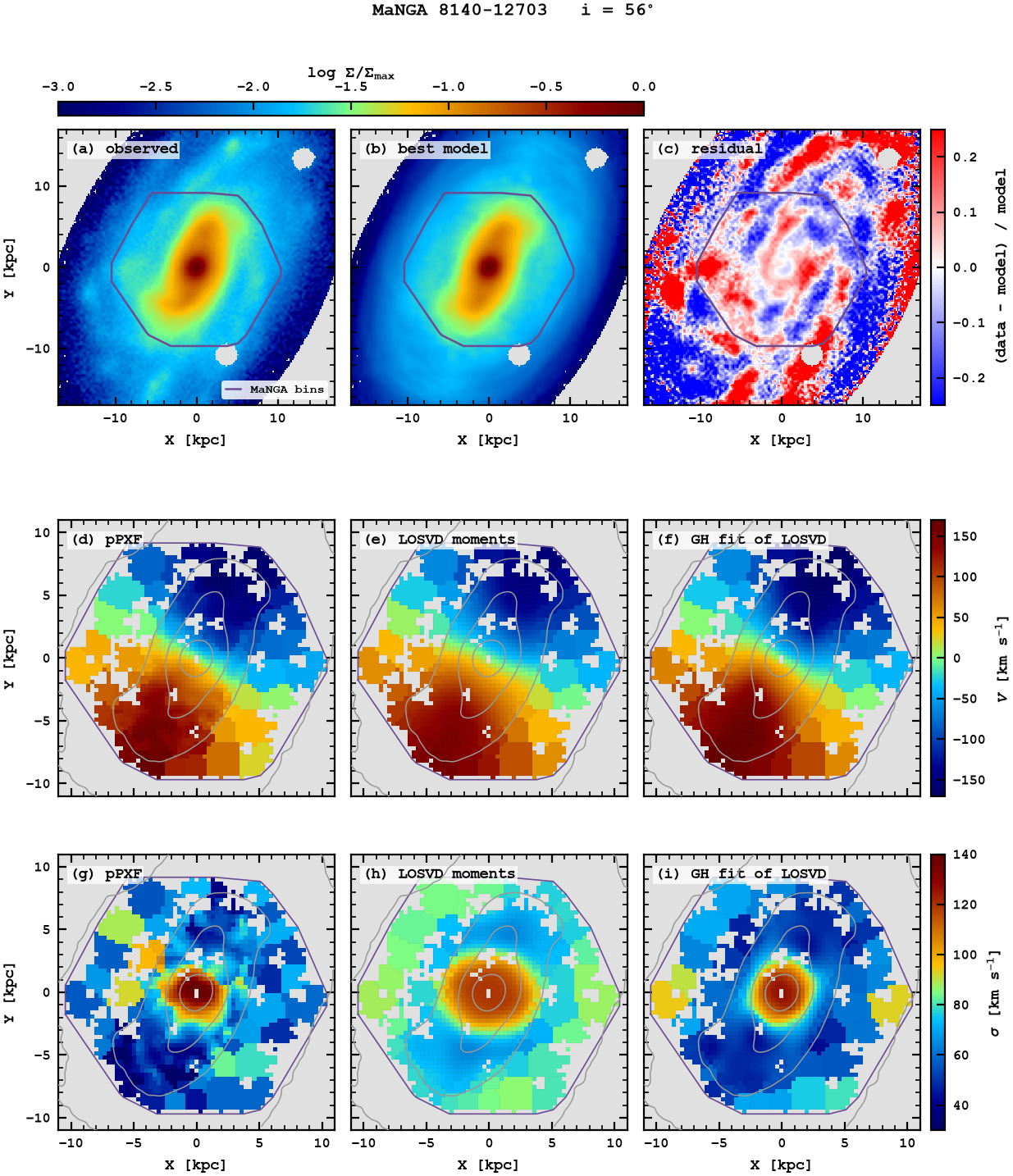}\hfill\kinmap{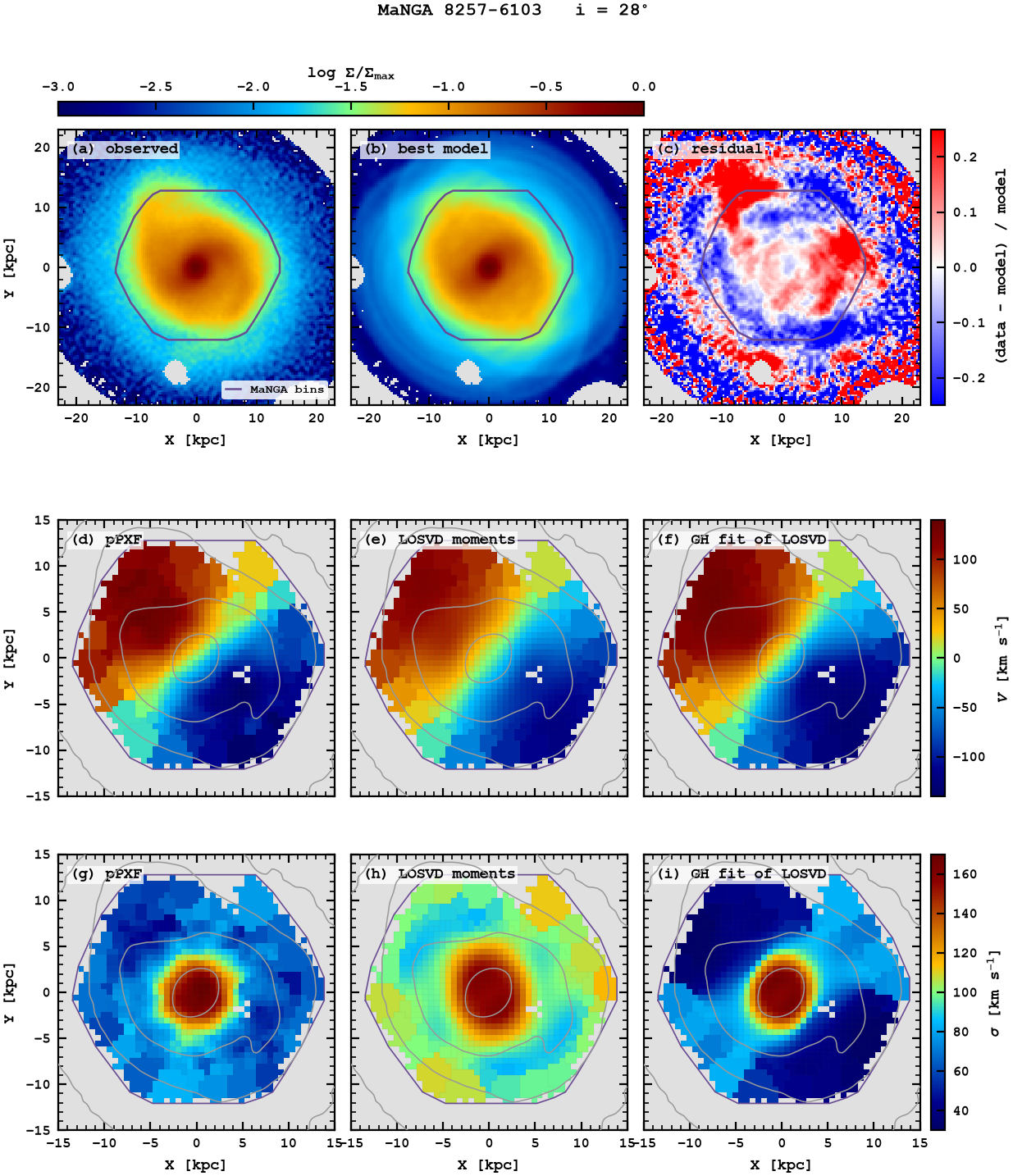}\\[2mm]
    \kinmap{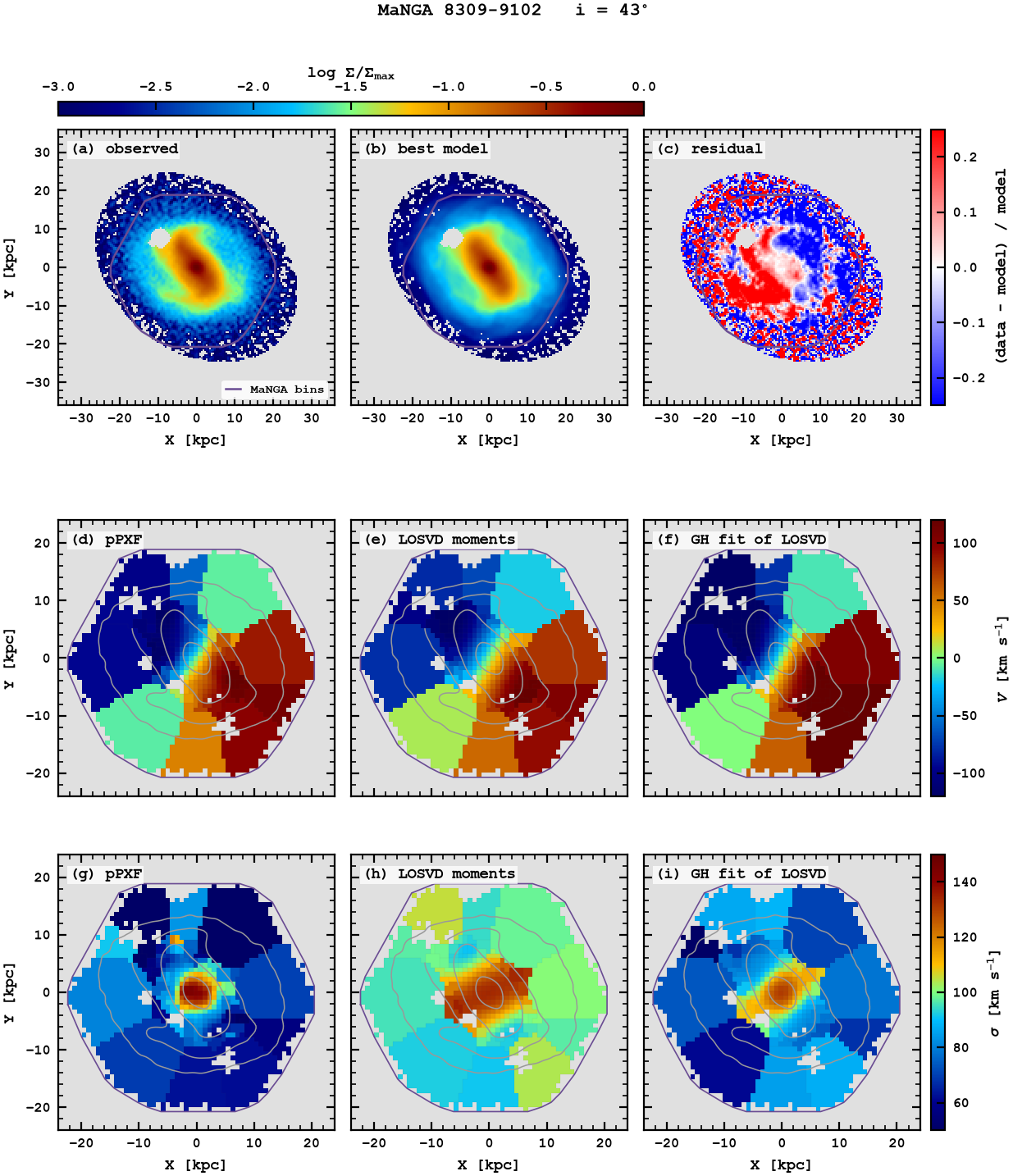}\hfill\kinmap{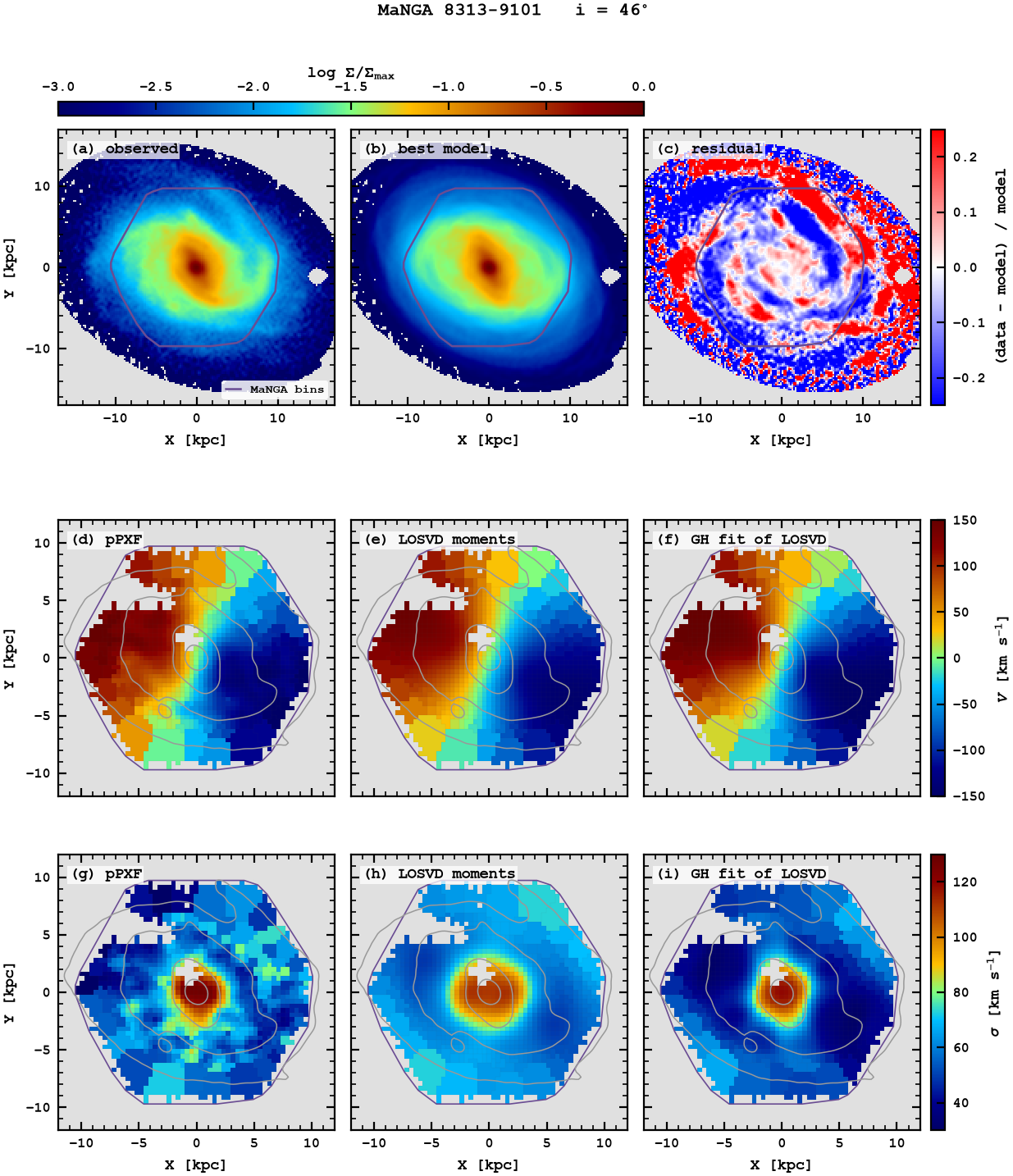}
    \caption{Density and stellar kinematics of the best models of the sample, one galaxy per panel (model
inclination in the title). Top row: stellar surface density fitted by the model (a), projected density of the best orbit model (b), on a logarithmic scale relative to the maximum, and their fractional difference (c);
grey pixels are not part of the density fit. Middle and bottom rows: line-of-sight velocity (d--f) and velocity dispersion (g--i), from a pPXF G-H fit of the observed spectra (d, g), from the moments of the line-of-sight velocity distribution of the best model (e, h), and from a G-H fit of that model distribution (f, i), on a common colour scale per galaxy. }
    \label{fig:sample_kin}
\end{figure*}

\begin{figure*}
    \centering
    \kinmap{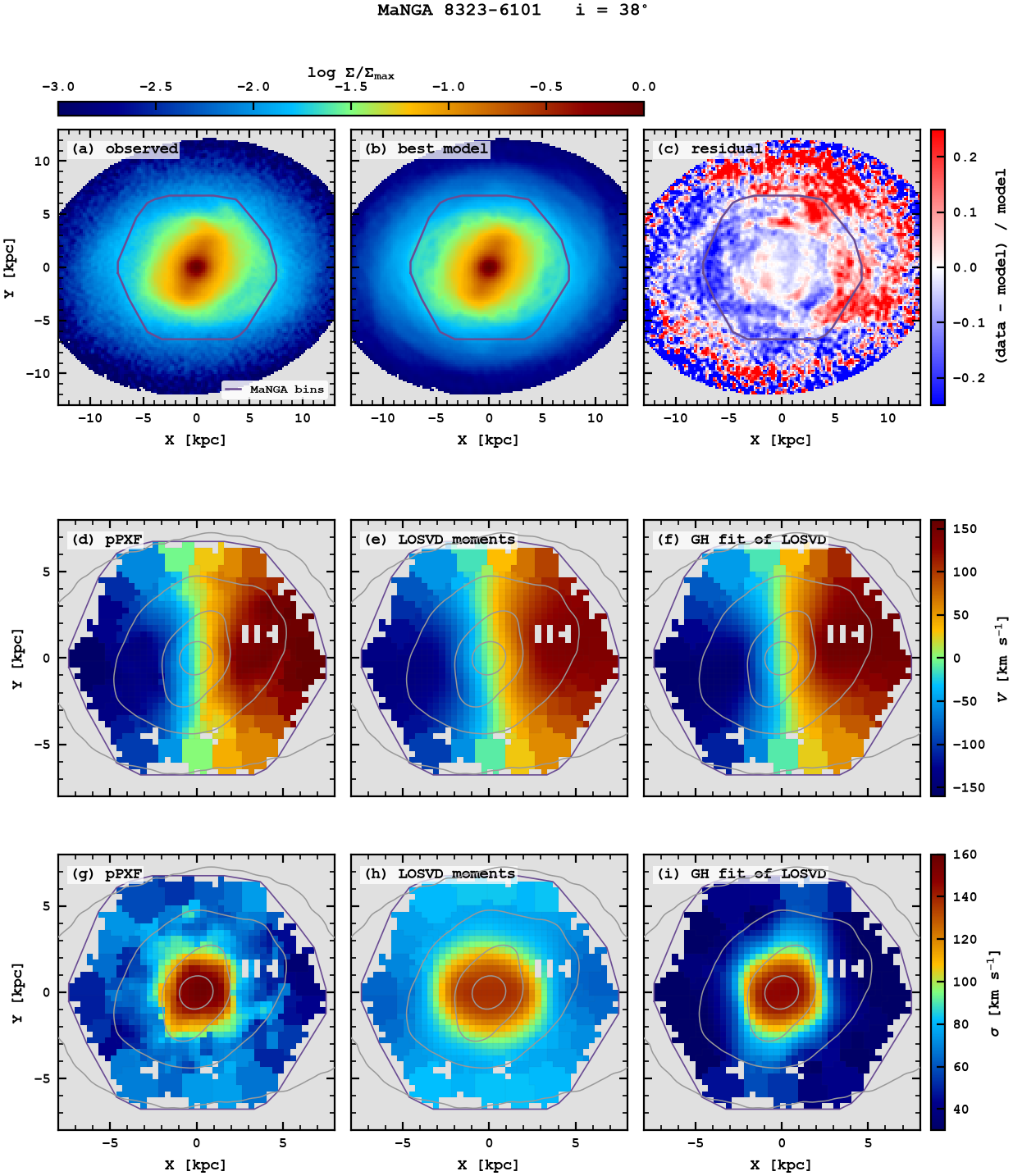}\hfill\kinmap{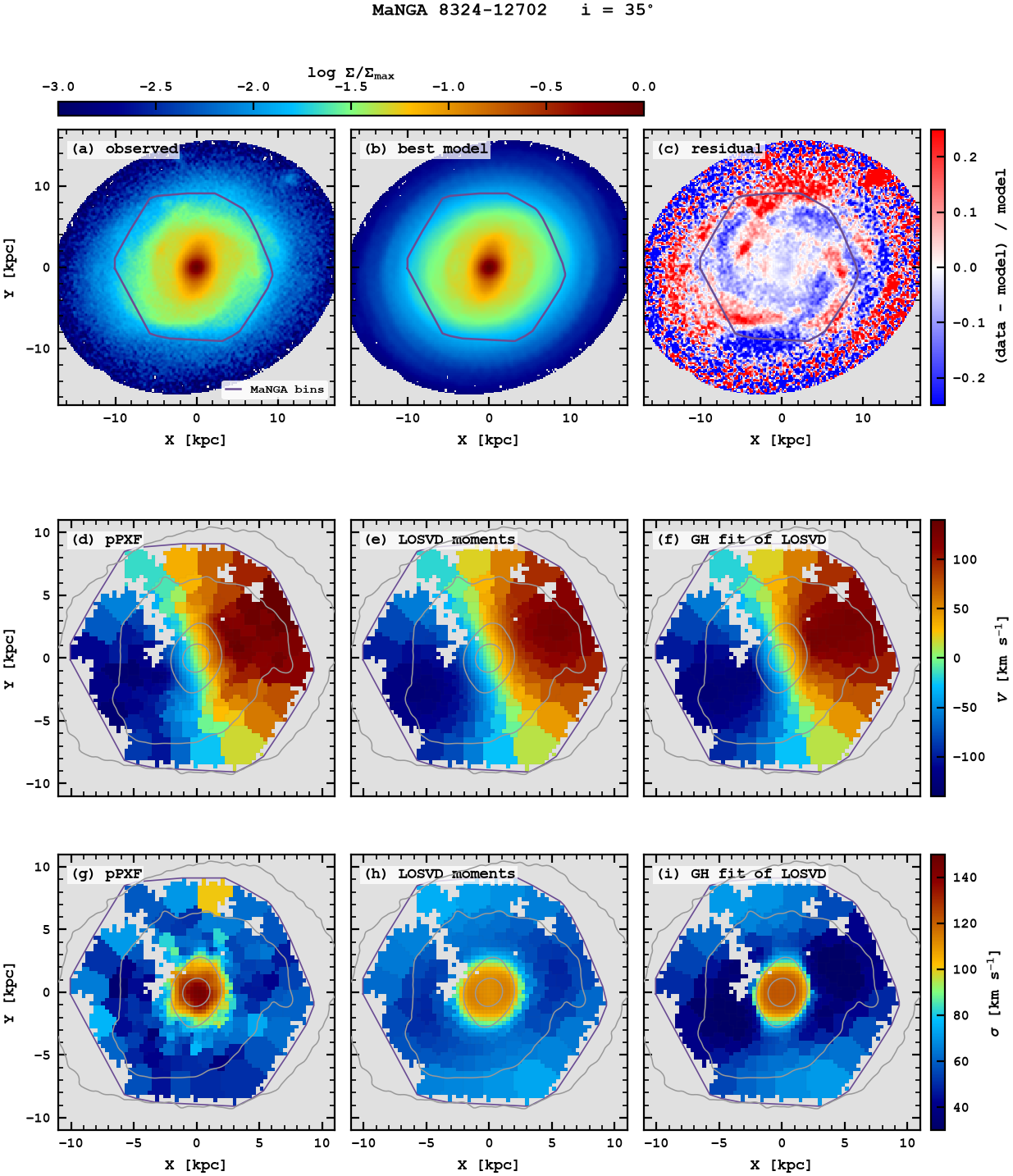}\\[2mm]
    \kinmap{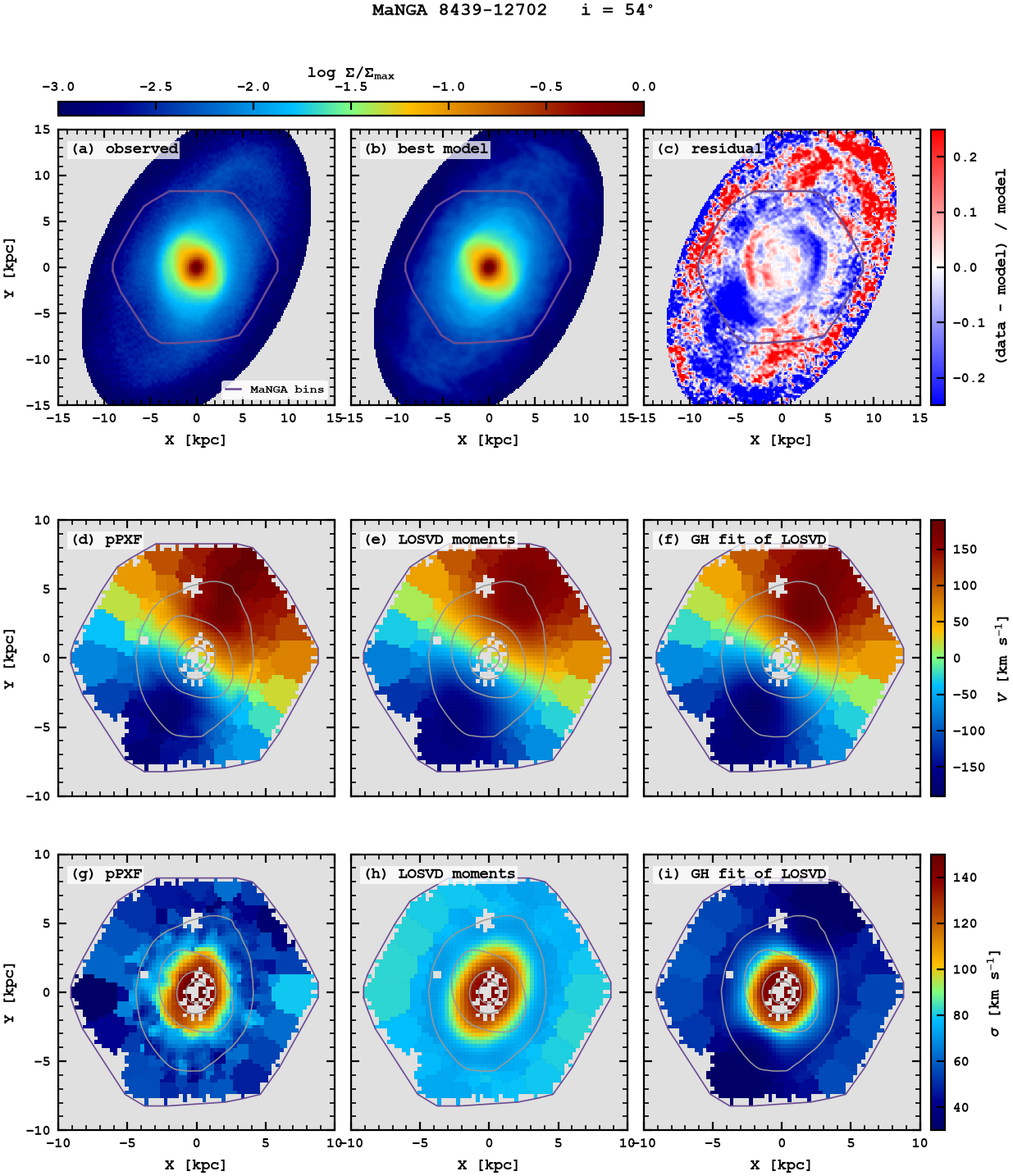}\hfill\kinmap{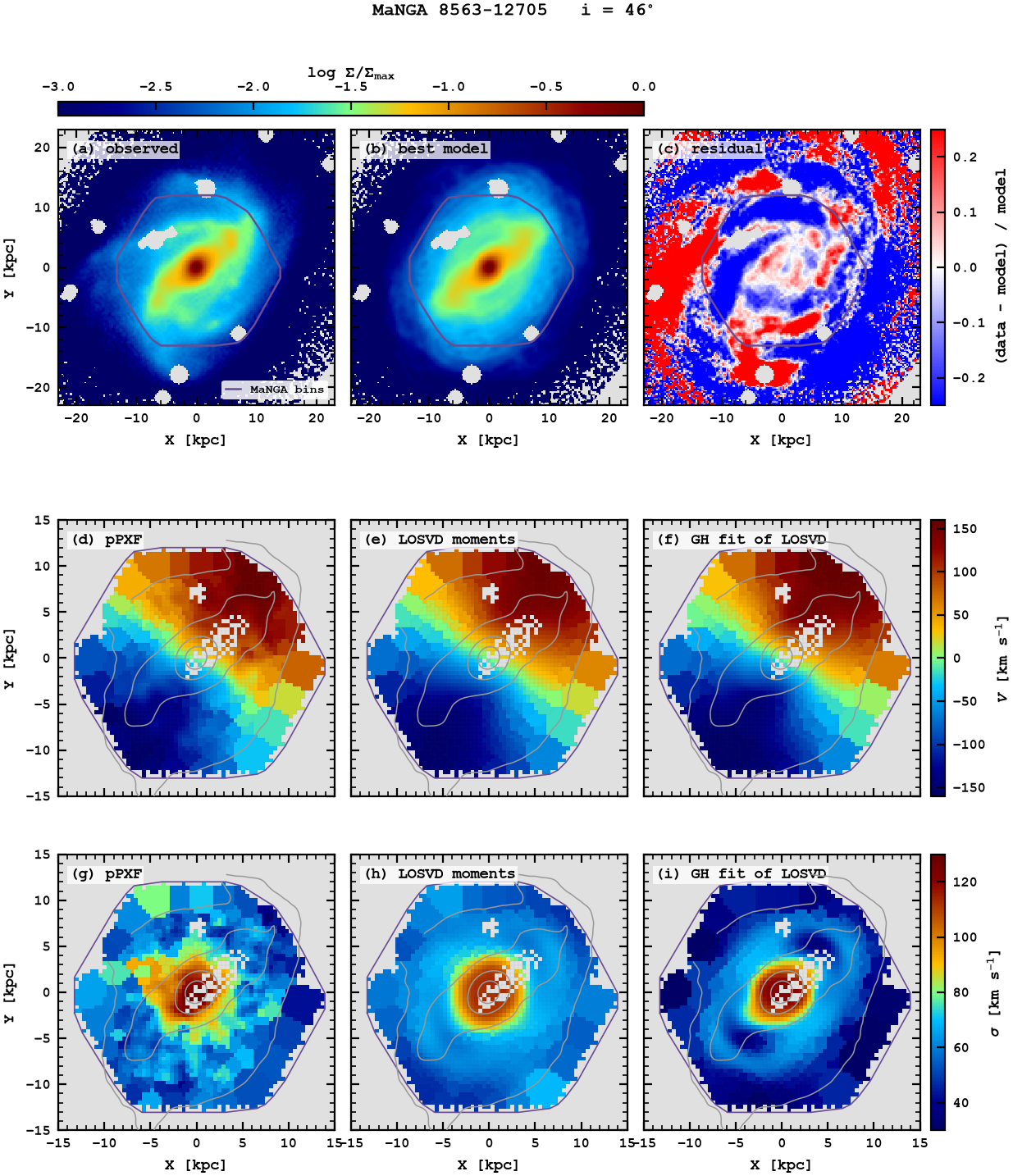}
    \caption{Fig.~\ref{fig:sample_kin} continued.}\label{fig:sample_kin2}
\end{figure*}

\begin{figure*}
    \centering
    \kinmap{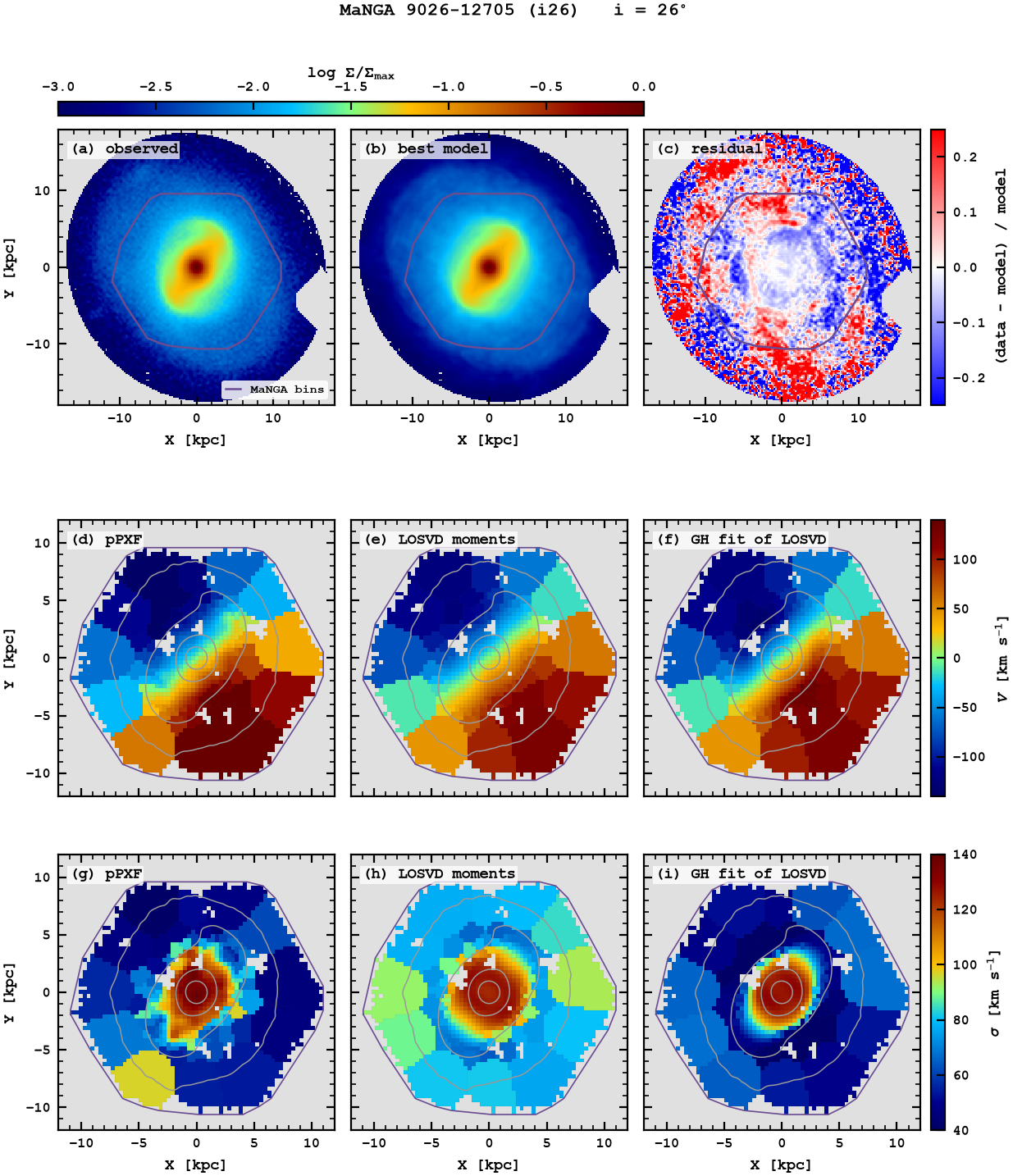}\hfill\kinmap{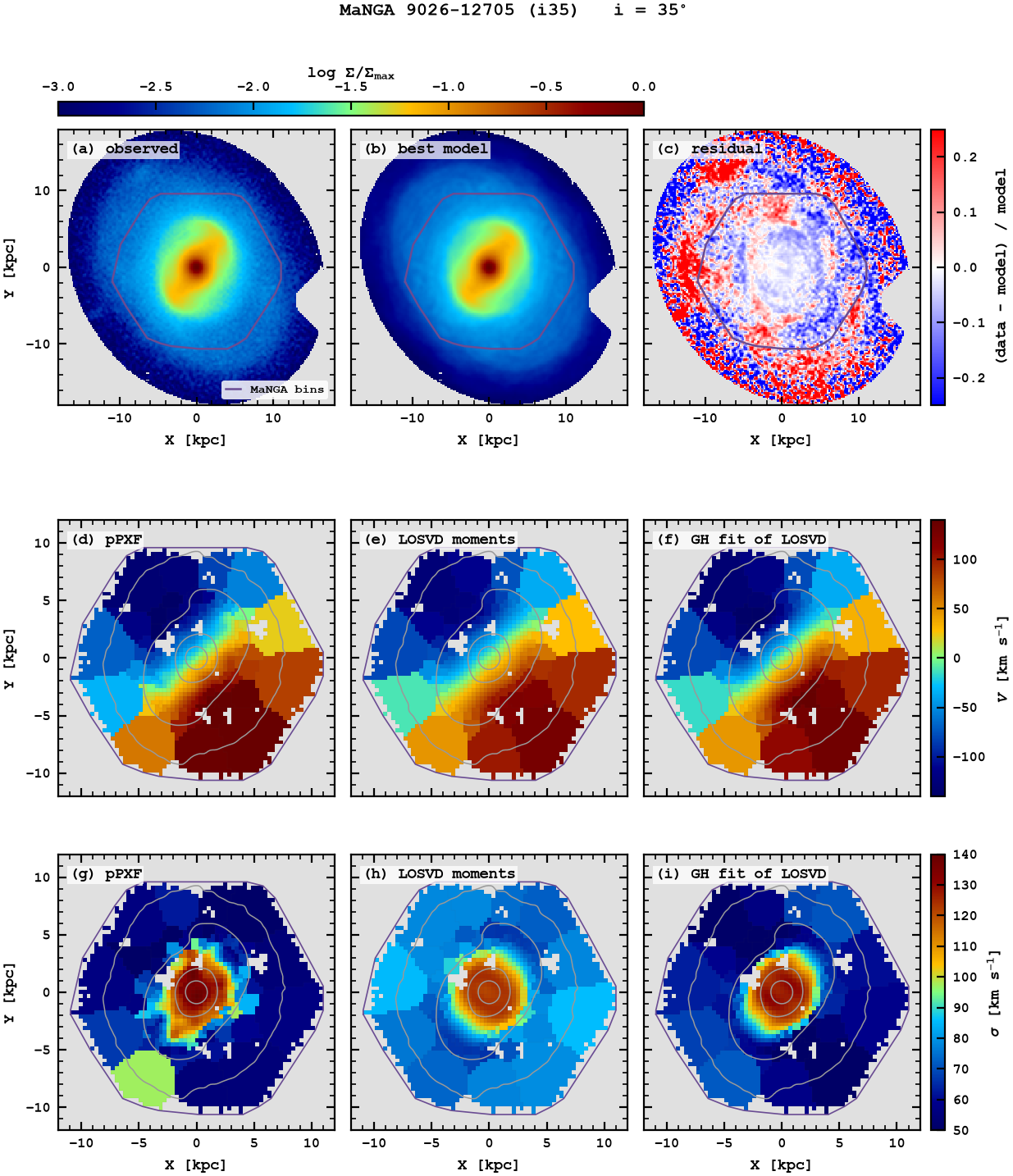}\\[2mm]
    \kinmap{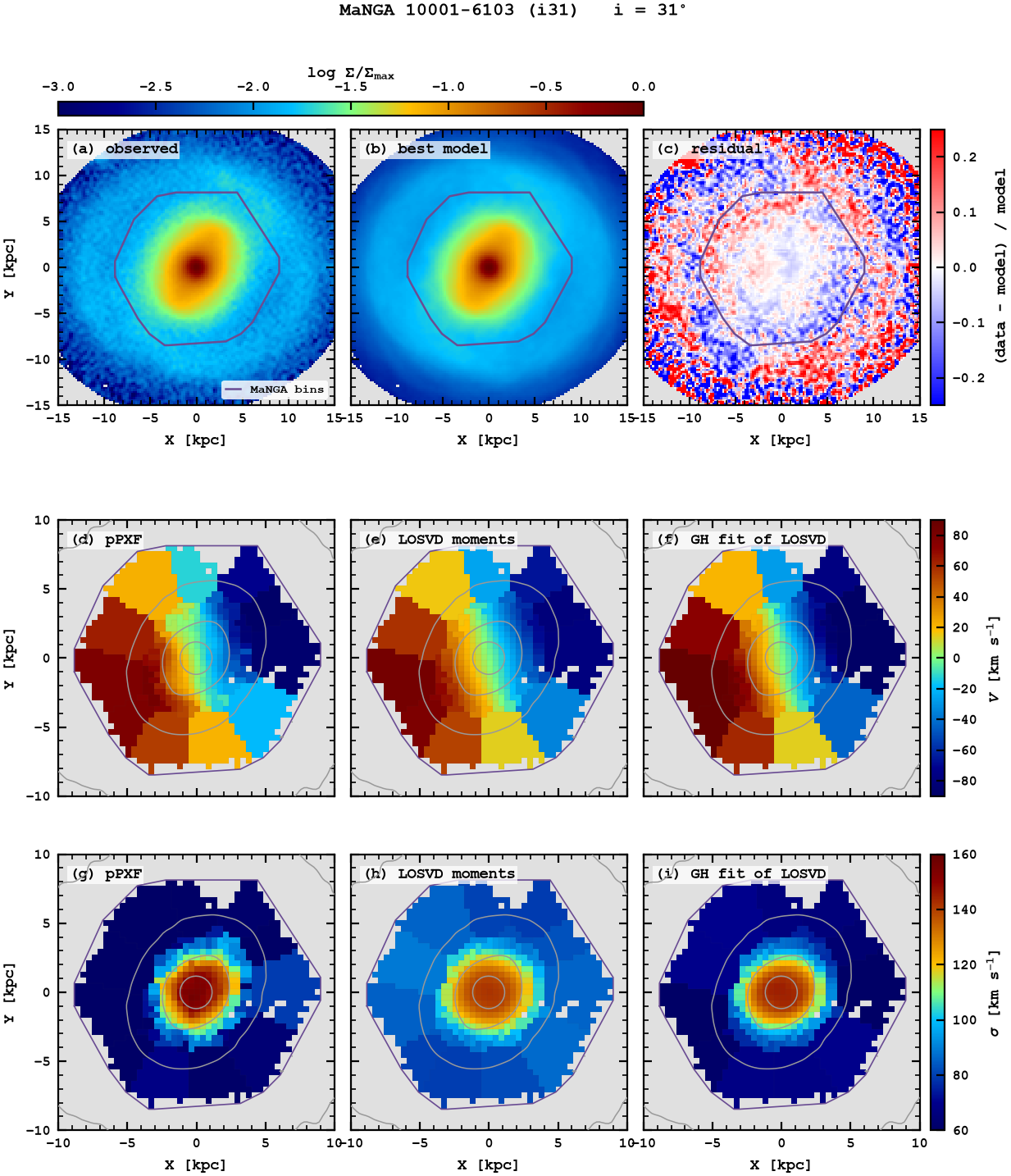}\hfill\kinmap{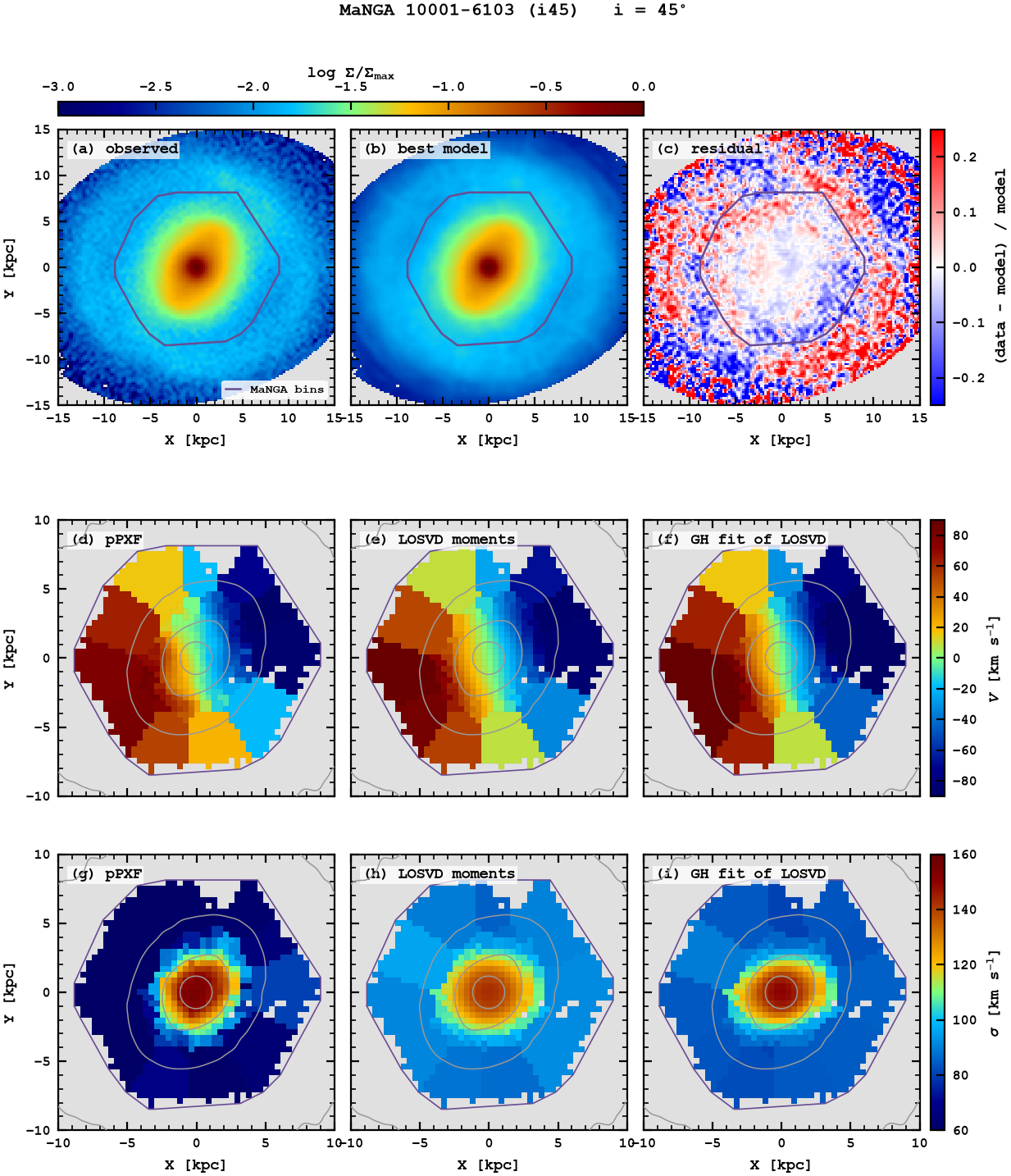}
    \caption{Fig.~\ref{fig:sample_kin} continued, for the two inclinations of the deprojection of MaNGA 9026-12705 (top) and 10001-6103 (bottom).}\label{fig:sample_kin3}
\end{figure*}

\begin{figure*}
    \centering
    \kinmap{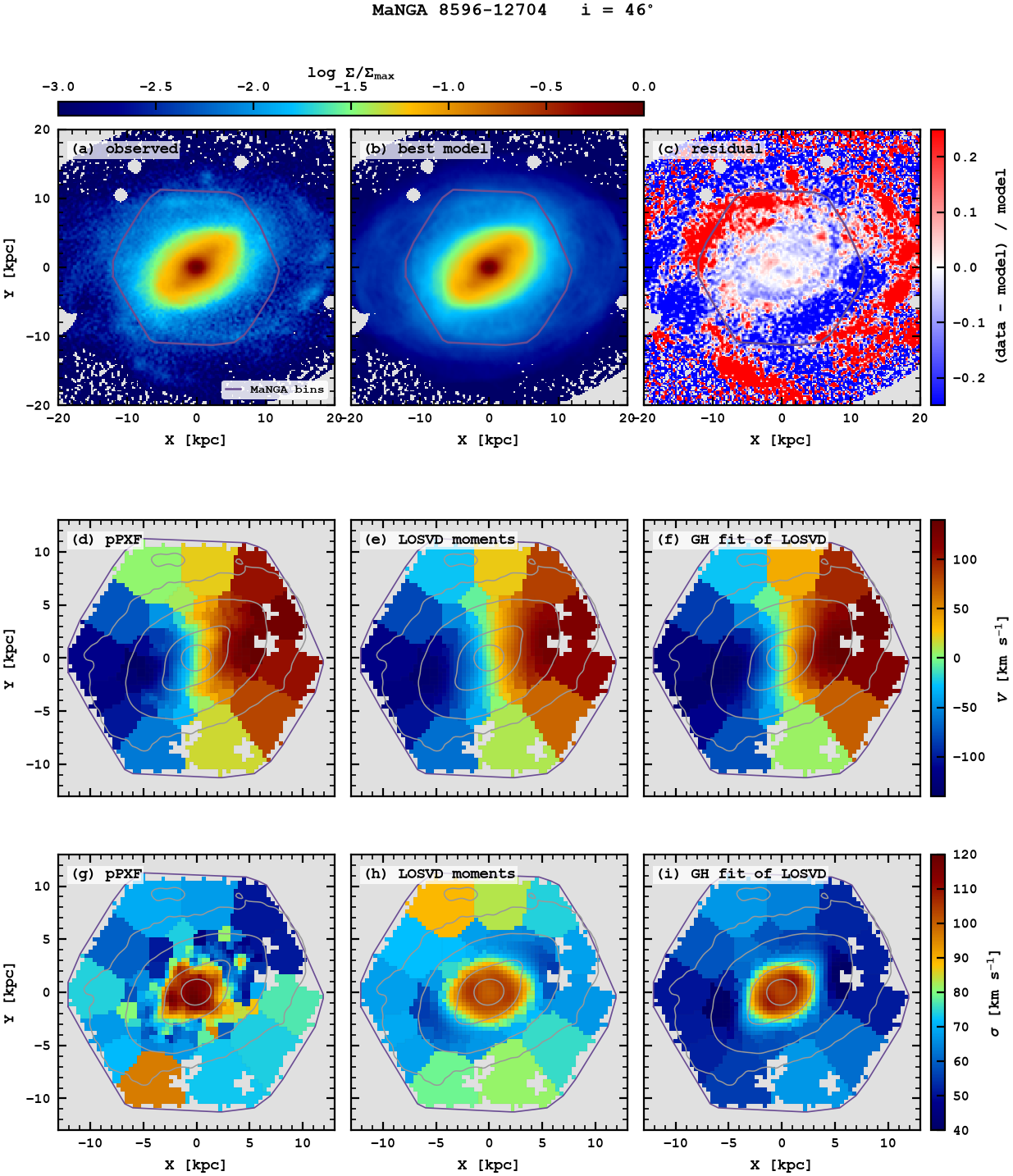}
    \caption{Fig.~\ref{fig:sample_kin} continued.}\label{fig:sample_kin4}
\end{figure*}

\begin{figure*}
    \centering
    \popmap{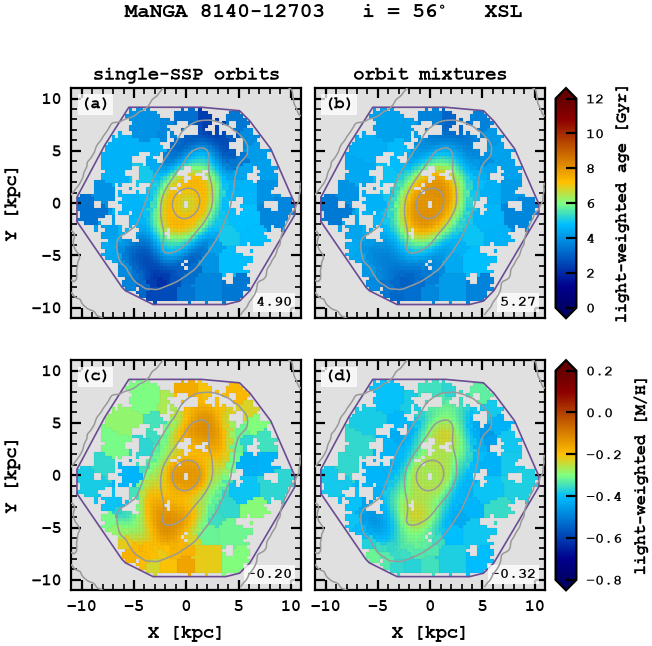}\hfill\popmap{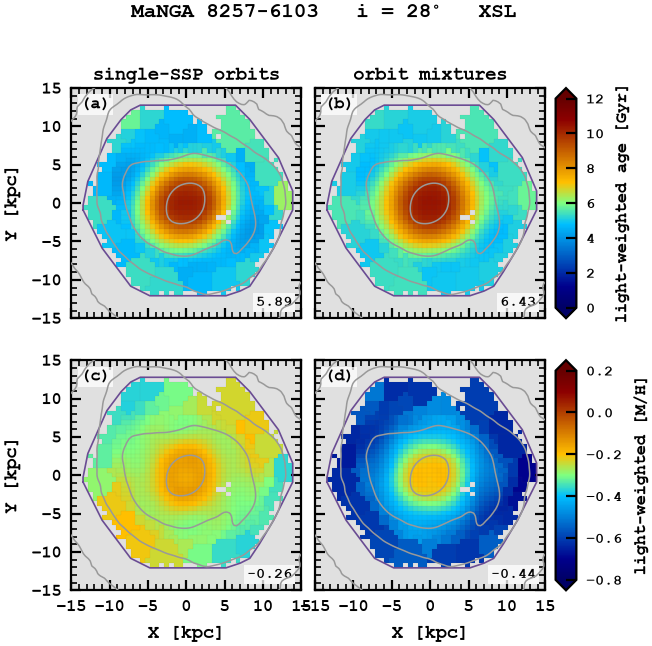}\\[2mm]
    \popmap{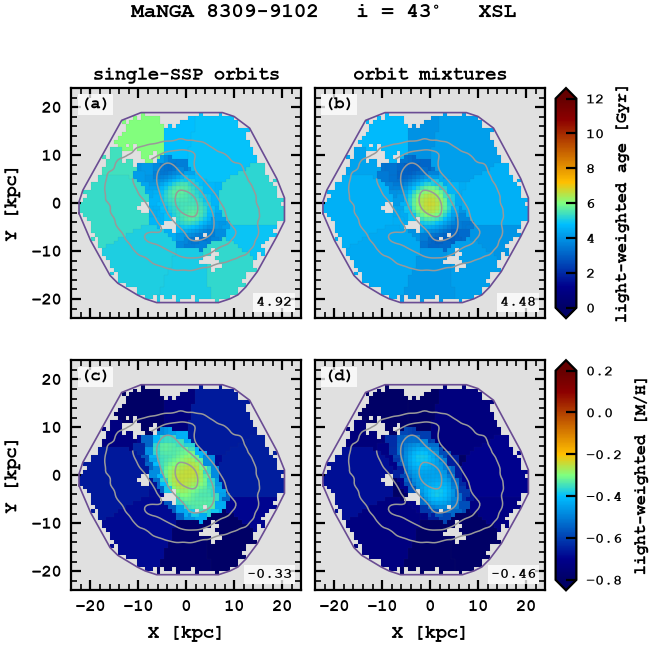}\hfill\popmap{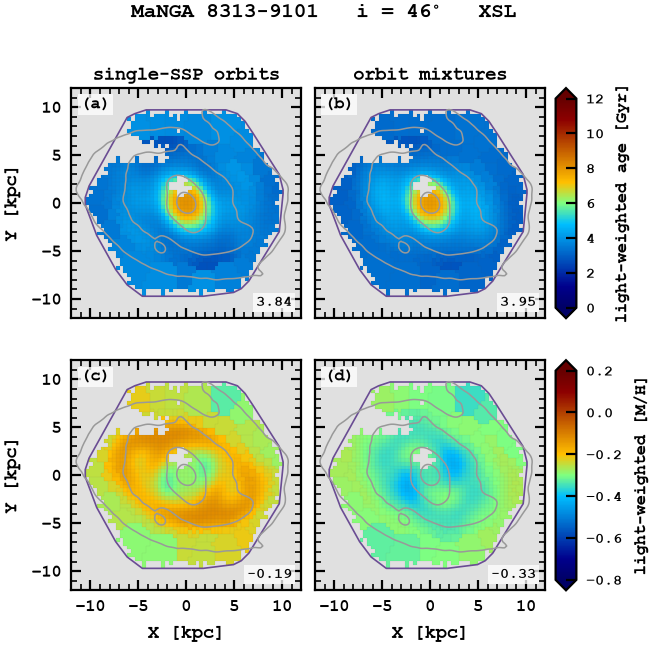}
    \caption{Light-weighted stellar age (top row of each panel) and metallicity (bottom row) of the best models of the sample, from the XSL population fits at fixed orbit weights: each orbit assigned a single SSP (left) and each orbit a mixture of SSPs (right). Colour ranges are the same for all galaxies; the median over the bins is given in each map.}
    \label{fig:sample_pop}
\end{figure*}

\begin{figure*}
    \centering
    \popmap{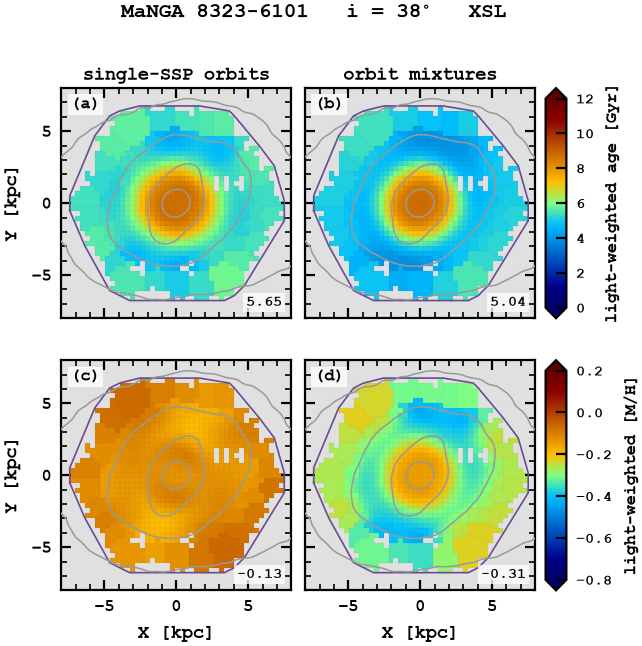}\hfill\popmap{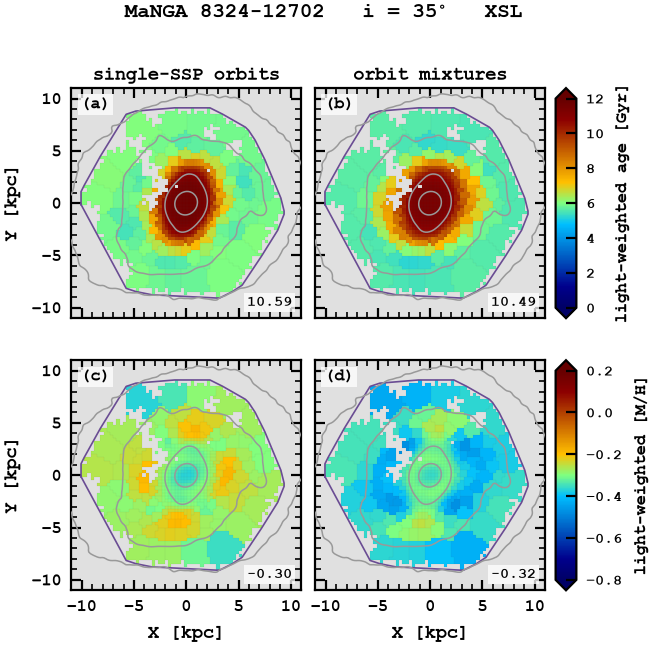}\\[2mm]
    \popmap{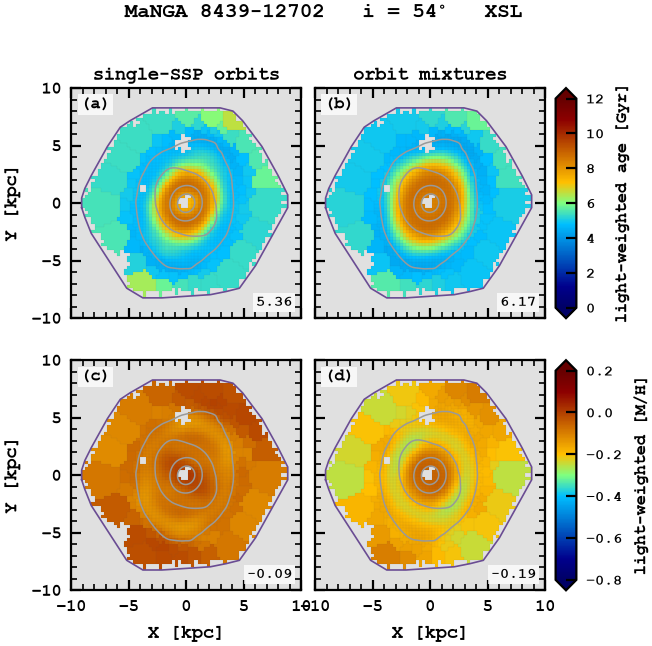}\hfill\popmap{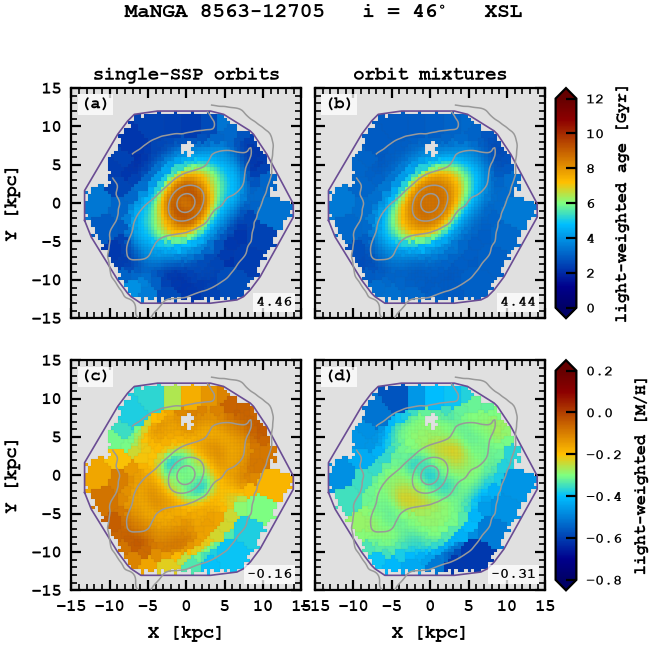}
    \caption{Fig.~\ref{fig:sample_pop} continued.}\label{fig:sample_pop2}
\end{figure*}

\begin{figure*}
    \centering
    \popmap{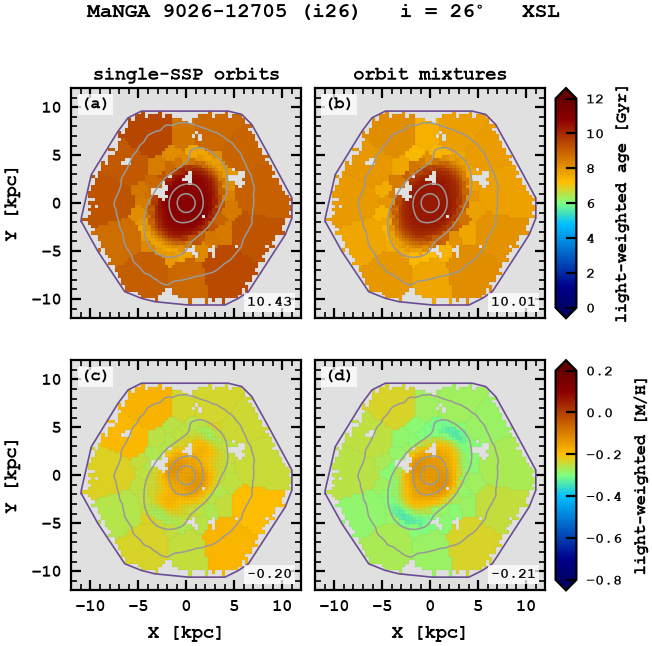}\hfill\popmap{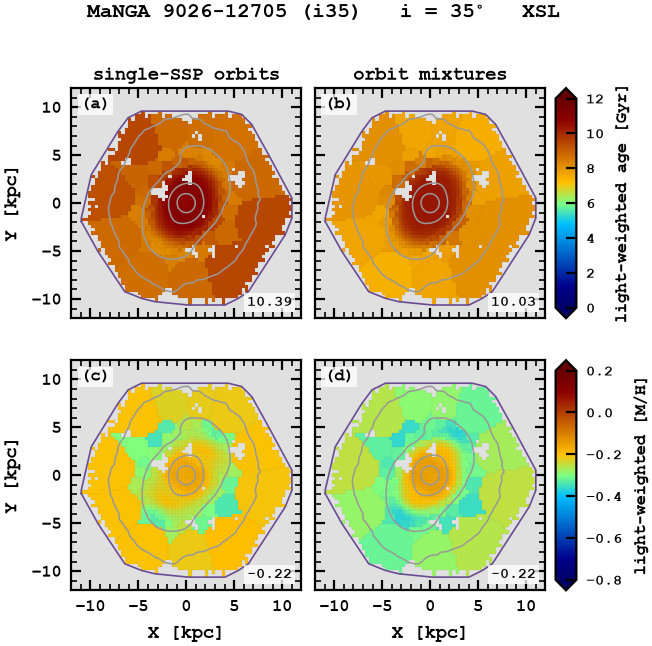}\\[2mm]
    \popmap{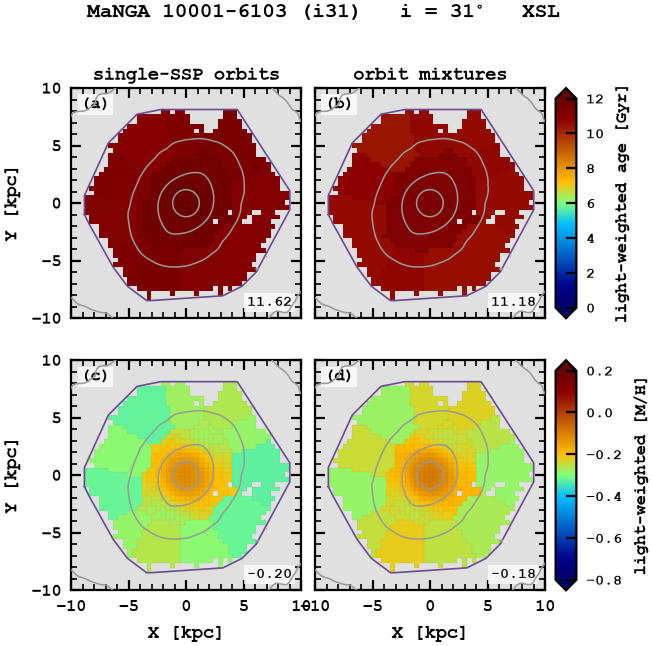}\hfill\popmap{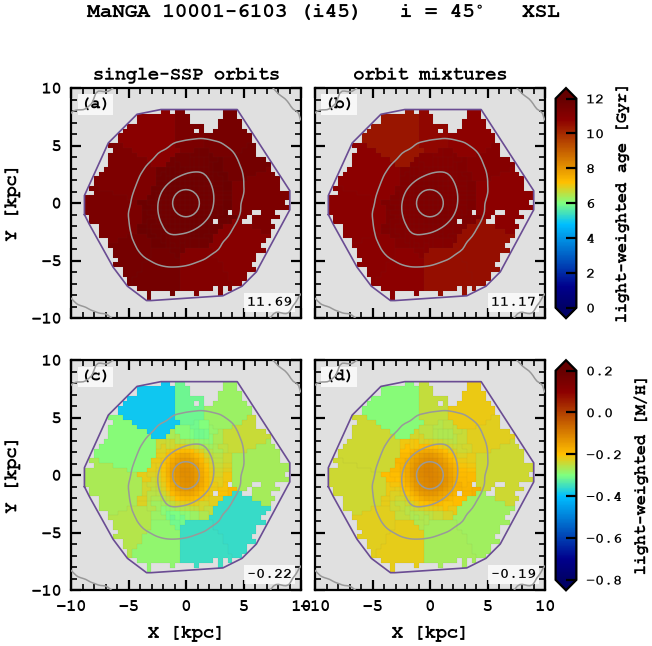}
    \caption{Fig.~\ref{fig:sample_pop} continued, for the two inclinations of the deprojection of MaNGA 9026-12705 (top) and 10001-6103 (bottom).}\label{fig:sample_pop3}
\end{figure*}

\begin{figure*}
    \centering
    \popmap{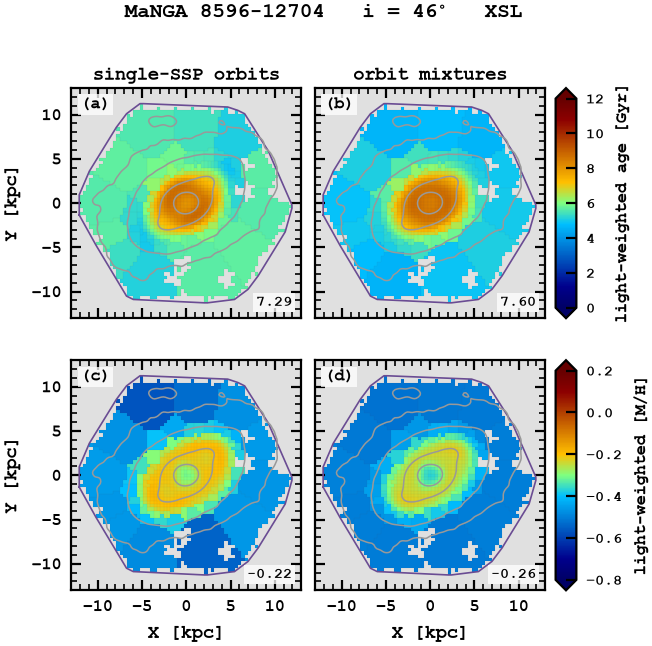}
    \caption{Fig.~\ref{fig:sample_pop} continued.}\label{fig:sample_pop4}
\end{figure*}

\begin{figure*}
    \centering
    \sampfig{sample_amr}{8140-12703}\hfill\sampfig{sample_amr}{8257-6103}\\[2mm]
    \sampfig{sample_amr}{8309-9102}\hfill\sampfig{sample_amr}{8313-9101}\\[2mm]
    \sampfig{sample_amr}{8323-6101}\hfill\sampfig{sample_amr}{8324-12702}\\[2mm]
    \sampfig{sample_amr}{8439-12702}\hfill\sampfig{sample_amr}{8563-12705}
    \caption{Age--metallicity distribution of the stellar mass inside the MaNGA field of view for the galaxies of the sample, as in Fig.~\ref{fig:amr}, from the XSL population fits at fixed orbit weights: each orbit assigned a single SSP (left) and each orbit a mixture of SSPs (right). The light of SSP $n$ in bin $b$ is its light fraction times the flux of the binned spectrum, summed over the bins and converted to mass with the SSP mass-to-light ratio; the colour gives the fraction of the stellar mass in each cell of the SSP grid~(cells below $10^{-3}$ are white). The mass-weighted mean age and [M/H] are given in the panels.}
    \label{fig:sample_amr}
\end{figure*}

\begin{figure*}
    \centering
    \sampfig{sample_amr}{8596-12704}\hfill\mbox{}\\[2mm]
    \sampfig{sample_amr}{9026-12705_i26}\hfill\sampfig{sample_amr}{9026-12705_i35}\\[2mm]
    \sampfig{sample_amr}{10001-6103_i31}\hfill\sampfig{sample_amr}{10001-6103_i45}
    \caption{Fig.~\ref{fig:sample_amr} continued; for MaNGA 9026-12705 and 10001-6103 the two inclinations of the deprojection.}\label{fig:sample_amr2}
\end{figure*}

\begin{figure*}
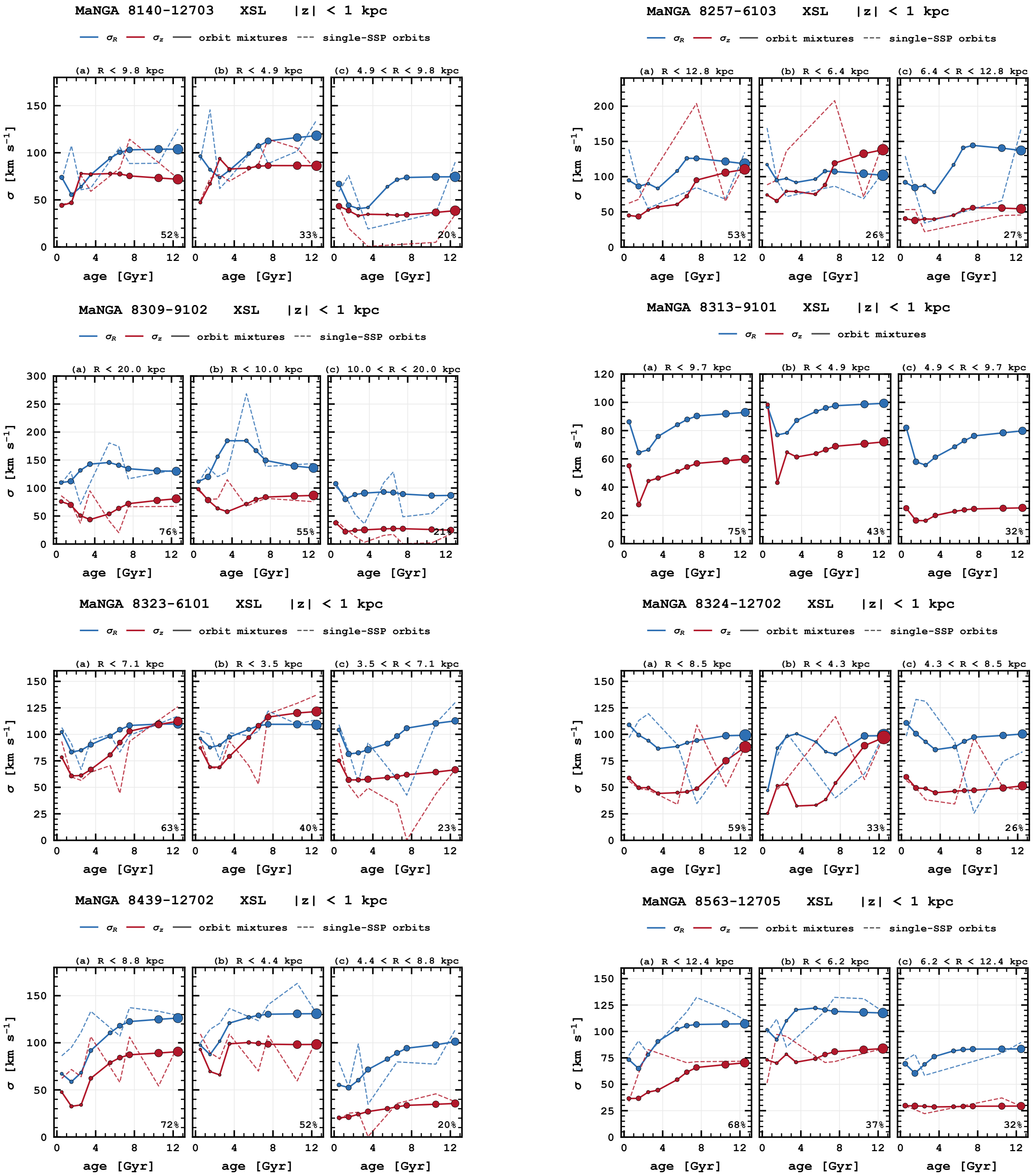

    \centering
    \sampfig{sample_avr}{8140-12703}\hfill\sampfig{sample_avr}{8257-6103}\\[2mm]
    \sampfig{sample_avr}{8309-9102}\hfill\sampfig{sample_avr}{8313-9101}\\[2mm]
    \sampfig{sample_avr}{8323-6101}\hfill\sampfig{sample_avr}{8324-12702}\\[2mm]
    \sampfig{sample_avr}{8439-12702}\hfill\sampfig{sample_avr}{8563-12705}
    \caption{Age--velocity dispersion relation of the galaxies of the sample, as in Fig.~\ref{fig:avr}: radial (blue) and vertical (red) velocity dispersion in the frame of the galaxy as a function of SSP age, for the orbit mixtures (solid; symbol area
    proportional to the stellar mass of each age) and the single-SSP orbits (dashed). Only time samples of the orbits that project inside the MaNGA field of view are used; they are grouped by their cylindrical radius $R$ in the disc plane, out to the radius $R_{\rm in}$ out to which the field of view covers all azimuths of the disc (given in the panel titles): (a) $R<R_{\rm in}$, (b) $R<R_{\rm in}/2$, (c) $R_{\rm in}/2\le R<R_{\rm in}$. The fraction of the stellar mass in each region is given in the panels.}
    \label{fig:sample_avr}
\end{figure*}

\begin{figure*}
    \centering
    \sampfig{sample_avr}{8596-12704}\hfill\mbox{}\\[2mm]
    \sampfig{sample_avr}{9026-12705_i26}\hfill\sampfig{sample_avr}{9026-12705_i35}\\[2mm]
    \sampfig{sample_avr}{10001-6103_i31}\hfill\sampfig{sample_avr}{10001-6103_i45}
    \caption{Fig.~\ref{fig:sample_avr} continued; for MaNGA 9026-12705 and 10001-6103 the two
    inclinations of the deprojection.}\label{fig:sample_avr2}
\end{figure*}

\section{Form of the population regularisation}
\label{app:ssp_regularisation}

\begin{figure*}
    \centering
    \includegraphics[width=\textwidth]{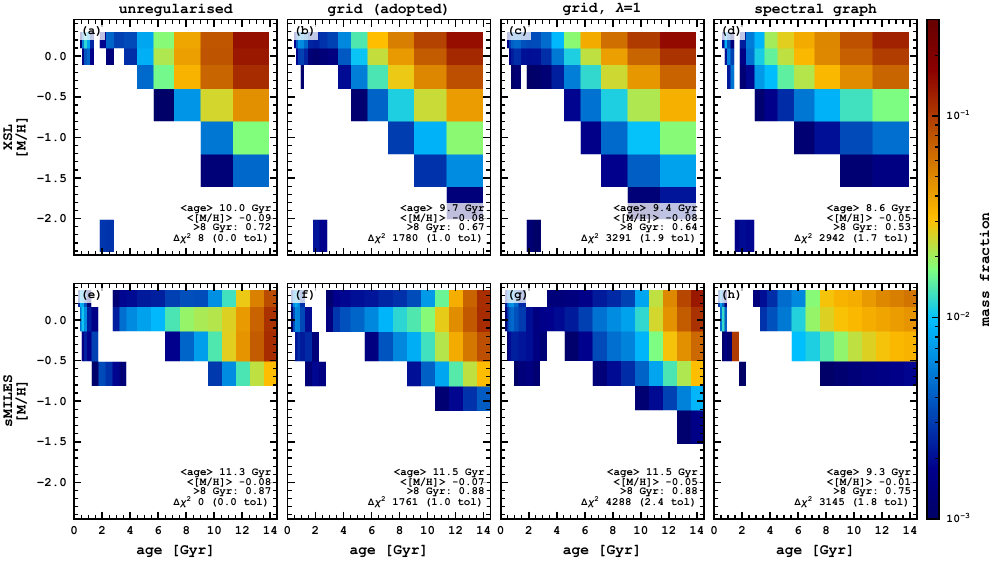}
    \caption{Age--metallicity relation of the orbit-based mixtures of \fiducial{} for different
    regularisations of the SSP fractions, with the XSL (top) and sMILES (bottom) SSPs. Colours give the
    fraction of the stellar mass in each cell, summed over [$\alpha$/Fe], as in Fig.~\ref{fig:amr}.
    Columns: no regularisation; the grid operator of Eq.~(\ref{eq:ssp_orbit_objective}) at the adopted
    strength; the same with $\lambda=1$; the spectral-neighbour graph
    (Appendix~\ref{app:ssp_regularisation}). $\Delta\chi^2$ is measured from the better of the two
    unregularised fits of each library, in units of $\sqrt{2N_{\rm pix}}$.}
    \label{fig:amr_regularisation}
\end{figure*}

The second-order differences on the SSP grid in Eq.~(\ref{eq:ssp_orbit_objective}) are one choice of $\mathsf{D}$. SSPs that are neighbours on the grid need not be the ones the data confuse, so we also tested a penalty over the spectral similarity of the templates. Each SSP is connected to its eight nearest neighbours in spectral distance $d_{ij}$, measured as the fit sees the spectra: convolved with the light-weighted LOSVD of all bins, weighted by the noise, and with the multiplicative polynomial projected out. The edges carry weights $W_{ij}=\exp[-(d_{ij}/d_{\rm nn})^2]$, with $d_{\rm nn}$ the median nearest-neighbour distance, and $\mathsf{D}$ has one row $\sqrt{W_{ij}}\,(\boldsymbol{e}_i-\boldsymbol{e}_j)$
per edge, scaled to the Frobenius norm of the grid operator so that $\lambda$ is comparable. Figure~\ref{fig:amr_regularisation} compares the two forms for \fiducial{}.

The maps of the bins hardly depend on the form of the penalty: with XSL, the light-weighted ages and metallicities of the bins differ by 0.03 and 0.04\,dex rms. The distributions of the mass in age differ. Old SSPs have similar spectra, and the spectral graph spreads their mass over intermediate ages: at a similar cost in $\chi^2$, the mass fraction older than 8\,Gyr drops from 0.64 (grid) to 0.53 for XSL, and from 0.88 to 0.75 for sMILES, where the metal-poor old stars disappear. The grid penalty leaves the sMILES distribution almost unchanged up to $\Delta\chi^2\approx2.4\sqrt{2N_{\rm pix}}$. The strength of the spectral penalty also does not carry over between libraries: $\lambda=1$ raises $\chi^2$ by 3543 for XSL but by only 244 above its own unregularised fit for sMILES. We therefore adopt the grid operator.

\end{appendix}

\end{document}

%% file: tab_sample_params.tex

\begin{table*}
\caption{Best-fitting models of the sample. $i$: inclination of the deprojection used by the model;
$N$: number of models evaluated; $R_{\rm ref}$: radius of the outermost kinematic bin, inside which $f_{\rm DM}$
is measured; $\Upsilon_{\rm e}$ and $\alpha$: stellar mass-to-light ratio at $R_{\rm e}$ and its radial slope;
$q_{\rm h}$: halo flattening; $h_z$: disc scale height; $\Omega_{\rm p}$: bar pattern speed;
$\mathcal{R}=R_{\rm CR}/a_{\rm bar}$. Values are those of the best model; the ranges are where a quadratic fit to the lowest $F$ in bins of each quantity (as in Fig.~\ref{fig:search}) rises by $\Delta\chi^2_{\rm tol}$ above the best model, separately on each side.}
\label{tab:sample_params}
\centering
\footnotesize
\setlength{\tabcolsep}{3pt}
\begin{tabular}{lccccccccccc}
\hline\hline
Galaxy & $i$ & $N$ & $R_{\rm ref}$ & $\log M_\star$ & $f_{\rm DM}$ & $\Upsilon_{\rm e}$ & $\alpha$ & $q_{\rm h}$ & $h_z$ & $\Omega_{\rm p}$ & $\mathcal{R}$ \\
 & [deg] &  & [kpc] & [M$_\odot$] &  &  &  &  & [kpc] & [km\,s$^{-1}$\,kpc$^{-1}$] &  \\
\hline
8140-12703 & 56 & 320 & 10.7 & $11.05^{+0.08}_{-0.12}$ & $0.45^{+0.14}_{-0.05}$ & $2.41^{+0.53}_{-0.56}$ & $-0.45^{+0.24}_{-0.21}$ & $0.45^{+0.10}_{-0.08}$ & $0.26^{+0.34}_{-0.09}$ & $26^{+19}_{-5}$ & $1.7^{+0.7}_{-0.7}$ \\
8257-6103 & 28 & 336 & 13.8 & $11.32^{+0.09}_{-0.06}$ & $0.36^{+0.14}_{-0.04}$ & $2.10^{+0.55}_{-0.29}$ & $-0.19^{+0.26}_{-0.25}$ & $0.59^{+0.20}_{-0.09}$ & $0.56^{+0.57}_{-0.17}$ & $33^{+11}_{-8}$ & $1.8^{+1.0}_{-0.4}$ \\
8309-9102 & 43 & 432 & 17.3 & $11.20^{+0.14}_{-0.15}$ & $0.43^{+0.17}_{-0.05}$ & $2.28^{+0.80}_{-0.54}$ & $-0.35^{+0.25}_{-0.30}$ & $0.84^{+0.13}_{-0.20}$ & $0.34^{+0.54}_{-0.28}$ & $16^{+13}_{-3}$ & $1.9^{+1.0}_{-0.6}$ \\
8313-9101 & 46 & 309 & 10.6 & $10.92^{+0.07}_{-0.13}$ & $0.41^{+0.19}_{-0.04}$ & $1.40^{+0.31}_{-0.41}$ & $-0.97^{+0.23}_{-0.39}$ & $0.39^{+0.25}_{-0.09}$ & $0.06^{+0.20}_{-0.01}$ & $42^{+13}_{-13}$ & $1.5^{+1.7}_{-0.3}$ \\
8323-6101 & 38 & 346 & 7.5 & $11.03^{+0.10}_{-0.13}$ & $0.25^{+0.21}_{-0.04}$ & $2.26^{+0.57}_{-0.53}$ & $-0.14^{+0.25}_{-0.25}$ & $0.61^{+0.20}_{-0.20}$ & $1.20^{+0.80}_{-1.06}$ & $47^{+19}_{-13}$ & $1.6^{+1.1}_{-0.5}$ \\
8324-12702 & 35 & 349 & 9.9 & $11.08^{+0.15}_{-0.20}$ & $0.28^{+0.29}_{-0.03}$ & $3.10^{+1.63}_{-1.10}$ & $-0.23^{+0.47}_{-0.52}$ & $0.91^{+0.09}_{-0.34}$ & $0.74^{+0.68}_{-0.68}$ & $56^{+20}_{-34}$ & $1.1^{+3.1}_{-0.3}$ \\
8439-12702 & 54 & 313 & 9.0 & $10.80^{+0.09}_{-0.07}$ & $0.49^{+0.13}_{-0.12}$ & $1.51^{+0.45}_{-0.21}$ & $-0.92^{+0.25}_{-0.10}$ & $0.83^{+0.07}_{-0.17}$ & $0.20^{+0.07}_{-0.08}$ & $23^{+9}_{-4}$ & $2.4^{+0.9}_{-0.5}$ \\
8563-12705 & 46 & 300 & 14.0 & $11.05^{+0.09}_{-0.09}$ & $0.53^{+0.07}_{-0.12}$ & $0.75^{+0.21}_{-0.13}$ & $-1.97^{+0.21}_{-0.03}$ & $0.89^{+0.08}_{-0.24}$ & $0.36^{+0.23}_{-0.18}$ & $18^{+8}_{-2}$ & $2.2^{+0.5}_{-0.7}$ \\
8596-12704 & 46 & 332 & 11.5 & $10.88^{+0.06}_{-0.09}$ & $0.50^{+0.20}_{-0.08}$ & $1.84^{+0.29}_{-0.32}$ & $-0.58^{+0.26}_{-0.20}$ & $0.54^{+0.18}_{-0.11}$ & $0.33^{+0.14}_{-0.21}$ & $17^{+10}_{-5}$ & $2.6^{+2.8}_{-0.6}$ \\
9026-12705 & 26 & 336 & 10.6 & $11.08^{+0.29}_{-0.12}$ & $0.63^{+0.05}_{-0.35}$ & $3.08^{+2.92}_{-0.71}$ & $-0.25^{+0.31}_{-0.37}$ & $0.41^{+0.24}_{-0.11}$ & $0.09^{+0.40}_{-0.04}$ & $27^{+35}_{-8}$ & $2.5^{+1.1}_{-1.5}$ \\
9026-12705\tablefootmark{a} & 35 & 337 & 10.6 & $10.98^{+0.20}_{-0.09}$ & $0.56^{+0.07}_{-0.26}$ & $2.48^{+1.70}_{-0.43}$ & $-0.13^{+0.29}_{-0.29}$ & $0.79^{+0.16}_{-0.19}$ & $0.21^{+0.50}_{-0.15}$ & $25^{+17}_{-7}$ & $1.9^{+0.7}_{-0.7}$ \\
10001-6103 & 31 & 402 & 8.7 & $11.08^{+0.19}_{-0.19}$ & $0.36^{+0.24}_{-0.10}$ & $3.08^{+1.62}_{-0.94}$ & $0.31^{+0.19}_{-0.23}$ & $0.41^{+0.33}_{-0.11}$ & $0.44^{+1.26}_{-0.37}$ & $28^{+33}_{-27}$ & $1.7^{+21.0}_{-0.8}$ \\
10001-6103\tablefootmark{a} & 45 & 398 & 8.7 & $11.10^{+0.11}_{-0.17}$ & $0.31^{+0.23}_{-0.02}$ & $3.30^{+0.83}_{-0.97}$ & $0.32^{+0.12}_{-0.21}$ & $0.82^{+0.06}_{-0.25}$ & $0.62^{+1.09}_{-0.49}$ & $22^{+18}_{-17}$ & $1.5^{+10.5}_{-0.6}$ \\
\hline
\end{tabular}
\tablefoot{\tablefoottext{a}{Alternative inclination of the deprojection; the adopted one is listed in the row
above or below.}}
\end{table*}